\documentclass[fleqn,usenatbib]{mnras}

\usepackage{newtxtext,newtxmath}
\usepackage[T1]{fontenc}

\DeclareRobustCommand{\VAN}[3]{#2}
\let\VANthebibliography\thebibliography
\def\thebibliography{\DeclareRobustCommand{\VAN}[3]{##3}\VANthebibliography}

\usepackage{graphicx}	% Including figure files
\usepackage{amsmath}	% Advanced maths commands
\usepackage{float}
\usepackage{xcolor}

\usepackage{hyperref}

\usepackage[toc,page]{appendix}

\usepackage{subcaption}
\usepackage{comment}
\usepackage{orcidlink}
\newcommand{\fire}{{\fontfamily{qcr}\selectfont FIRE}}

\newcommand{\CHIMES}{{\fontfamily{qcr}\selectfont CHIMES}}

\newcommand{\RADMC}{{\fontfamily{qcr}\selectfont RADMC-3D}}

\newcommand{\FIREnospace}{{\fontfamily{qcr}\selectfont
FIRE}}
\newcommand{\FIREtwo}{{\fontfamily{qcr}\selectfont FIRE-2}}

\newcommand{\kmps}{$\mathrm{km\,s^{-1}}$}

\newcommand{\microm}{$\mathrm{\upmu m}$}

\newcommand{\Msun}{\rm M_{\odot}}

\usepackage{caption}
\usepackage{placeins}
\usepackage{lineno}
\title[Emission lines tracing multiphase ISM and outflows]{Synthetic emission lines tracing multiphase interstellar medium and outflows in the FIRE cosmological simulations}

\author[Roy et al.]{Niranjan Chandra Roy\,\orcidlink{0000-0002-0487-3090},$^{1}$\thanks{E-mail: niranjan.roy@uconn.edu}
Daniel Anglés-Alcázar\,\orcidlink{0000-0001-5769-4945},$^{1}$ Alexander J. Richings\,\orcidlink{0000-0003-0502-9235},$^{2,3}$ Rachel K. Cochrane\,\orcidlink{0000-0001-8855-6107},$^{4}$ \newauthor Guochao Sun\,\orcidlink{0000-0003-4070-497X},$^{5}$ Xuejian Shen\,\orcidlink{0000-0002-6196-823X},$^{6}$ Tanio Díaz-Santos\,\orcidlink{0000-0003-0699-6083},$^{7}$ Roberto J. Assef\,\orcidlink{0000-0002-9508-3667},$^{8}$ Andrey Vayner\,\orcidlink{0000-0002-0710-3729},$^{9,10}$ \newauthor
Chao-Wei Tsai\,\orcidlink{0000-0002-9390-9672},$^{11,12,13}$ Peter R. M. Eisenhardt,$^{14}$ Hyunsung D. Jun\,\orcidlink{0000-0003-1470-5901},$^{15,16}$ Jonathan Mercedes-Feliz\,\orcidlink{0000-0002-8390-6726},$^{1}$ \newauthor Grace Farrell\,\orcidlink{0009-0005-2334-4513},$^{1,17}$ Román Fernández Aranda\,\orcidlink{0000-0002-7714-688X},$^{18}$ and Arnab Lahiry\,\orcidlink{0009-0000-5950-1473}$^{7}$
\\\\
$^{1}$Department of Physics, University of Connecticut, 196 Auditorium Road, U-3046, Storrs, CT 06269-3046, USA\\
$^{2}$Centre for Data Science, Artificial Intelligence and Modelling, University of Hull, Cottingham Road, Hull, HU6 7RX, UK\\
$^{3}$E. A. Milne Centre for Astrophysics, University of Hull, Cottingham Road, Hull, HU6 7RX, UK\\
$^{4}$Jodrell Bank Centre for Astrophysics, University of Manchester, Oxford Road, Manchester M13 9PL, UK\\
$^{5}$CIERA and Department of Physics and Astronomy, Northwestern University, 1800 Sherman Ave, Evanston, IL 60201, USA\\
$^{6}$Center for Astrophysics, Harvard \& Smithsonian, Cambridge, MA 02138, USA\\
$^{7}$Institute of Astrophysics, Foundation for Research and Technology-Hellas (FORTH), Heraklion, 70013, Greece\\
$^{8}$Instituto de Estudios Astrof\'isicos, Facultad de Ingenier\'ia y Ciencias, Universidad Diego Portales, Av. Ej\'ercito Libertador 441, Santiago, Chile\\
$^{9}$Caltech/IPAC, 1200 E. California Blvd., Pasadena, CA 91125, USA\\
$^{10}$Florida Gulf Coast University, 10501 FGCU Blvd. South, Fort Myers, FL 33965, USA\\
$^{11}$National Astronomical Observatories, Chinese Academy of Sciences, 20A Datun Road, Beijing 100101, China\\
$^{12}$Institute for Frontiers in Astronomy and Astrophysics, Beijing Normal University, Beijing 102206, China\\
$^{13}$University of Chinese Academy of Sciences, Beijing 100049, China\\
$^{14}$Jet Propulsion Laboratory, California Institute of Technology, Pasadena, CA 91109, USA\\
$^{15}$Department of Physics, Northwestern College, 101 7th St SW, Orange City, IA 51041, USA\\
$^{16}$School of Physics, Korea Institute for Advanced Study, 85 Hoegiro, Dongdaemun-gu, Seoul 02455, Republic of Korea\\
$^{17}$Department of Astronomy and Planetary Science, Northern Arizona University, Flagstaff, AZ 86011, USA\\
$^{18}$Centro de Astrobiolog\'ia (CAB), CSIC-INTA, Carretera de Ajalvir km 4, Torrej\'on de Ardoz 28850, Madrid, Spain\\
}

\date{Accepted XXX. Received YYY; in original form ZZZ}

\pubyear{2026}

\begin{document}
\label{firstpage}
\pagerange{\pageref{firstpage}--\pageref{lastpage}}
\maketitle

\begin{abstract}
We present a new pipeline to generate spatially-resolved Integral Field Unit (IFU) data cubes from FIRE cosmological zoom-in simulations. Applying it, we model fifteen UV-to-FIR emission lines in a massive galaxy ($M_\star \approx 10^{10.5}\,\mathrm{M}_\odot$) at $z \sim 2.3$ before, during, and after a stellar feedback-driven outflow. Because the outflow emerges from explicitly modelled stellar feedback, the exact multiphase gas distribution is known, allowing us to constrain the phases and kinematics each line traces. Neutral and singly-ionized FIR lines trace cool, dense gas, whereas doubly-ionized optical lines trace hotter, diffuse gas. Optical transitions trace hotter gas than their FIR counterparts of the same ion. The IFU data reveal phase stratification: FIR lines map a coherent swept-up ring, while optical emission is extended, clumpy, dust-attenuated, and reaches several kiloparsecs off-plane. Within $\lesssim100\,\mathrm{Myr}$ of inflow, outflow, and re-accretion, line profiles evolve from disc-dominated to blue-winged and back, although persistent rotation remains blended with outflow kinematics in integrated spectra, complicating their separation. [\ion{C}{ii}]\,158\,\microm{} is the most complete wind tracer, capturing $\sim$85, 65, and 45 per cent of mass, momentum, and energy at low velocity thresholds. High-ionization lines better trace fast winds, whereas a small fraction ($\lesssim$20 per cent) of outflow energetics can be traced by the common SFR tracer [\ion{O}{ii}]\,3729\,\r{A}. Our results demonstrate the potential of spatially-resolved emission line modelling of high-resolution cosmological simulations to interpret multiphase ISM and wind diagnostics across cosmic time.
\end{abstract}

% do not make up new ones.
%%%%%%%%%%%%%%%%%%%%%%%%%%%%%%%%%%%%%%%%%%%%%%%%%%
%%%%%%%%%%%%%%%%% BODY OF PAPER %%%%%%%%%%%%%%%%%%
\section{Introduction}

\indent Galaxy-scale outflows driven by stellar feedback are now considered to be a pivotal regulator of galaxy evolution \citep{Veilleux2005ARA&A..43..769V, somerville2015ARA&A..53...51S, angles-alcazar2017MNRAS.470.4698A, naab2017ARA&A..55...59N, veilleux2020A&ARv..28....2V}. By ejecting gas from the interstellar medium (ISM) before it can form stars, and by preventing the accretion of fresh fuel from the circumgalactic medium, winds shape the stellar-to-halo mass relation, the mass-metallicity relation, and the cosmic star formation history \citep{ceverino2009ApJ...695..292C, Oppenheimer2010MNRAS.406.2325O, dave2011MNRAS.415...11D, dave2011MNRAS.416.1354D,  ma2016MNRAS.456.2140M, muratov2017MNRAS.468.4170M, Zhang2018Galax...6..114Z}. Their importance peaks at `cosmic noon' ($z\sim1$--$3$), when the cosmic star formation rate (SFR) density is at its maximum \citep{madau2014ARA&A..52..415M}. Such outflows are commonly observed in star-forming galaxies, both locally and out to $z\sim2$--$3$ \citep{heckman1990ApJS...74..833H, Veilleux2005ARA&A..43..769V, rupke2018Galax...6..138R, ForsterSchreiber2019ApJ...875...21F}. Despite their importance, the amount of mass, momentum, and energy that winds actually carry away is poorly constrained. The loading found in simulations depends on galaxy mass, on gas and SFR surface density, and on the mixing between the hot and cool phases of the wind \citep{creasey2013MNRAS.429.1922C, muratov2015MNRAS.454.2691M, Christensen2016ApJ...824...57C, MiaoLi2017ApJ...841..101L, Schneider2020ApJ...895...43S, kim2020ApJ...900...61K, pandya2021MNRAS.508.2979P,  Steinwandel2024ApJ...960..100S}.

\indent Galactic winds are also intrinsically multiphase. A single outflow can span hot ($>10^{6}$\,K) X-ray-emitting gas, a warm ($\sim$$10^{4}$--$10^{5}$\,K) ionized phase, cool ($\sim$10$^{2}$\,K) neutral atomic gas, and cold ($\sim$10\,K) molecular material, each carrying a different share of the wind's mass and energy budget \citep{Veilleux2005ARA&A..43..769V, veilleux2020A&ARv..28....2V, thompson2024ARA&A..62..529T}. Observationally, these phases are probed through a complementary but heterogeneous set of diagnostics involving blueshifted UV and optical absorption lines tracing cool/warm gas \citep{heckman2000ApJS..129..493H, steidel2010ApJ...717..289S, rubin2014ApJ...794..156R}, broad components of rest-frame optical emission lines tracing the warm ionized wind \citep{genzel2014ApJ...796....7G, ForsterSchreiber2019ApJ...875...21F, fluetsch2021MNRAS.505.5753F}, and broad wings of FIR lines such as [\ion{C}{II}]\,158\,\microm{} tracing the neutral wind \citep{romano2023}. Because each line responds to a particular range of densities, temperatures, and ionization states, no single tracer captures the full wind, and inferred outflow rates can differ by orders of magnitude between phases \citep{fluetsch2021MNRAS.505.5753F}. The advent of integral field spectroscopy from ground-based facilities and, more recently, the sensitivity and spectral coverage of the \textit{James Webb Space Telescope}  \citep[JWST,][]{Gardner_2023} NIRSpec and MIRI-MRS instruments have made spatially and spectrally resolved rest-frame optical and infrared emission lines accessible out to and beyond cosmic noon \citep{Jakobsen2022, deugenio2024, saldana-lopez2025, vayner2025arXiv251009870V, vayner2025ApJ...989..230V}. Previously, the lines were too faint in the rest-frame UV or inaccessible from ground-based facilities. This makes emission lines an increasingly powerful window onto the energetics of the multiphase ISM in outflows, although with limitations and ambiguity.

\indent The [\ion{C}{II}]\,158\microm{} fine-structure line is a good example of why this is ambiguous. With an ionization potential of only $11.3$\,eV, singly ionized carbon arises across the warm ionized medium, the warm and cold neutral atomic gas, and the dense photodissociation regions (PDR) at the surfaces of molecular clouds, making [\ion{C}{II}] one of the brightest lines in star-forming galaxies but a notoriously multiphase tracer whose phase decomposition depends on the local conditions \citep{stacey2010ApJ...724..957S, pineda2013A&A...554A.103P, herrera-camus2015ApJ...800....1H, cormier2015A&A...578A..53C}. Similar ambiguities affect optical and infrared lines spanning a wide range of ionization potential, from high-ionization species such as [\ion{O}{III}] and [\ion{Ne}{III}] down to neutral and low-ionization tracers such as [\ion{O}{I}] and [\ion{S}{II}]. Disentangling which ISM phase, and which kinematic component of a wind, is encoded in each line therefore requires theoretical models in which the emitting gas is resolved, and the line radiative transfer is followed self-consistently, together with synthetic observables constructed for one-to-one comparison against existing and future surveys. 

\indent \textit{Cosmological zoom-in simulations} offer a unique platform to produce such synthetic observations. Zoom-in simulations can achieve higher spatial resolution than uniform volumes \citep{hopkins2014MNRAS.445..581H, bellovary2019MNRAS.482.2913B, choi2020ApJ...904....8C, applebum2021ApJ...906...96A} and can follow the internal structure and kinematics of galaxies \citep{hopkins2018MNRAS.480..800H, kohandel2024}. They are initialized from cosmological initial conditions, unlike idealized simulations of isolated galaxies that are important for controlled experiments at high resolution but start from equilibrium initial conditions. The \fire{} (Feedback In Realistic Environments) project \citep{hopkins2014MNRAS.445..581H, hopkins2018MNRAS.480..800H, hopkins2023MNRAS.519.3154H} models star formation in self-gravitating gas clouds embedded in a multiphase ISM. \fire{} models the physics of stellar feedback with inputs taken directly from stellar evolution models and without parameters tuned to match observed galaxy properties, including time-resolved Type Ia and II supernova events, stellar mass loss from asymptotic giant branch stars, and photoionization and photoelectric heating from local as well as background radiation \citep{cafg2009ApJ...703.1416F}. All feedback efficiencies are drawn directly from stellar population synthesis models, so that the winds, including their mass, momentum, and energy loading, emerge self-consistently rather than being imposed \citep{muratov2015MNRAS.454.2691M, angles-alcazar2017MNRAS.470.4698A, pandya2021MNRAS.508.2979P}.

The \fire{} zoom-in cosmological simulations self-consistently reproduce observed galaxy properties such as the relation between stellar and halo masses \citep{hopkins2014MNRAS.445..581H, hopkins2018MNRAS.480..800H, hopkins2023MNRAS.519.3154H}, star formation histories, and stellar and gas-phase metallicities \citep{ma2016MNRAS.456.2140M, Marszewski2024ApJ...967L..41M}. Crucially, FIRE resolves the multiphase structure of the ISM down to $\sim$10\,pc scales, comparable to the sizes of individual emitting regions \citep{ma2018MNRAS.477..219M}, which allows the emitting gas to be followed explicitly rather than through sub-grid prescriptions. Additionally, Lagrangian hyper-refinement techniques can reach sub-parsec resolution \citep{dangles-hyperref, hopkins2024OJAp....7E..18H}, explicitly capturing the growth and impact of supermassive black holes (SMBHs) also from cosmological initial conditions. \fire{} thus provides an ideal platform to generate and interpret high spatial resolution IFU data for surveys such as MaNGA \citep{bundy2015, drory2015, wake2017} and PHANGS \citep{leroy2021, emsellem2022, lee2022, Lee2023ApJ...944L..17L}, and which could also be scaled down to resolutions comparable to high-z surveys \citep{forster_schreiber2009, wisnioski2015, forster_schreiber2018,  Bezanson2024ApJ...974...92B, Parlanti2025A&A...695A...6P}.

\indent Over the last decade, important advances have been made in emission line modelling of galaxy formation simulations \citep{lupi2020MNRAS.496.5160L, olsen2021ApJ...922...88O, katz2022MNRAS.510.5603K, kapoor2024A&A...692A..79K, anirudh2025A&A...699A..19A, roy2026arXiv260623683R, kapoor2026arXiv260709961K} and in producing synthetic IFU data for idealized AGN outflows and idealized galaxy simulations that explicitly resolve the scale of emitting regions \citep{richings2018MNRAS.474.3673R, rihchings2021MNRAS.503.1568R, Richings2022MNRAS.517.1557R, Howatson2025}. In the novel approach adopted by some of these works, the \CHIMES{} chemistry solver \citep{richings14a2014MNRAS.440.3349R, richings2014MNRAS.442.2780R} is used to compute the ionization states and abundances of 157 ions and molecules, with photochemical reactions incorporating the extragalactic UV background \citep{FG2020MNRAS.493.1614F} as well as radiation from both stars and AGN incident on the gas particles, assuming local self-shielding \citep{faucher-giguere2010ApJ...725..633F, rahmati2013MNRAS.431.2261R, hopkins2018MNRAS.480..800H}. The 3D Monte Carlo radiative transfer code \RADMC{} is then used to perform line radiative transport, accounting for the 3D spatial distribution of radiation sources, chemical abundances, gas, and dust properties. \RADMC{} creates intensity maps in two spatial dimensions for the wavelength of a targeted emission line and continuum, and has been successfully used in emission line modelling for galaxies in recent work \citep{Richings2022MNRAS.517.1557R, sinigaglia2024arXiv241208609S, thompson2024MNRAS.532.1948T, Howatson2025}. 

This combination of detailed ion-by-ion chemistry and full 3D line transfer is essential to track the multiphase ISM through different ionization states of elements and capture the dust absorption and scattering that may imprint a strong line-of-sight (LOS) dependence on rest-frame UV and optical emission lines. Combining these chemistry and radiative transfer modules, we have built a synthetic emission line pipeline that produces IFU data cubes for the cosmological \fire{} galaxies, spanning emission lines from the rest-frame UV to the FIR. As a proof of concept, in this work we use the pipeline to study the emission line signatures of a galaxy-scale outflow driven by core-collapse supernovae in a massive ($M_{\star} \approx 10^{10.5}\,\Msun{}$) \fire{} galaxy at cosmic noon. 

In practice, converting an observed line luminosity into an outflow rate is far from direct. Such inference requires assumptions about the electron density and temperature of the emitting gas, its metallicity, ionization structure, the geometry and volume filling factor of the wind, and the dust attenuation along the LOS \citep{heckman2000ApJS..129..493H, Veilleux2005ARA&A..43..769V, rupke2018Galax...6..138R, ForsterSchreiber2019ApJ...875...21F, veilleux2020A&ARv..28....2V, fluetsch2021MNRAS.505.5753F}. Several of these quantities are poorly constrained or degenerate in the data, and the adopted values propagate directly into the inferred mass, momentum, and energy loading factors. The resulting rates may differ by up to two to three orders of magnitude between the ionized and the neutral or molecular phases of the same outflows \citep{fluetsch2021MNRAS.505.5753F}, and a change in the assumed electron density alone can shift the ionized contribution by a further one to two orders of magnitude \citep{Howatson2025}.

In the simulations we explore in this paper, however, the wind emerges self-consistently from resolved feedback physics, making the true multiphase gas distribution available to us. Because the full density, temperature, ionization, and velocity structure of the gas is known, we can measure directly which phases and which kinematic components of the outflow each line is luminous in, and quantify how faithfully standard diagnostics recover the underlying energetics \citep{rihchings2021MNRAS.503.1568R}. We examine (i) how the line signatures change before, during, and after the outflow event; (ii) which ISM phases each line traces; (iii) how dust absorption and scattering along different sightlines reshape the velocity-integrated images and spatially-integrated spectra; and (iv) what fraction of the outflowing mass, momentum, and energy, along with their respective outflow rates, is luminous in each line. 

In the subsequent sections, we present the methodologies involved in creating synthetic IFUs from \fire{} cosmological zoom-in simulations (\S\ref{sec:methods}), describe our proof-of-concept results for a massive, outflowing galaxy (\S\S \ref{sec:physical properties of the galaxy}--\ref{sec: measuring outflows with emission lines}), discuss the implications of our findings (\S \ref{sec:discussion}), and present our conclusions (\S \ref{sec:conclusions}).

\section{Methodology}
\label{sec:methods}

\subsection{FIRE simulations}
\label{sec:FIRE}
The simulations here are part of the Feedback In Realistic Environments (\FIREnospace)\footnote{\url{http://fire.northwestern.edu}} project \citep{hopkins2014MNRAS.445..581H, hopkins2018MNRAS.480..800H, hopkins2023MNRAS.519.3154H}, specifically the `\FIREtwo{}' version of the code; all details of the methods are described in \citet{hopkins2018MNRAS.480..800H}. The simulations use the code GIZMO\footnote{\url{http://www.tapir.caltech.edu/~phopkins/Site/GIZMO.html}} \citep{gizmo2015MNRAS.450...53H}, with hydrodynamics solved using the mesh-free Lagrangian Godunov `MFM' method. Both hydrodynamic and gravitational (force-softening) spatial resolutions are set in a fully adaptive Lagrangian manner; the mass resolution is fixed. The simulations include cooling and heating from a meta-galactic background \citep{cafg2009ApJ...703.1416F} and local stellar sources from $T\sim10$--$10^{10}\,$K; star formation in locally self-gravitating, dense (n$_{\mathrm{H}}$ > 1000 cm$^{-3}$), self-shielding molecular, Jeans-unstable gas; and stellar feedback from OB \&\ AGB mass-loss, SNe Ia \&\ II, and multi-wavelength photo-heating and radiation pressure; with inputs taken directly from stellar evolution models. The \fire{} physics, source code, and all numerical parameters are {\em exactly} identical to those in \citet{hopkins2018MNRAS.480..800H}.

We use the MassiveFIRE halo suite \citep{massiveFire2016MNRAS.458L..14F} run with \FIREnospace-2 physics \citep{angles-alcazar2017MNRAS.472L.109A} and part of the \FIREtwo{} public data release \citep{wetzel2023ApJS..265...44W, wetzel2025arXiv250806608W}. We analyse how different observables evolve during a galaxy-scale outflow event in a massive galaxy of  $M_{\star}\sim10^{10.5}\,\rm{M_{\odot}}$ at $z\sim2.3$. Extensively studied by \citet{Cochrane2023MNRAS.523.2409C}, \citet{mercedes-feliz2023MNRAS.524.3446M}, and \citet{mercedes-feliz2025arXiv251019905M} at this particular redshift, the galaxy resides in a halo with mass $M_{\rm halo}\sim10^{12.5}\,\rm{M_{\odot}}$ (at $z\approx2$). The mass resolution of gas particles in this simulation is $3.3\times10^4\,\rm{M_{\odot}}$, with a minimum adaptive force softening of $\epsilon_g = 0.7$\,pc. The outflow presented in this paper is the last major galactic outflow driven by stellar feedback in this galaxy \citep{mercedes-feliz2025arXiv251019905M}. This particular simulation includes the black hole (BH) model described in \citet{angles-alcazar2017MNRAS.472L.109A}, but BH feedback is not included.

Throughout this work, we assume a standard flat $\Lambda$ cold dark matter cosmology with $h$ $\approx$ 0.7, $\Omega_{\mathrm{M}}=1-\Omega_{\mathrm{\Lambda}}\approx0.27$, and $\Omega_{\mathrm{b}}\approx$\,0.045 \citep{planck2014A&A...571A..16P}. We adopt a \cite{kroupa2001MNRAS.322..231K} stellar initial mass function.

\subsection{Tracking the detailed ion abundances}\label{sec:CHIMES}
We use the CHemistry of the Intergalactic Medium and Extragalactic Sources (\CHIMES{}) module \citep{richings14a2014MNRAS.440.3349R, richings2014MNRAS.442.2780R} to post-process the detailed chemical abundances of \fire{} galaxies. \CHIMES{} tracks the evolution of 157 ion and molecular species and has the capability to perform under both chemical equilibrium and non-equilibrium conditions. We consider an equilibrium condition in the mapping of ion and molecular species abundances. \citet{Richings-non-eq-comparison-2016MNRAS.458..270R} show that the impact of non-equilibrium chemistry on the atomic lines is negligible, though it could be important for accurately predicting the molecular line luminosities. Additionally, \citet{Richings2022MNRAS.517.1557R} show that [\ion{C}{ii}]\,158\,\microm{} luminosities change by only a few per cent when non-equilibrium conditions are considered, and [\ion{O}{iii}]\,5007\,\r{A} and Balmer lines can change by up to a factor of $\sim$2 in the high-resolution isolated galaxy simulations they explore. The accuracy of \CHIMES{} has been verified with the photoionization code {\fontfamily{qcr}\selectfont CLOUDY} by comparing chemical abundances and cooling functions in chemical equilibrium \citep{richings14a2014MNRAS.440.3349R}.\\
\indent In this work, the initial abundances of 11 elements (H, He, C, N, O, Ne, Mg, Si, S, Ca, Fe) are taken as input from the cosmological \FIREtwo{} simulation snapshots. The stars are divided into eight age bins spaced logarithmically by 0.2\,dex up to 10\,Myr and by 1\,dex above 10\,Myr; from these, incident radiation spectra on each of the gas particles are calculated. The incident radiation on the gas particles from these eight different populations of stars depends on the spectral energy distributions (SED) of each population, which are pre-calculated with {\fontfamily{qcr}\selectfont STARBURST99} \citep{starburst1999ApJS..123....3L}. We also include the redshift-dependent UV background of \citet{FG2020MNRAS.493.1614F}, evaluated at the redshift of each snapshot. However, more sophisticated effects such as self-ionizing radiation of supernova-heated gas \citep{self_ionizing_Kartik} are not taken into account.  As this step involves an \textit{N}$^2$ scaling with the number of particles (\textit{N}) and can quickly become computationally expensive, we implement a tree-based approach \citep{grudic2021pytreegrav} to calculate the incident flux on each of the gas particles, which significantly speeds up the calculation. We have compared the accuracy of the tree-based versus brute-force calculation of flux on each of the gas particles from all of the stars, and the difference is $<$ 1~per cent on average. 

Photoionization and photodissociation of different species due to the stellar radiation field are calculated by \CHIMES{} \citep{richings2014MNRAS.442.2780R}. In this process, each of the gas particles is shielded from incident radiation to account for the attenuation of the stellar flux due to absorption and scattering between the source and the location of the gas. Before this flux reaches the gas, the radiation from each star particle is reduced by constant escape fractions from its H\,{\sc ii} region of 0.1 in the far-ultraviolet (FUV, 6--13.6\,eV) band and 0.05 in the extreme-ultraviolet (EUV, $>13.6$\,eV) band, which \citet{Richings2022MNRAS.517.1557R} calibrated against the interstellar radiation field observed in the solar neighbourhood. Only the escaping radiation is propagated to the gas particles, while the remainder is assumed to be absorbed within the H\,{\sc ii} regions, which we identify directly from the simulation as described below, so that the ionizing photons are not counted twice. The approximation we make for shielding length can have important effects, particularly on molecular species and, as a result, on the luminosity of their respective emission lines \citep{keatings2020MNRAS.499..837K, thompson2024MNRAS.532.1948T}. To capture the impact of density variations of gas on the shielding lengths, we implement the Sobolev approximation (\citealt{richings2018MNRAS.474.3673R}) in \CHIMES, consistent with the self-shielding implementation in FIRE. In this approximation, the shielding length $L_{\mathrm{shielding}}$ is based on the gas density gradient $\nabla\rho$ as, $    L_{\mathrm{shielding}} = \frac{1}{2} \left( h_{\mathrm{inter}} + \frac{\rho}{|\nabla \rho|} \right), $
where $h_{\rm inter}$ is the inter-particle distance which we compute as the smoothing length for each gas particle. In HII regions, we set $L_{\rm shielding} \approx 0$, as such regions will be optically thin to the incident radiation from the stars, thus photoionizing the gas more efficiently. In \fire{}, if a gas particle is flagged as being within the Str\"{o}mgren radius of a young star particle, then the model imposes a minimum temperature of $10^4$\,K on the gas particle. This means that at ISM densities ($>0.1\,\rm cm^{-3}$) the only way a gas particle can remain at $\sim$10$^4$\,K and fully ionized for a significant period of time is if it is in an HII region, as otherwise we would expect the gas to rapidly cool and recombine at these densities. Therefore, we identify gas in HII regions based on the typical temperature (9000\,K--15000\,K), density ($n_{\rm H}$ > 0.1\,\rm cm$^{-3}$), and ionization of the phase of gas that surrounds the young stars (neutral hydrogen fraction, $f_{\mathrm{H_{neutral}}}=0$).  

\subsection{Radiative transfer}

To perform line and continuum radiative transfer on the \fire{} simulation data with detailed chemical abundances, we use the Monte-Carlo-based radiative transfer code \RADMC{} \citep{dullemond2012}. \RADMC{} is capable of performing calculations for both continuum and line emission centred at wavelengths of interest. We leverage this radiative transfer code to construct IFU data cubes using methods similar to those described by \citet{rihchings2021MNRAS.503.1568R}. We model the emission lines that are the most efficient in the cooling of different gas phases, ranging from UV to FIR wavelengths. 

\RADMC{} is a grid-based radiative transfer code that is compatible with a range of grid formats \citep{dullemond2012}, including but not limited to Adaptive Mesh Refinement (AMR), Uniform, Voronoi, and Unstructured grids. However, the outputs from \CHIMES{} are saved for the particles in the simulation. This difference in data format requires us to map the particle data to an AMR grid format. Since a low base-resolution in the AMR grid can lead to artefacts in the IFU data, we choose a high base-resolution of 128 cells in each dimension. The adaptive refinement criterion is set to require the AMR grid to have no more than 8 gas and star particles in a single cell. Convergence tests confirmed that both 8 particle/cell and 4 particle/cell resolutions agree to within 1~per cent; our choice minimizes the computational cost. Gas particles are then projected onto the AMR grid using a cubic spline kernel with a smoothing length enclosing 32 neighbouring particles. While depositing the particle data onto the AMR grid, the temperature, density, and velocity in each AMR grid cell are weighted by the abundance of the ions and molecules. This weighting prevents unphysical effects in the level population calculations during the radiative transfer, details of which can be found in section 5 of \citet{richings2018MNRAS.474.3673R}.

We model the impact of dust absorption and scattering on the emission line observables by assuming two species of dust grains -- silicate and graphite. The amount of dust is proportional to the 
metallicity of the gas particles scaled to solar metallicities. We also take into account the impact of depletion of metals onto dust grains, which affects the gas-phase metallicity, and therefore the estimated amount of dust itself.
The dust-to-gas ratios for graphite and silicate grains are 
$2.4\times 10^{-3}(DTM/DTM_{\rm MW})(Z/Z_\odot)$ and $4\times 10^{-3}(DTM/DTM_{\rm MW})(Z/Z_\odot)$, which are scaled to solar metallicities, where the dust to metal ratio scaled to Milky Way grains ($DTM/DTM_{\rm{MW}}$) comes from the density dependent empirical dust depletion model. The depletion factors of individual elements are adapted from  \cite{DeCia2016A&A...596A..97D}, where they extend the \citet{jenkins2009ApJ...700.1299J} dust depletion model. The details of the dust model used in this study can be found in \citet{Richings2022MNRAS.517.1557R}.

\begin{figure*}
    \centering
    \includegraphics[width=\linewidth]{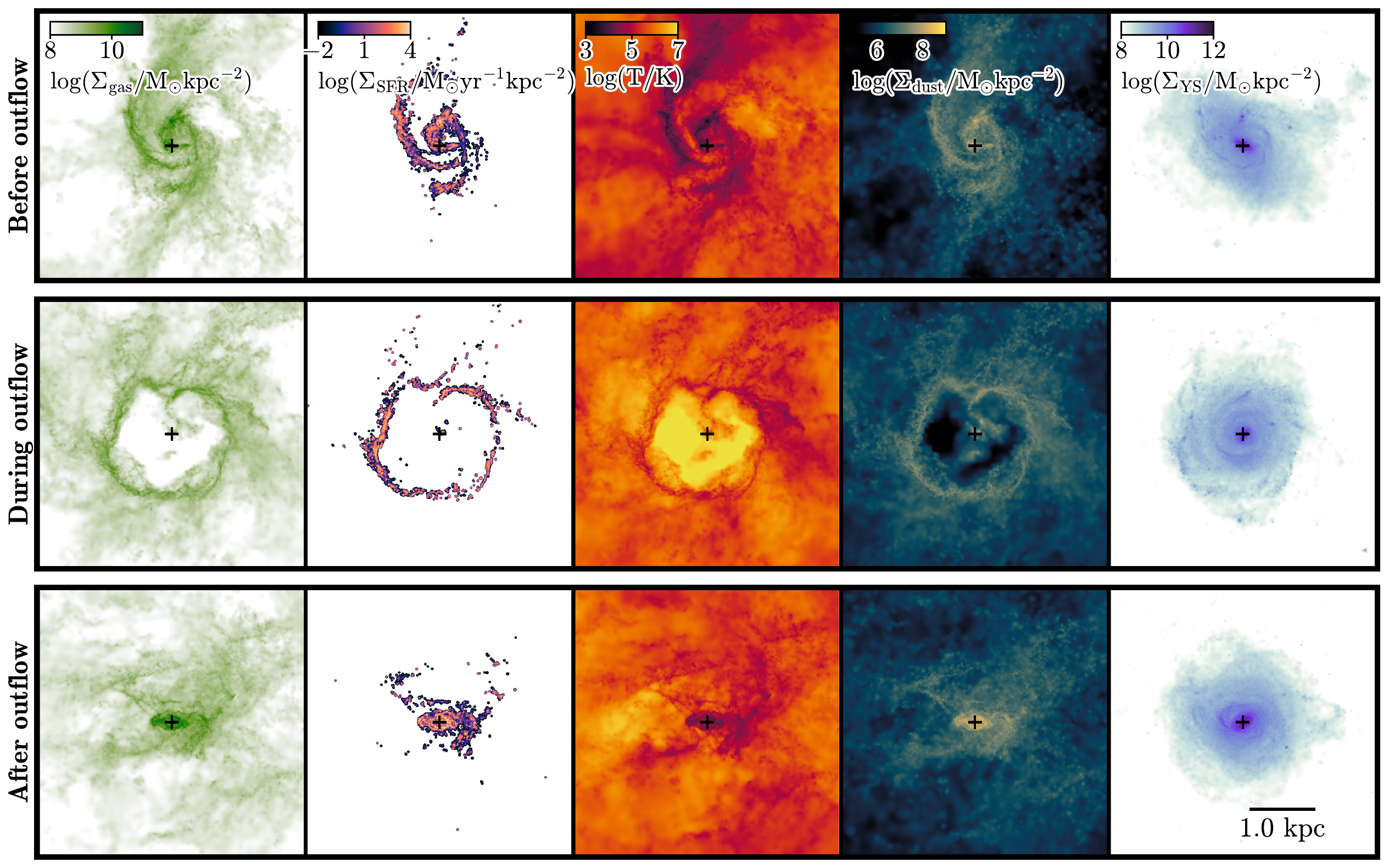}
    \caption{Face-on, projected spatial distribution of key physical properties of the simulated galaxy at different stages of evolution. The top, middle, and bottom rows correspond to $\sim$20\,Myr before the galactic outflow, at the time of the outflow, and $\sim$70\,Myr after the outflow, respectively. From left to right, the five columns represent gas mass surface density ($\mathit\Sigma_{\rm gas}$), SFR surface density ($\mathit\Sigma_{\rm SFR}$), gas temperature ($T$), dust mass surface density ($\mathit\Sigma_{\rm dust}$), and stellar mass surface density for stars younger than 100\,Myr ($\mathit\Sigma_{\rm YS}$). The plus sign at the centre marks the centre of mass of stars in the galaxy. Strong stellar feedback drives a global outflow evacuating gas from the central 1\,kpc region, with the galaxy subsequently re-forming into a very compact starburst. }
    \label{fig:physical-properties}
\end{figure*}

The spatial extent of the IFU is divided into $256\times256$ pixels, which translates to a spatial resolution of $\approx$25\,pc for a region of 6\,kpc around the galaxy centre. The spectral resolution for these spectra is R = 60,000, which translates to a velocity resolution of 5\,\kmps. Such a high spectral resolution is selected to capture the micro-turbulence and thermal broadening in the AMR cells, and also to avoid unphysical effects such as Doppler jumps \citep{dopplerJump2009ApJ...704.1482P} while calculating the Doppler shifts of the line emission. The microturbulence in the gas cells is set to 7.1\,\kmps{} according to \citet{krumholz2012star}. 

We use \RADMC{} to first compute the total emission (continuum and lines), and afterwards compute the continuum-only emission to subtract from the total. This way, the line emission through each of the pixels is obtained at specific wavelengths. To calculate the line emission at specific wavelengths, \RADMC{} first calculates the fractional population of each level of the respective atoms due to collisional excitation with partner species and molecules. We then use these level populations to extract the intrinsic luminosity of each line within each of the AMR grid cells using: 

\begin{equation}
    L = \frac{n_{\mathrm{line}} \times V \times \tau_{\mathrm{trans}} \times h\,c}{\lambda},
    \label{eq:luminosity}
\end{equation}

where $n_{\mathrm{line}}$ is the population density at the upper level of the respective transition, $V$ is the volume of the cell, $\tau_{\mathrm{trans}}$ is the transition probability (i.e., the Einstein A coefficients of the respective transition), $h$ is Planck's constant, $c$ is the speed of light, and $\lambda$ is the wavelength of the respective emission line. Level populations related to each of the emission lines are calculated by \RADMC{} considering collisional excitation only under a non-LTE optically thin scenario (except for the Balmer lines). Although [\ion{O}{i}]\,63\,\microm{} can become optically thick in dense gas, its critical density ($\sim$$5\times10^{5}\,\mathrm{cm^{-3}}$) far exceeds the density of the gas that produces most of its emission ($\sim$$10^{3}\,\mathrm{cm^{-3}}$), so trapped photons are re-emitted rather than lost to collisional de-excitation (as \citet{Goldsmith2012} show for [\ion{C}{II}]\,158\,\microm{}), and the line luminosity stays close to its optically thin value. For the Balmer lines (H$\upalpha$ and H$\upbeta$), we consider both the impacts of collisional excitation of \ion{H}{i} and recombination of \ion{H}{ii} with electrons to calculate the level populations using the cascade matrix formalism described in \citet{Raga2015}. We treat each Balmer line with its own three-level model atom, consisting of the ground state and the lower and upper levels of the transition ($n=2$ and 3 for H$\upalpha$, $n=2$ and 4 for H$\upbeta$). We set the upper-level population to reproduce the emissivity given by the cascade matrix and place the remaining atoms in the ground state, so that they do not contribute to the emission. Details of the calculation of level populations of these two emission lines can be found in Section 2.2 of \citet{rihchings2021MNRAS.503.1568R}.  In recent work by \citet{Liu2026MNRAS.547ag429L}, it is shown that \citet{Raga2015} might underestimate the total Balmer line luminosities by a factor of $\sim$2, however, as we only explore the normalized values of specific intensity in this work, our conclusions would not be impacted by the change in total luminosity.

Our level populations also neglect radiative excitation. At $z\approx2.3$ the cosmic microwave background has a temperature of $\approx$9\,K, far below the excitation energies of the FIR transitions we model, so its effect on their populations is negligible \citep{daCunha2013}. Absorption of the dust continuum can raise the excitation of FIR fine-structure levels in low-density gas close to luminous star-forming regions, where collisional rates are low. Because collisionally excited emission from such gas is weak, we expect this process to alter the faintest parts of our maps more than the bright gas that dominates our normalized maps, spectra, and luminosity fractions.

The IFU data cubes we create and analyse are the full \RADMC{} output and therefore include dust absorption and scattering along each sightline, evaluated separately at every inclination. On the contrary, luminosity values calculated from Equation~\ref{eq:luminosity} do not depend on the LOS or dust extinction and provide the intrinsic emissivities ($L/V$) in different emission lines originating due to the respective transitions. We use these emissivities to study the phases (temperature and density) and energetics of the outflowing gas, thereby connecting intrinsic physical properties from the simulation data to the emission line luminosities.

\section{Physical properties of the galaxy}
\label{sec:physical properties of the galaxy}

In Figure~\ref{fig:physical-properties}, we present the evolution of the simulated galaxy across a $\lesssim100$\,Myr time window spanning the galactic outflow event, showing face-on projections (aligned with the angular momentum axis of the gas within 6\,kpc) of five physical properties that together characterize the state of the ISM: the gas mass surface density ($\mathit{\Sigma}_{\rm gas}$), SFR surface density ($\mathit\Sigma_{\rm SFR}$), gas temperature ($T$), dust mass surface density ($\mathit\Sigma_{\rm dust}$), and stellar mass surface density of young ($<100$\,Myr) stars ($\mathit\Sigma_{\rm YS}$). The three rows correspond to $\sim$20\,Myr before the outflow, the peak of the outflow (highest mass outflow rate through a 1\,kpc shell), and $\sim$70\,Myr after the event. These five diagnostics are deliberately complementary: $\mathit\Sigma_{\rm gas}$ and $\mathit\Sigma_{\rm dust}$ trace the reservoir of material available to fuel and obscure star formation, $T$ maps where feedback has deposited its energy, and $\mathit\Sigma_{\rm SFR}$ and $\mathit\Sigma_{\rm YS}$ separate the instantaneous sites of star formation from the slightly older population whose supernovae drive the wind.\\ 
\begin{figure*}
    \centering
    \includegraphics[width = 0.9\linewidth, trim = {4cm 1cm 4cm 1cm}]{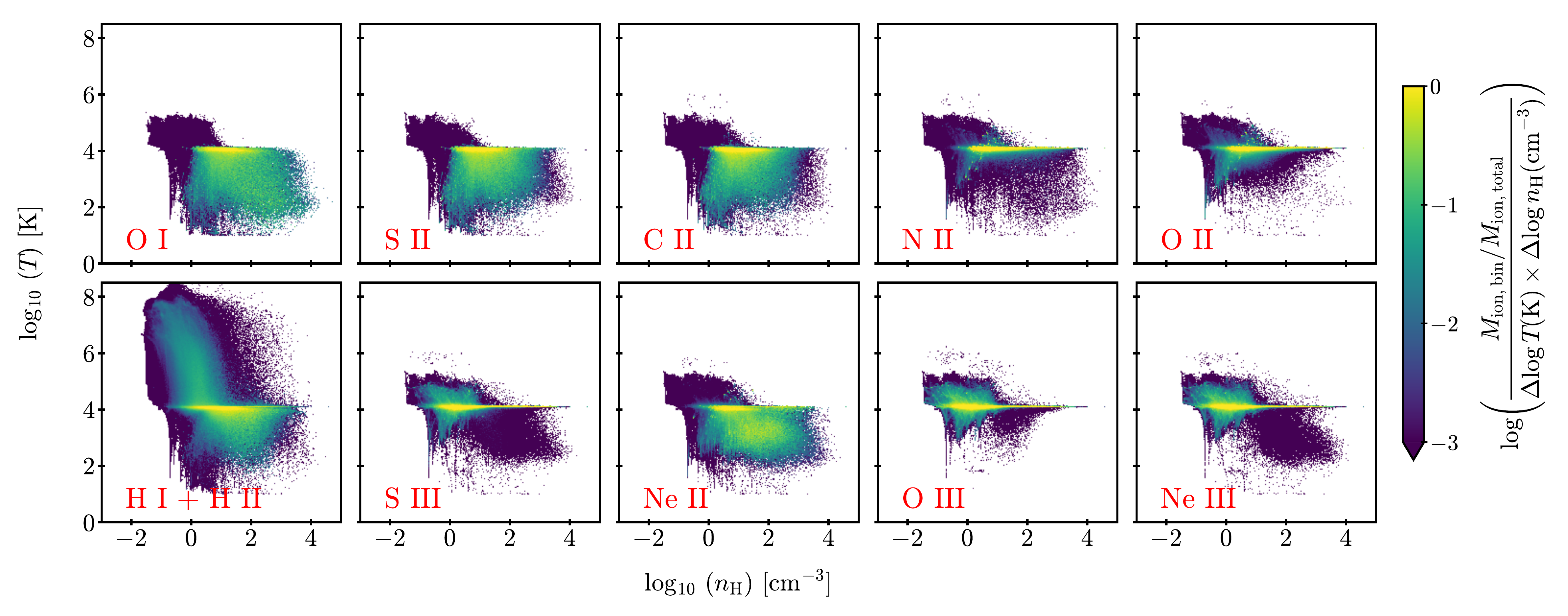}
    \caption{Temperature-density phase diagrams showing where the mass of each ion resides during the galactic outflow. Panels are arranged in ascending order of ionization energy, from top left to bottom right. Each panel shows the mass of each ion in a temperature--density bin as a fraction of the total mass of that ion in the RADMC-3D grid, divided by the bin area. Lines from the same ion share a panel, and \ion{H}{I} and \ion{H}{II} are combined in one panel normalized by their summed mass.  Neutral and singly ionized species reside mainly in cool, dense gas, whereas doubly ionized species (e.g. \ion{O}{III} and \ion{Ne}{III}) are more common in warm, diffuse gas. The horizontal feature at $T \sim 10^4$\,K marks where photoheating balances cooling in ionized gas and below which metal lines dominate the cooling. The ions shown here are responsible for some of the most efficient cooling lines in the galaxy.}
    \label{fig:152-phase-abundace}
\end{figure*}
\indent In the pre-outflow stage (top row), the galaxy maintains a coherent disc-like morphology. A spiral structure is visible in $\mathit\Sigma_{\rm gas}$, reaching high central surface densities ($\mathit\Sigma_{\rm gas} \sim 10^{9}\,\Msun{}\,{\rm kpc}^{-2}$), and the $\mathit\Sigma_{\rm SFR}$ map shows widespread star formation tracing the spiral arms out to several kpc. The dust distribution closely follows the gas, consistent with our dust model scaling with the gas-phase metal abundance, so the densest star-forming structures are also the most obscured. The temperature map shows the disc dominated by cool ($T \lesssim 10^{4}$\,K) star-forming material threaded by warmer inter-arm gas, with hotter ($T \gtrsim 10^{5}$--$10^{6}$\,K) regions confined to the disc outskirts. The young stellar surface density is smooth and centrally concentrated, already peaking within the inner kiloparsec. The rapid inflow that characterizes this epoch is feeding a growing central concentration of young stars and assembling in one place both the dense gas reservoir and the clustered supernova progenitors, whose collective feedback will launch the wind.\\
\indent At the peak of the outflow (middle row), the imprint of stellar feedback on the gas, dust, and thermal structure is significant. The central $\sim$1\,kpc is evacuated, appearing as a prominent cavity in both $\mathit\Sigma_{\rm gas}$ and $\mathit\Sigma_{\rm dust}$, with the swept-up material piled into a dense, irregular ring at the cavity boundary and filamentary spurs extending beyond it. The temperature map shows the evacuated region filled with hot ($T > 10^{7}$\,K) gas. The photo- and shock-heated interior of the super-bubble driven by overlapping supernova remnants is in sharp contrast to the cool, dense rim that confines it. The coincidence of the $\mathit\Sigma_{\rm gas}$ cavity, the $\mathit\Sigma_{\rm dust}$ cavity, and the hot interior demonstrates that the wind removes the gas along with the dust, a point with direct observational consequences where the LOS towards the central young stellar population are least obscured precisely at the peak of the outflow.\\
\indent Star formation during the outflow reveals the interplay between disruptive and compressive feedback. Star formation is strongly suppressed in the hot core, where the gas required to form stars has been physically removed. The galaxy-wide total SFR is the lowest during this phase with $\sim$180\,M$_{\odot}\,\rm yr^{-1}$, whereas before and after the outflow the galaxy has a total SFR of $\sim$230\,M$_{\odot}\,\rm yr^{-1}$ and $\sim$250\,M$_{\odot}\,\rm yr^{-1}$, respectively. Instead, $\mathit\Sigma_{\rm SFR}$ is concentrated in fragmented clumps along the perimeter of the cavity, where the outflowing front compresses the swept-up gas, consistent with observational and theoretical evidence for star formation within outflows and in gas compressed by them \citep{ma2020MNRAS.493.4315M, gallagher-sf-within-outflow2019MNRAS.485.3409G, mercedes-feliz2023MNRAS.524.3446M, mercedes-felix2024MNRAS.530.2795M}.  The young stellar component, by contrast, remains centrally concentrated and smooth. The stars that drove the event do not participate in the expulsion, leaving a compact luminous population inside an expanding shell of gas, dust, and triggered star formation. This spatial decoupling of gas and stars sets the geometry that shapes the emission line morphologies. \\
\indent By $\sim$70\,Myr after the event (bottom row), the gravitationally bound material has decelerated and re-accreted onto the central potential. The cavity is refilled by a centrally concentrated, spiral-like gas  morphology, and $\mathit\Sigma_{\rm SFR}$ exhibits an intense peak within the inner $\sim$500\,pc as the galaxy re-enters a compact starburst phase (see \citealt{Cochrane2023MNRAS.523.2409C} for the continuum observables of this stage). The temperature map retains extended warm structures at larger radii which are thermal relics of the outflow. This warm region surrounds the cool, dense, re-forming core, while the young stellar surface density is now more compact than in the pre-outflow stage, reflecting the stellar mass added by the burst and the deepened central potential. This transition from an evacuated centre to a dense star-forming nucleus suggests that stellar-feedback-driven outflows in this mass regime ($M_{\star} \approx 10^{10.5}\,\Msun{}$) may act as a primary mechanism for morphological compaction \citep{mercedes-feliz2025arXiv251019905M}.\\
\begin{figure*}
    \centering
    \includegraphics[width = 0.9\linewidth, trim = {4cm 1cm 4cm 0cm}]{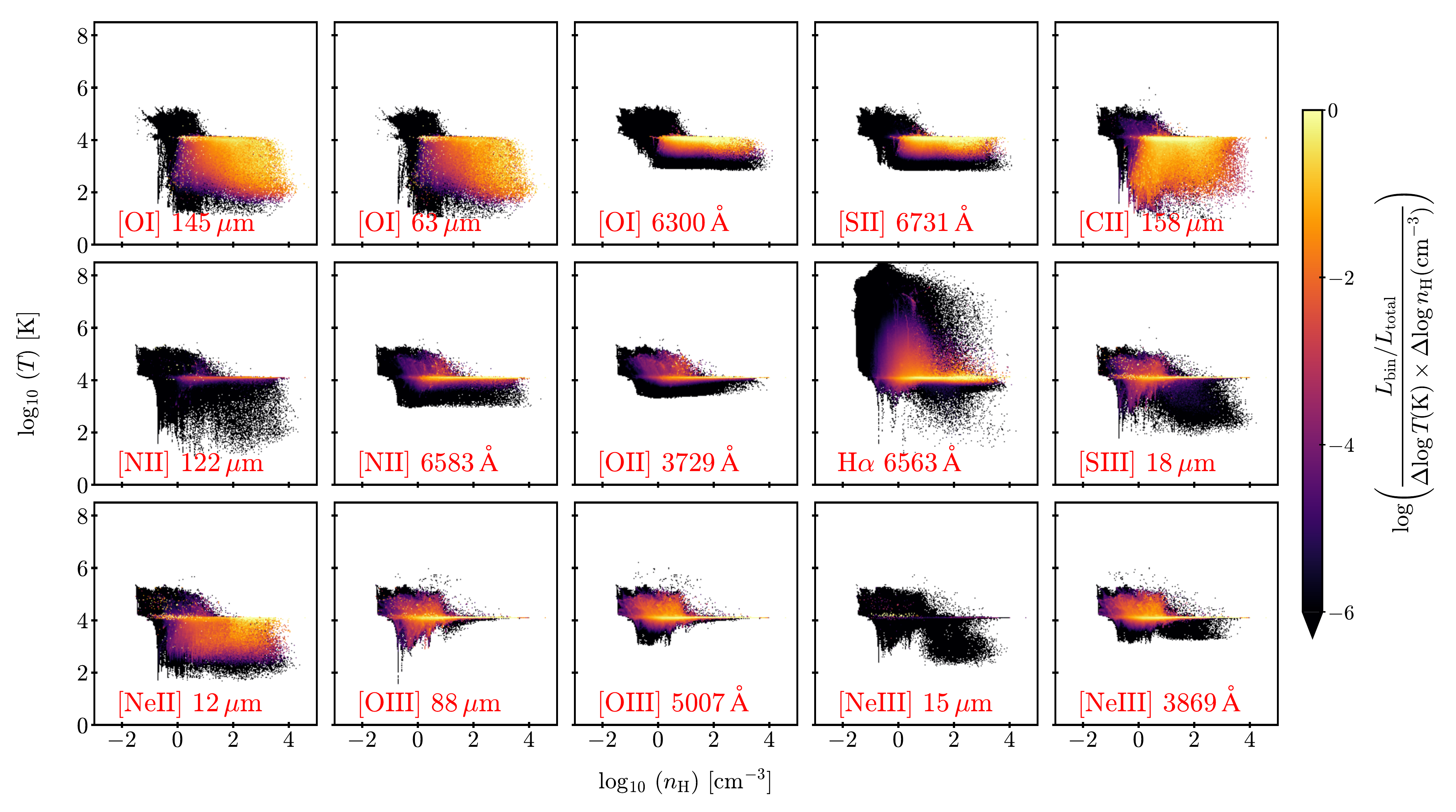}
    \caption{Luminosity-weighted temperature-density phase diagram for different emission lines during the galactic outflow (similar to Figure~\ref{fig:152-phase-abundace} but weighting each \textit{T}--\textit{n}$_{\rm H}$ bin by the corresponding luminosity relative to total for each emission line). Emission lines are arranged in ascending order of ionization energy from top-left to bottom-right. In general, a larger fraction of the luminosity of lines originating from more highly ionized species and of transitions with higher excitation energy arises in hotter gas, whereas the FIR lines of neutral and singly ionized species (e.g. [\ion{O}{i}]\,63\,\microm{}, [\ion{C}{ii}]\,158\,\microm{}) trace colder, denser gas. For a given ionized species, the optical and FIR transitions both peak near $10^{4}$\,K and differ mainly at low densities. Emission lines such as  [\ion{O}{I}]\,6300\,\r{A} and [\ion{S}{II}]\,6731\,\r{A} trace very similar phases of gas, even though they originate from different atoms and ionization states.}
    \label{fig:152-phase-lum}
\end{figure*}
\indent In this work, we build upon these physical characterizations to study the performance of various emission line tracers in identifying the distinct gas phases and kinematic components present during this transformative outflow event in this galaxy.

\section{Line emission tracing the multiphase ISM }
\label{sec:line emission tracing the multiphase ISM}

\subsection{Tracing the temperature-density phase diagram}
\label{subsec:phase diagram}

The temperature–density ($T$–$n_{\text{H}}$) phase distributions in Figure~\ref{fig:152-phase-abundace} illustrate the multiphase nature of the ISM and the diagnostic power of various emission line tracers during the peak outflow. These distributions are weighted by mass, so that each bin of temperature and density shows the fraction of the total mass of each ion in the grid that resides in that bin, normalized by the bin area. From top left to bottom right the ions are arranged in ascending order of ionization potential, revealing a clear physical stratification where neutral and singly ionized species, such as \ion{O}{I}, \ion{S}{II}, \ion{C}{II}, \ion{N}{II}, and \ion{Ne}{II},  are most prevalent in the low-temperature ($T < 10^4$\,K) and high-density ($n_{\text{H}} > 10$\,cm$^{-3}$) regions. Conversely, higher ionization states like \ion{S}{III}, \ion{O}{III}, and \ion{Ne}{III} are more prevalent in the high-temperature ($T > 10^4$\,K) and low-density ($n_{\text{H}} < 1$\,cm$^{-3}$) regimes, confirming their role as primary tracers of the diffuse, photo-, and shock-heated outflowing gas.\\
\indent A prominent feature across all panels is the horizontal saturation line at $T \sim 10^4$\,K, where atomic cooling becomes highly efficient and below which gas is sufficiently cool to form stars. Notably, the phase space during the outflow event exhibits a narrower range of gas densities compared to the periods before and after the event (see Figures \ref{fig:appendix-151-phase-abundace} and \ref{fig:appendix-155-phase-abundace}). This lack of high-density gas ($\log(n_{\text{H}}/\text{cm}^{-3}) \gtrsim 2$) reflects the physical evacuation of the dense central region seen in the morphological maps. While H$\upalpha$ provides a global view of the ionized ISM, the forbidden lines act as precision filters; the transition from low-to-high ionization potential species captures the shift from the cold neutral medium to the energetic, lower-density phases associated with the feedback-driven wind. \\
\indent Figure~\ref{fig:152-phase-lum} presents the luminosity-weighted $T$–$n_{\text{H}}$ phase diagrams for the selected suite of fifteen emission lines during the peak of the galactic outflow. Similar to the mass-weighted distributions in Figure~\ref{fig:152-phase-abundace}, the emission lines are arranged in ascending order of ionization potential, but now we weight each bin by its fractional luminosity relative to the total emission for that specific transition ($L_{\text{bin}}/L_{\text{total}}$). This weighting provides a more direct comparison to observational datasets by highlighting the physical conditions that dominate the luminosity of each tracer.
The gas phase that dominates the luminosity of each tracer depends on both the ionization state of the emitting species and the excitation energy of the transition. FIR transitions of neutral and singly ionized species, such as [\ion{O}{i}]\,63\,\microm{} and [\ion{C}{ii}]\,158\,\microm{}, and low-excitation transitions such as [\ion{Ne}{ii}]\,12.8\,\microm{}, preferentially trace the comparatively colder ($T\lesssim10^{4}$\,K) and denser ($n_{\rm H}\gtrsim1\,\mathrm{cm^{-3}}$) gas phases. In contrast, the optical and ultraviolet (UV) transitions of more highly ionized species trace the more diffuse, high-temperature components of the interstellar medium. Although the optical and UV transitions of doubly ionized species, such as [\ion{O}{iii}]\,5007\,\r{A} and [\ion{Ne}{iii}]\,3869\,\r{A}, extend to higher temperatures in Figure~\ref{fig:152-phase-lum} than their FIR counterparts, this extension carries a negligible share of their luminosity. Between 98 and 100~per cent of the luminosity of both [\ion{O}{iii}] and both [\ion{Ne}{iii}] transitions arises between $10^{4}$ and $3\times10^{4}$\,K, and gas above $10^{5}$\,K contributes even less. The contrast between, e.g., [\ion{O}{iii}]\,5007\,\r{A} and [\ion{O}{i}]\,63\,\microm{} therefore reflects the ionization state of the emitting species more than the energy of the transition.\\
\indent This phase-space stratification underscores the necessity of multi-wavelength IFU coverage to fully characterize the outflow. While FIR lines effectively map the dense, neutral material being swept up, the optical and UV transitions provide the most reliable constraints on the energetics and kinematics of the warm ionized, volume-filling phase of the galactic wind. The luminosity phase distributions also reveal notable degeneracies and unique diagnostic capabilities across the multi-wavelength suite. For instance, [\ion{O}{I}]\,6300\,\r{A} and [\ion{S}{II}]\,6731\,\r{A} trace remarkably similar phases of gas despite originating from different elements and ionization states, suggesting they can be used interchangeably to probe specific density–temperature regimes in the ionized-neutral interface. We see the same similarity between [\ion{N}{ii}]\,6583\,\r{A} and [\ion{O}{ii}]\,3729\,\r{A} as well.

\begin{figure*}
    \centering
    \includegraphics[width = 0.88\linewidth,
    trim = {8cm 7cm 7cm 7cm}]{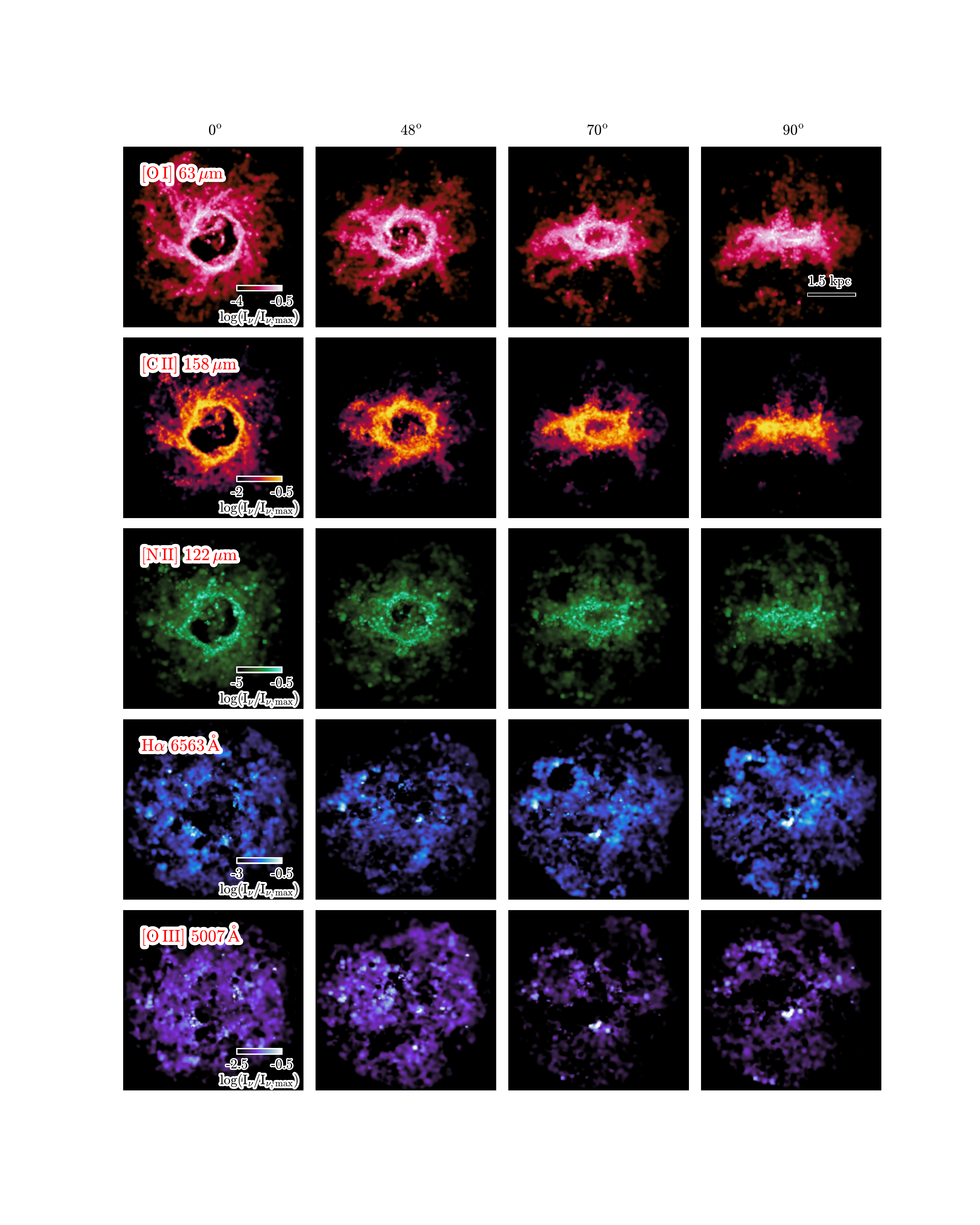}    
    \caption{Velocity-integrated images of the simulated galaxy during the stellar feedback-driven outflow, as seen in different emission lines and at different inclination angles, from face-on (left) to edge-on (right). Each map is normalized to the maximum intensity of the respective line, with the displayed dynamic range indicated by the colour bar in the first column. From top to bottom, emission line maps are presented in order of increasing ionization potential. FIR lines primarily trace the ring-like morphology of the co-planar component of the outflow, while optical and UV lines tend to show clumpier morphologies and sometimes off-planar emission from the outflow. The impact of inclination angle on emission line maps is different at different wavelengths due to dust attenuation and scattering effects. Nebular lines from singly and doubly ionized atoms (e.g. [\ion{O}{III}]\,5007\,\r{A}) are attenuated by dust, particularly near edge-on LOS. }
    \label{fig:152-5lines-all-incl-images}
\end{figure*}

Among the emission lines we explore, [\ion{C}{II}]\,158\,\microm, H$\upalpha$, and [\ion{O}{III}]\,5007\,\r{A} have been studied in \citet{Howatson2025} with idealized simulations of isolated galaxies undergoing stellar feedback-driven outflows. In this study they see a range of gas densities and temperatures in the outflow traced by different emission lines similar to what we see in Figure~\ref{fig:152-phase-abundace}. However, in their simulations, [\ion{C}{II}]\,158\,\microm{} traces lower densities compared to the outflow we study in this paper. In a similar study, \citet{rihchings2021MNRAS.503.1568R} explore the gas phases traced by a similar set of emission lines in an idealized AGN-driven outflow. Despite the very different types of simulations, we observe a similar range in gas temperatures and densities traced by the emission lines in Figure~\ref{fig:152-phase-lum}. One of the most prominent features in both studies is the optical transitions, e.g., [\ion{O}{I}]\,6300\,\r{A}, [\ion{S}{II}]\,6731\,\r{A}, [\ion{N}{II}]\,6583\,\r{A}, originating from a narrow temperature range around $\sim$10$^4\,$K in gas with a broad range of densities ($n_{\rm H}\sim 1$--$10^{4}\,\rm cm^{-3}$). The FIR transitions from the same ions originate from a much wider range of gas temperature, with lower limits reaching $\sim$100\,K. However, some FIR emission lines (especially those tracing the neutral medium such as [\ion{O}{I}]\,145\,\microm, [\ion{O}{I}]\,63\,\microm, [\ion{C}{II}]\,158\,\microm) in Figure~\ref{fig:152-phase-lum} in our paper are brighter at a higher density of $\sim$10$^3\,\rm cm^{-3}$ compared to \citet{rihchings2021MNRAS.503.1568R}. We also see weaker emission in [\ion{Ne}{III}]\,15\,\microm{} compared to what they find, where only the gas very close to $\sim$10$^4\,$K is luminous in this line. The Balmer lines trace a similar range of temperature and density between the two studies, even though the outflows are driven by different mechanisms. We also see a similar range of density and temperature traced by [\ion{C}{ii}]\,158\,\microm{} in Figure~\ref{fig:152-phase-lum} compared to the study of [\ion{C}{ii}]\,158\,\microm{} emission in \citet{liu2026ApJ..1007..123L} for a suite of high-redshift FIRE-2 simulations at $5\lesssim z\lesssim6$, using a pipeline combining SKIRT and CLOUDY for photoionization and emission modelling.

\subsection{Velocity-integrated emission line maps}
\label{subsec:velocity-integrated emission line maps}

In Figure~\ref{fig:152-5lines-all-incl-images}, we present velocity-integrated surface brightness maps of the simulated galaxy during the peak of the stellar feedback-driven outflow, displayed across four inclination angles (i=0$^{\circ}$, 48$^{\circ}$, 70$^{\circ}$, 90$^{\circ}$). We show five representative emission lines from a suite of fifteen lines in Figure~\ref{fig:152-5lines-all-incl-images}; the rest are presented in the Appendix (Figure~\ref{fig:appendix-152-alllines-all-incl-images}). The images are visualized with different lower bounds in surface brightness to optimize the dynamic range in each case. From top to bottom, maps are presented in order of increasing ionization potential of the ions. 

These maps reveal a morphological divergence between the FIR transitions and the optical nebular lines. The FIR lines, specifically [\ion{O}{i}]~63\,\microm{}, [\ion{C}{ii}]~158\,\microm{}, and [\ion{N}{ii}]~122\,\microm{}, primarily trace a coherent, ring-like morphology in the co-planar component of the galaxy. This structure represents the gas compressed at the outflow front within the galactic disc, surrounding the central 1\,kpc cavity evacuated by stellar feedback. As the inclination increases towards edge-on ($90^{\circ}$), these FIR tracers maintain a relatively high surface brightness concentrated within the flattened disc mid-plane, highlighting the dense, mass-loading component of the co-planar galactic wind. However, as these three lines all arise from low-ionization species, the contrast with the optical lines could in principle reflect the ionization state of the emitting gas rather than the wavelength regime of the transition. The [\ion{O}{iii}]~88\,\microm{} maps in the Appendix (Figure~\ref{fig:appendix-152-alllines-all-incl-images}) provide a direct test to resolve this degeneracy. This high-ionization FIR line shows a ring structure similar to the low-ionization FIR lines, whereas the optical [\ion{O}{iii}]~5007\,\AA{} emission from the same ion does not, so the divergence in the morphology tracks the wavelength regime of the transition more than the ionization state of the emitting gas.

In contrast, the optical recombination line H$\upalpha$ and the high-ionization transition  [\ion{O}{III}]\,5007\r{A} exhibit significantly clumpier and more extended morphologies, including prominent off-planar emission. At high inclinations (70$^{\circ}$ and 90$^{\circ}$), these lines reveal the vertical extent of the ionized outflow, with ionized gas reaching several kiloparsecs above the midplane. However, the surface brightness of these optical lines is heavily influenced by dust attenuation and scattering effects, which are most severe near the dense disc midplane. This is particularly evident in the [\ion{O}{III}]\,5007\r{A} maps, where central emission is suppressed compared to the FIR counterparts, yet bright off-plane clumps of ionized gas remain visible. The contrast between the symmetric FIR rings and the asymmetric, dust-extinguished optical emission underscores the critical role of multi-wavelength observations in fully characterizing the multiphase geometry and energetics of galactic outflows.

\begin{figure*}
    \centering
    \includegraphics[width = \linewidth]{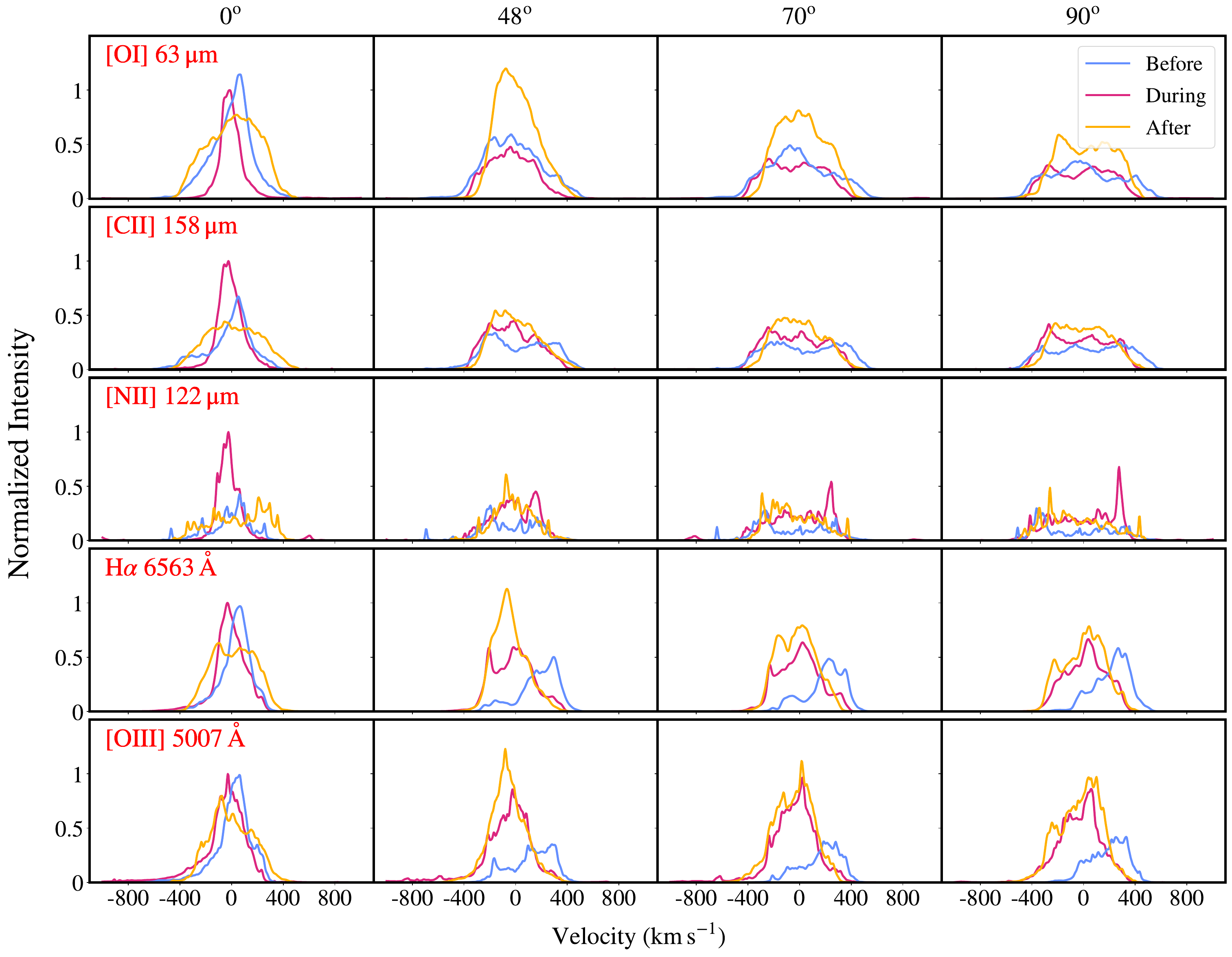}
    \caption{Spatially-integrated spectra before (blue), during (magenta), and after (yellow) the global outflow. Each row corresponds to a given emission line at a different LOS, from perfect face-on (left) to perfect edge-on (right). From top to bottom, emission line spectra are presented in order of increasing ionization potential. Spectra for each emission line (all inclinations and evolutionary phases) are normalized with respect to the peak intensity at the face-on LOS during the outflow. Negative velocity refers to blue-shifted emission. The peak intensity is highest in the face-on LOS during the outflow event for most emission lines, getting broadened towards the edge-on LOS. In the optical transitions of all atoms, we observe a redward shift in the spectra before the outflow event, indicating asymmetric hotter gas components that are then swept away during the outflow and smoothed out at later stages. In most emission lines, the galaxy is brighter during and after the outflow compared to before the outflow. In the spectra of optical lines such as H$\upalpha$ and [\ion{O}{iii}]\,5007\,\r{A} the line brightness from face-on LOS is similar before and during the outflow; however, in all other LOS, they are brightest after the outflow. }
\label{fig:spectra-all-line-all-snaps}
\end{figure*}

\begin{figure}
    \centering
    \begin{subfigure}[b]{0.43\textwidth}
        \centering
        \vspace{0.5cm}
        \includegraphics[width=\textwidth,trim = {1cm 0.6cm 1cm 1cm}]{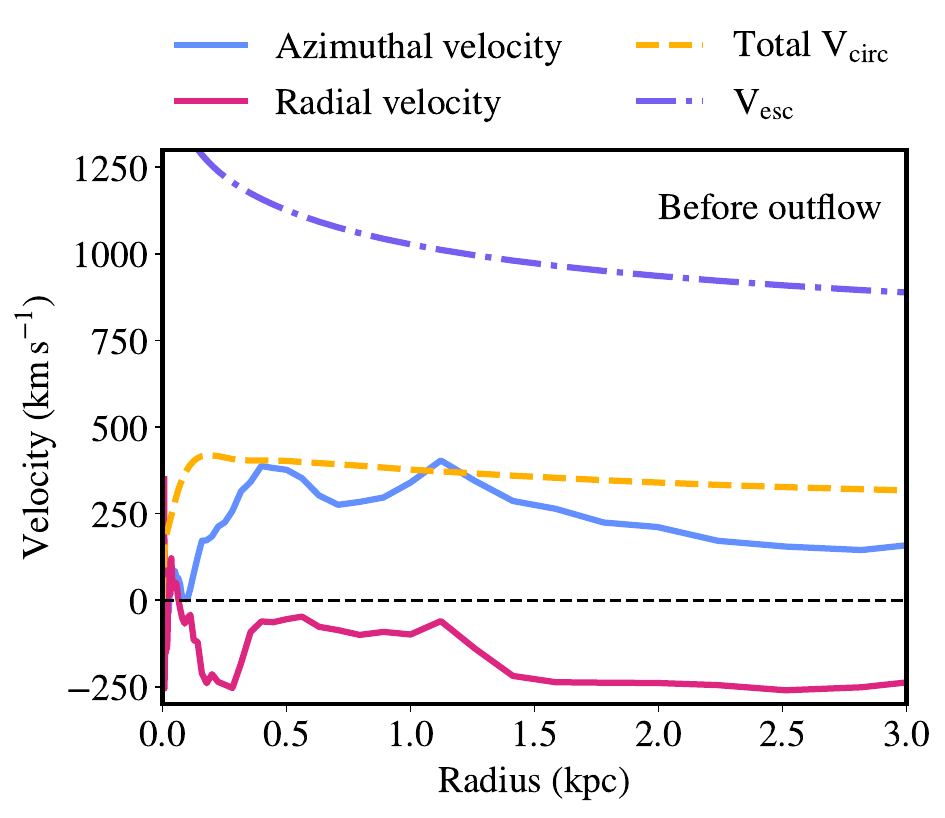}
        \label{fig:plot1}
    \end{subfigure}
    \hfill % adds horizontal space between subfigures
    \begin{subfigure}[b]{0.43\textwidth}
        \centering
        \includegraphics[width=\textwidth,trim = {1cm 0.6cm 1cm 1cm}]{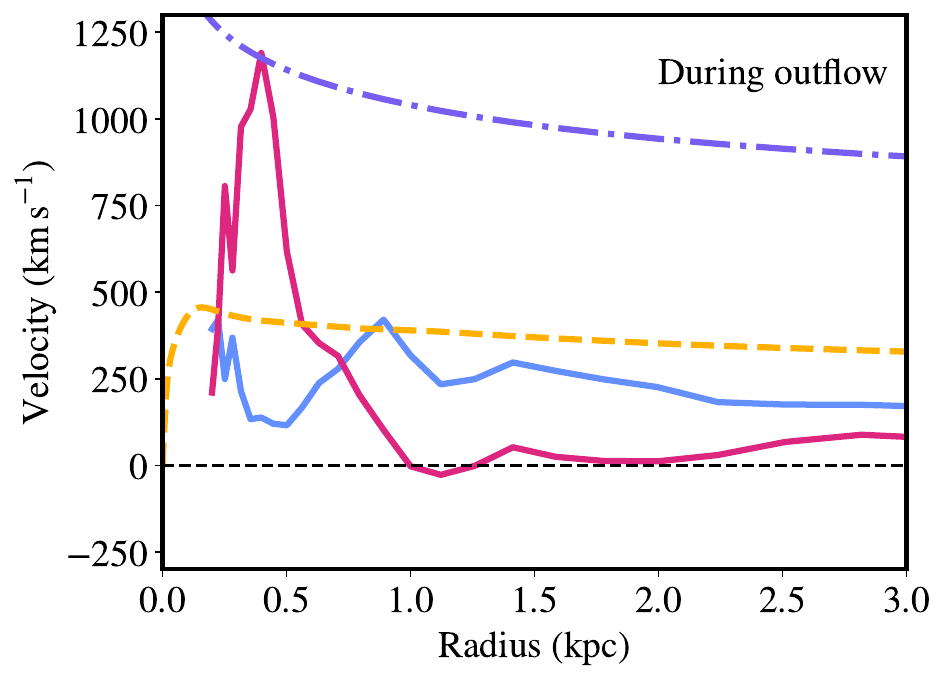}
        \label{fig:plot-sub2}
    \end{subfigure}
    \begin{subfigure}[b]{0.43\textwidth}
        \centering
        \includegraphics[width=\textwidth,trim = {1cm 0.6cm 1cm 1cm}]{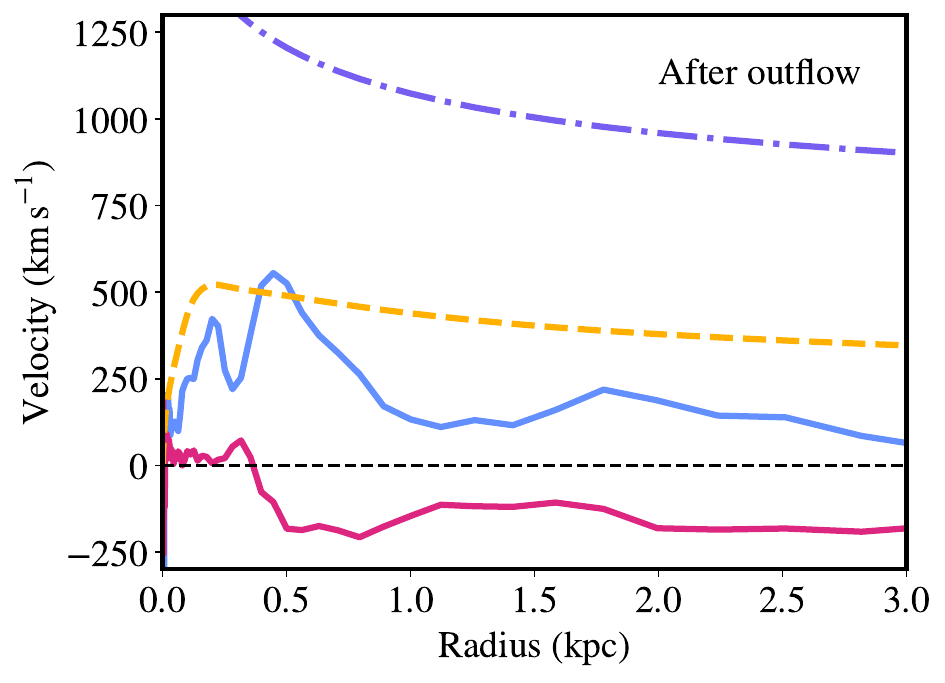}
        \label{fig:plot-sub3}
    \end{subfigure}
    \caption{Gas azimuthal velocity (blue) and radial velocity (magenta), compared to the circular velocity for the total enclosed mass (yellow dashed) and the escape velocity from the spherically averaged potential of all mass within $R_{\rm vir}$ (purple dot-dashed), as a function of distance from the centre of the galaxy before (top), during (middle), and after (bottom) the outflow event. The radial velocity reaches $>$\,1000\,\kmps{} in the central 0.5\,kpc region during the outflow event, but remains below the escape velocity everywhere except at its peak near 0.4\,kpc, while the inflow component dominates before and after the outflow. The azimuthal velocity can reach up to $\sim$400\,\kmps{} before and during the outflow event and $\sim$550\,\kmps{} after the event, owing to the circular velocity rapidly increasing due to the compact starburst when the galaxy reforms after the outflow.}
    \label{fig:combined_rotation-vs-outflow-plots}
\end{figure}

\begin{figure*}
    \centering
    \includegraphics[width = \linewidth,
    trim = {0cm 0.5cm 0cm 0.cm}]{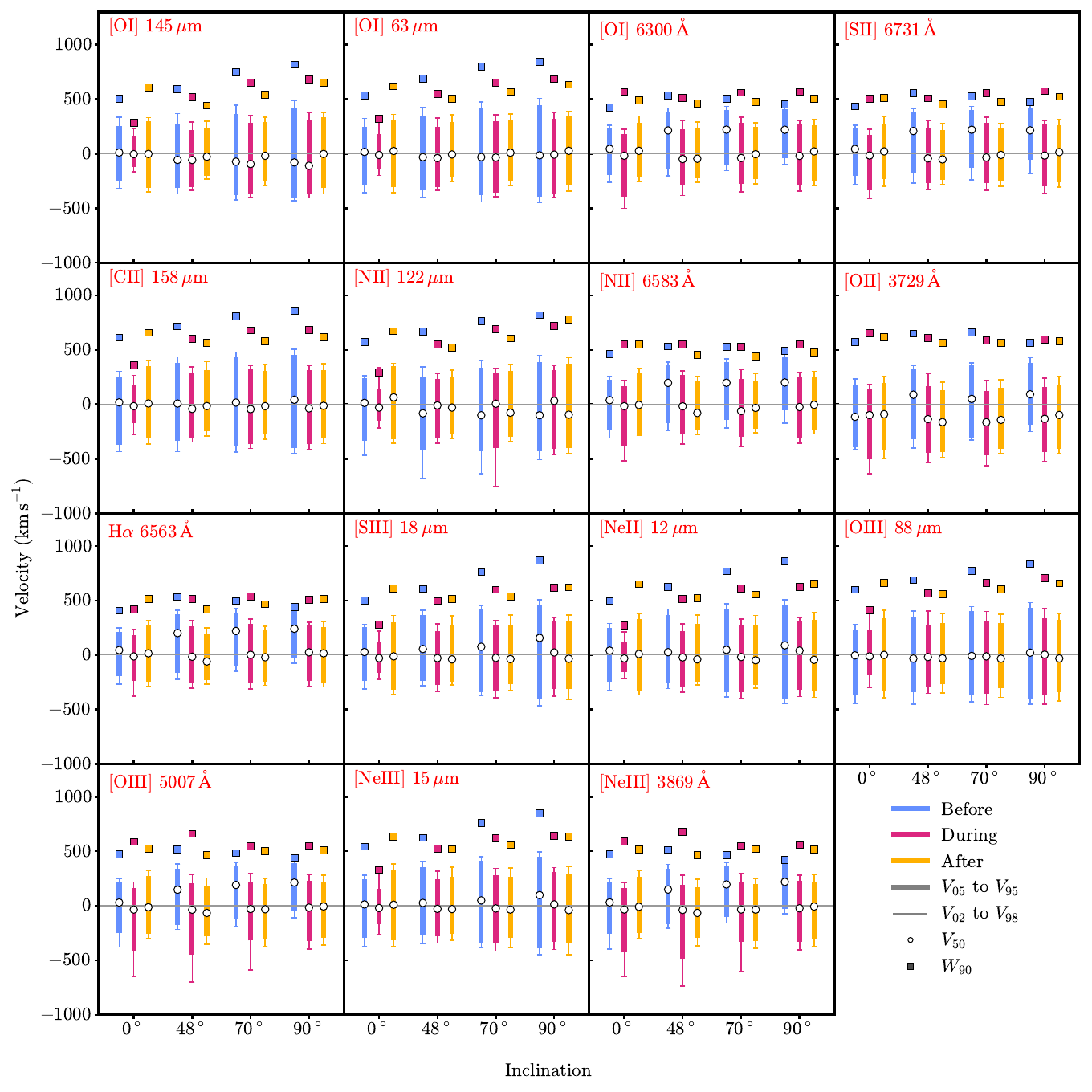}
    \caption{Non-parametric velocity widths of the spatially-integrated spectra as a function of inclination, before (blue), during (magenta), and after (yellow) the outflow. Each panel shows one emission line, and all panels share the same velocity axis. The three epochs are offset horizontally at each inclination. Open circles mark the median velocity $V_{50}$, thick bars the 5th to 95th percentile range ($V_{05}$ to $V_{95}$), and thin bars with caps the 2nd to 98th percentile range ($V_{02}$ to $V_{98}$) of the cumulative flux. Filled squares give the width $W_{90}=V_{95}-V_{05}$ on the same axis. The [\ion{S}{ii}] and [\ion{O}{ii}] widths include the second doublet component. The grey horizontal line marks zero velocity. Velocities are relative to the rest wavelength of each line and are measured within $|v|<1000$\,\kmps{} from spectra with 5\,\kmps{} sampling and no noise or instrumental broadening. The widths of the infrared fine-structure lines increase towards edge-on inclinations before and during the outflow, whereas the optical and UV lines show no systematic trend with inclination. After the outflow, $W_{90}$ is in general similar for face-on and edge-on LOS, which indicates a high level of turbulence at this stage.}
    \label{fig:nonparametric-widths}
\end{figure*}

\subsection{Spatially-integrated spectra}
\label{subsec:spatially-integrated spectra}

The spatially-integrated spectra in Figure~\ref{fig:spectra-all-line-all-snaps} provide a direct look at the kinematic history of the galaxy as it evolves through the outflow event. From top to bottom, different rows present different emission lines in the order of their ionization potential, and from left to right, the inclination gradually goes from a face-on ($0^{\circ}$) to an edge-on ($90^{\circ}$) view. Each panel shows the galaxy spectra for three distinct phases: before (blue), during (magenta), and after (yellow) the outflow event. We present five representative emission lines in Figure~\ref{fig:spectra-all-line-all-snaps} and the full set of spectra are presented in the Appendix (Figure~\ref{fig:appendix-spectra-all-line-all-snaps-2}) for the dominant cooling lines in the galaxy. All specific intensities are normalized with respect to the peak intensity of the respective line during the outflow for comparison. Different emission lines can trace rather different kinematic components of the galaxy depending on their ionization potential. Nonetheless, there is a clear trend for increasingly broadened line profiles across the IR lines of all species as we move from a face-on ($0^\circ$) to an edge-on ($90^\circ$) orientation. This is the expected signature of the galactic rotational velocity vector increasingly aligning with our LOS. \\
\indent In the top row, the [\ion{O}{I}] 63\,\microm{} fine-structure line arises from neutral atomic gas and, with a critical density of $\sim$$5\times10^{5}\,\mathrm{cm^{-3}}$, preferentially traces the warm, dense neutral medium and the surfaces of photo-dissociation regions where far-UV radiation from young stars heats the gas. Because neutral oxygen is rapidly ionized in HII regions and charge-exchange keeps its ionization state locked to that of atomic hydrogen, [\ion{O}{I}] emission maps the reservoir of dense neutral material available for star formation rather than the ionized phases stirred up most violently by feedback. In our spectra, the face-on [\ion{O}{I}]\,63\,\microm{} profile is narrow and peaks during the outflow, consistent with dense neutral gas in the disc being compressed and heated by supernova-driven shocks, while the pronounced broadening towards edge-on LOS reflects the rotational velocity field of the neutral disc rather than fast outflowing material. The relative brightening of [\ion{O}{I}] after the outflow suggests that the dense neutral phase is replenished or re-heated once swept-up material begins to cool and settle, marking this line as a tracer of the recovering star-forming ISM rather than of the wind itself.\\
\indent The [\ion{C}{II}]\,158\,\microm{} line is a multiphase tracer with an ionization potential of 11.3\,eV, below that of hydrogen. Singly ionized carbon coexists with the cold and warm neutral media, PDRs, and the diffuse ionized gas, making [\ion{C}{II}] a probe of the bulk of the ISM mass budget rather than any single phase. Its low excitation temperature ($\sim$90\,K) and modest critical densities ($\sim$$10^{3}\,\mathrm{cm^{-3}}$ for collisions with H, lower for electrons) mean it responds to gas across several orders of magnitude in density and temperature, and it is a dominant coolant of the neutral ISM. This phase-agnostic character is visible in the spectra where the [\ion{C}{II}] profiles are the least morphologically variable across evolutionary stages. This line retains substantial flux before, during, and after the outflow at all inclinations, because the line integrates over both the perturbed and quiescent components of the gas. The sharp face-on peak during the outflow indicates that even this composite tracer picks up the column of swept-up neutral and mildly ionized material along the wind axis, while the double-horned structure that emerges edge-on is dominated by disc rotation, an indication that [\ion{C}{II}] kinematics at low spectral resolution can conflate outflow signatures with the underlying disc velocity field.\\
\indent Because the ionization potential of nitrogen (14.5\,eV) exceeds that of hydrogen, the [\ion{N}{II}]\,122\,\microm{} line arises exclusively from ionized gas, and its low critical density ($\sim$$300\,\mathrm{cm^{-3}}$) makes it a clean tracer of the diffuse, low-density warm ionized medium rather than of compact HII regions. It therefore isolates the low-excitation ionized phase, gas photoionized by leaked Lyman-continuum photons and is frequently used to correct [\ion{C}{II}] for its ionized-gas contribution. Among the spectra we present, [\ion{N}{II}] is the clumpiest and most stochastic of the five lines, reflecting the small number of discrete, low-density ionized structures that dominate its luminosity; individual clumps of photoionized gas imprint narrow velocity components on the integrated profile. The line brightens noticeably during the outflow, with distinct high-velocity spikes appearing at inclined LOS, consistent with the wind generating fresh volumes of diffuse ionized gas at the outflow boundary. 

H$\upalpha$ recombination emission scales with the rate of hydrogen-ionizing photons and, for gas photoionized by young stars, provides the canonical instantaneous ($\lesssim$10\,Myr) star formation rate indicator, weighted by the emission measure towards dense HII regions and the warm ionized medium. In our spectra, the face-on H$\upalpha$ brightness is comparable before and during the outflow, indicating that the burst of star formation responsible for launching the wind was already underway in the pre-outflow snapshot and that the outflow itself does not immediately quench the ionizing photon budget. The redward-skewed pre-outflow profile, shared by the other optical transitions, traces an asymmetric distribution of hotter ionized gas that the wind subsequently sweeps up and smooths out. Most strikingly, H$\upalpha$ is brightest after the outflow at all inclined LOS, which points to continued star formation once the gas disturbed by the outflow begins to re-accrete. The strong inclination dependence of the profile shape additionally reflects dust attenuation and the disc velocity field, both of which complicate the recovery of outflow kinematics from H$\upalpha$ alone.\\
\indent Producing O$^{++}$ requires photons above 35.1\,eV, so the [\ion{O}{III}]\,5007\,\r{A} line traces the most highly excited photoionized gas in the galaxy, regions dominated by the hardest stellar radiation from young massive stars. It is consequently the line most tightly coupled to the energetics of the feedback event itself rather than to the bulk ISM. In our spectra, [\ion{O}{III}]\,5007\,\r{A} shows one of the strongest evolutionary contrasts in profile shape. The redward-shifted pre-outflow component of hot gas hosting \ion{O}{III} ions is erased during the event, and the line develops broad blue wings during the outflow, direct evidence of high-excitation material accelerated along the wind. The comparatively high flux during and after the outflow event also indicates an enrichment of this higher-ionization state of oxygen due to the intense stellar radiation during the outflow. 

\subsection{Dynamical properties of the galaxy}
\label{subsec:dynamical properties}

Figure~\ref{fig:combined_rotation-vs-outflow-plots} compares the mass-weighted azimuthal (blue solid line) and radial (magenta solid line) velocity profiles of the gas against the circular velocity (yellow dashed line) implied by the total enclosed mass as a function of distance from the galaxy centre, and the escape velocity (purple dash-dotted) from the spherically averaged potential of all mass within $R_{\rm vir}$. Here we compare the three evolutionary stages to aid in the interpretation of the kinematic signatures traced by different emission lines. \\
\indent Before the outflow, the galaxy is in an accretion-dominated state: the radial velocity is negative at nearly all radii, settling to a coherent inflow of $\sim$200--250\,\kmps{} beyond $\sim$1.5\,kpc, while the azimuthal velocity of $\sim$100--400\,\kmps{} falls short of the circular velocity of $\sim$400\,\kmps{} across most radii. The gas is therefore substantially rotationally under-supported, consistent with a system in which rapid inflow is feeding the compact central starburst rather than settling into an equilibrium disc. This pre-outflow configuration is precisely the condition that assembles the dense gas reservoir which fuels the collective star formation launching the wind.
\begin{figure*}
    \centering
    \includegraphics[width = \linewidth,
    trim = {0cm 0.5cm 0cm 0.5cm}]{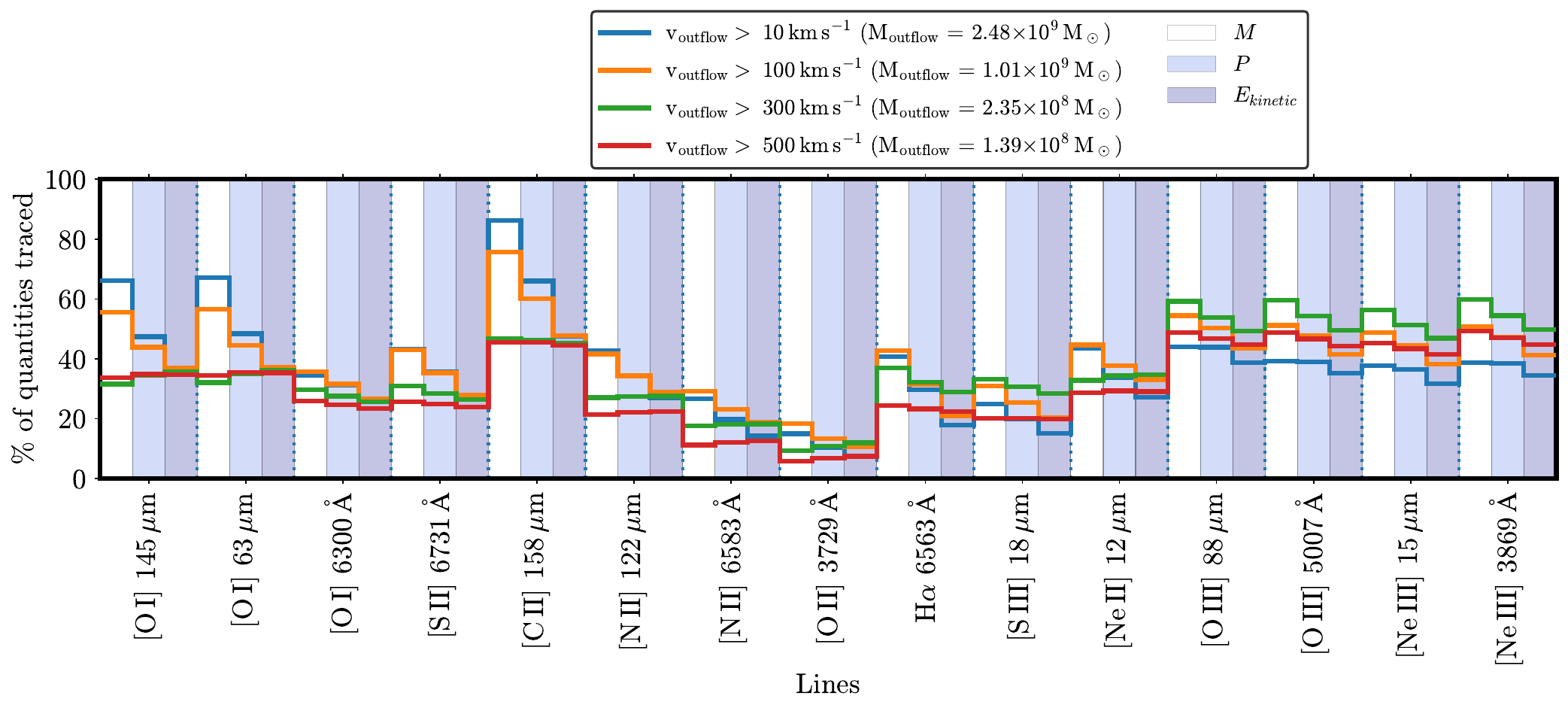}
    \caption{Fractions of total mass (white), momentum (light-blue), and kinetic energy (light-purple) of the outflow traced by luminous gas in each emission line. Different coloured solid lines show different radial-velocity thresholds used to define the outflow, from gas with radial velocity $>$10\,\kmps{} (blue) to $>$500\,\kmps{} (red). Here, luminous gas in a specific emission line is defined as the gas that contributes 99~per cent of the total luminosity of the outflow in the respective line. The emission lines are ordered based on increasing ionization potential. The outflowing component of the galaxy consists of multiple phases of gas that are traced by different emission lines. Emission lines originating from colder gas (e.g. [\ion{O}{I}]\,145\,\microm, [\ion{O}{I}]\,63\,\microm, [\ion{C}{II}]\,158\,\microm) tend to be better tracers of the slower component of the outflow, while lines with higher ionization potential (e.g. [\ion{O}{III}] 5007\,\r{A}, [\ion{Ne}{III}]\,3869\,\r{A}) are more efficient tracers of mass, momentum, and energy of the higher-velocity outflow components. [\ion{C}{ii}]\,158\,\microm{} traces the highest fraction of mass in the outflow for low to moderate velocity components.}
    \label{fig:fractions-traced-total}
\end{figure*}   
During the outflow, the kinematics of the central region invert dramatically. The radial velocity reverses compared to the pre-outflow state and exceeds $\sim$1000\,\kmps{} within the central $\sim$0.5\,kpc. This outward radial velocity is roughly twice the local circular velocity (and comparable to the escape velocity), before declining steeply with radius to near zero by $\sim$1\,kpc. The mass-weighted outflow signature is thus confined to the launching region at this snapshot, with the wind decelerating as it propagates outwards; beyond $\sim$2\,kpc the net radial motion is barely positive, indicating that the outflow has not yet impacted these regions (in a mass-weighted  sense) and has possibly halted. Notably, rotation persists throughout the event as the azimuthal velocity retains its $\sim$200--400\,\kmps{} amplitude at all radii, so the wind is launched from within a still-rotating gas structure rather than replacing it.\\
\indent After the outflow, the galaxy returns to an inflow-dominated state qualitatively resembling the pre-outflow configuration, but creating a deeper gravitational potential. The peak circular velocity rises from $\sim$450 to $\sim$500\,\kmps{}, reflecting the stellar mass added by the compact starburst that accompanied the event. The recovered inflow is somewhat weaker ($\sim$100--200\,\kmps{}) than before the outflow, and the azimuthal velocity now peaks at $\sim$550\,km\,s$^{-1}$ at small radii, tracking the steepened inner rotation curve. Taken together, the three panels describe an evolution of the central kiloparsec consisting of inflow, outflow, and re-accretion onto a more concentrated mass, completed without ever unbinding the rotating gas structure at larger radii. This is the driver of the emission-line evolution in Figure~\ref{fig:spectra-all-line-all-snaps} where the $>1000$\,\kmps{} central outflow is probed by the broadened and blue-shifted line profiles during the event, while the return to the inflow-dominated phase explains why the post-outflow spectra revert to disc-dominated shapes. However, comparing fifteen lines by eye is difficult, and the profiles are often asymmetric, double-horned, or have faint wings, so a single Gaussian width describes them poorly.\\
\indent Figure~\ref{fig:nonparametric-widths} therefore summarizes the widths of the spatially integrated spectra with non-parametric linewidth measurements. Here $V_{p}$ is the velocity at which the normalized cumulative flux reaches $p$ per cent, and the linewidth $W_{90}=V_{95}-V_{05}$ contains the central 90 per cent of the flux and, unlike an FWHM, it also responds to faint wings of the spectra. The spectra we produce have 5\,km\,s$^{-1}$ sampling and no noise or instrumental broadening, and negative pixels are set to zero before measuring within $|v|<1000$\,km\,s$^{-1}$. Before the outflow, $W_{90}$ of the eight infrared fine-structure lines rises with inclination in every case, from 500 to 610\,km\,s$^{-1}$ (face-on) to 820 to 870\,km\,s$^{-1}$ (edge-on), with nearly symmetric $V_{05}$ and $V_{95}$ at $90^{\circ}$, as expected for rotation-dominated profiles. The seven remaining optical and UV lines keep $W_{90}$ between 410 and 530\,km\,s$^{-1}$ at all inclinations, but their $V_{50}$ moves from $30$ to $45$\,km\,s$^{-1}$ (face-on) to $150$ to $240$\,km\,s$^{-1}$ at $48^{\circ}$ to $90^{\circ}$ which is the redward skew seen in Figure~\ref{fig:spectra-all-line-all-snaps}. \\
\indent During the outflow, $W_{90}$ of the infrared lines falls to 270 to 410\,km\,s$^{-1}$ (face-on), 30 to 50 per cent below the pre-outflow values, and rises to 620 to 720\,km\,s$^{-1}$ (edge-on). The optical and UV lines stay broad at all inclinations, with $W_{90}=420$ to 680\,km\,s$^{-1}$. In the face-on LOS, they have a blue wing, with $V_{02}$ between $-380$ and $-650$\,km\,s$^{-1}$ compared with $-170$ to $-300$\,km\,s$^{-1}$ for the infrared lines. After the outflow, $W_{90}$ of the infrared lines is smallest at $48^{\circ}$ in all eight cases (440 to 560\,km\,s$^{-1}$) and comparably larger in face-on (610 to 670\,km\,s$^{-1}$) and edge-on (620 to 780\,km\,s$^{-1}$) LOS, while the optical and UV lines remain between 420 and 550\,km\,s$^{-1}$. Each value is a single measurement on one snapshot of one galaxy and carries no statistical uncertainty, so small differences between neighbouring points should not be interpreted. Flux beyond the velocity window is not included. The [\ion{S}{ii}]\,6731\,\r{A}\ and [\ion{O}{ii}]\,3729\,\r{A}\ lines each have a second transition within about 640 and 220\,km\,s$^{-1}$, so their widths depend on how that transition is separated, and they are shown in Figure~\ref{fig:nonparametric-widths} but excluded from the ranges quoted here.
\begin{figure*}
    \centering
    \includegraphics[width = \linewidth,
    trim = {0cm 0.5cm 0cm 0.5cm}]{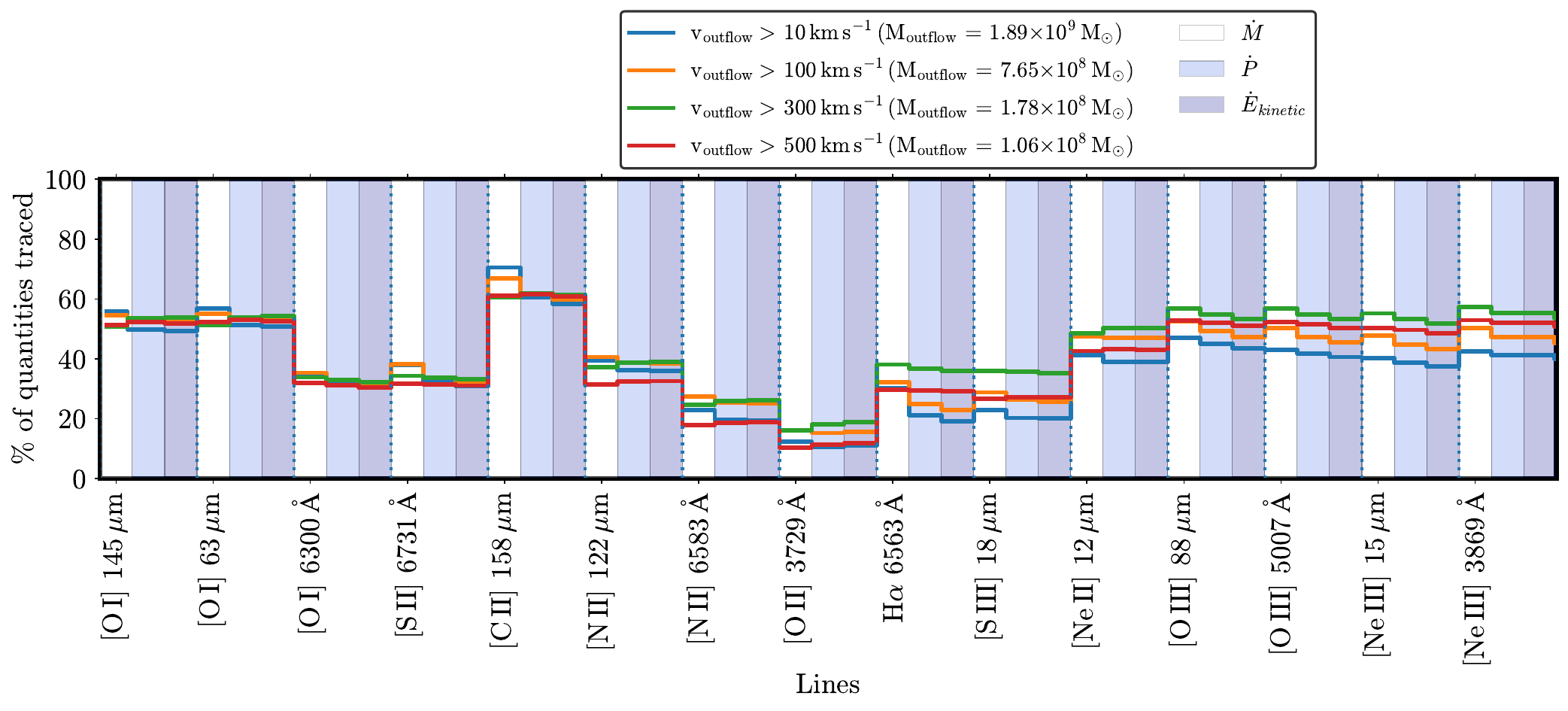}
    \caption{Fractions of mass outflow rate ($\dot{M}$; white), momentum outflow rate ($\dot{P}$; light-blue), and energy outflow rate ($\dot{E}$; light-purple) traced by luminous gas in each emission line. The fraction of $\dot{M}$, $\dot{P}$, and $\dot{E}$ traced by a given line can differ substantially from that of the total mass, momentum, and energy of the outflow shown in Figure~\ref{fig:fractions-traced-total}, though some general trends are consistent. For outflow rates, lines from species with lower ionization potential (e.g. \ion{O}{I}, \ion{S}{II}, \ion{C}{II}, \ion{N}{II}) are less sensitive to variations in outflow velocity threshold, whereas higher ionization potential lines (e.g. \ion{O}{III}, \ion{Ne}{III}) generally trace a higher fraction of $\dot{M}$, $\dot{P}$, and $\dot{E}$ for the higher velocity component of the outflow between intermediate to high velocity.}
    \label{fig:outflow-rates-traced-fractions-152}
\end{figure*}

\section{Measuring outflows with emission lines}
\label{sec: measuring outflows with emission lines}

\subsection{Mass, momentum, and kinetic energy of outflows traced by different emission lines}
\label{subsec:fractions-of-mpe}
Figure~\ref{fig:fractions-traced-total} quantifies what fraction of the total mass (white bands), momentum (light-blue bands), and kinetic energy (purple bands) of the outflow resides in the luminous gas of each emission line, where luminous gas is defined as the cells contributing 99~per cent of that line's total outflow luminosity which is a theoretical threshold to isolate the intrinsic physics rather than an instrument-motivated sensitivity cut. The total mass, momentum, and kinetic energy of the outflow are obtained by summing over all AMR cells whose radial velocity exceeds the adopted threshold, $M_{\rm out}=\sum_i m_i$, $P_{\rm out}=\sum_i m_i v_{{\rm r},i}$, and $E_{\rm out}=\tfrac{1}{2}\sum_i m_i v_{{\rm r},i}^{2}$, and the fraction traced by a given line is the same sum restricted to the luminous cells of that line, divided by the corresponding total. The four coloured solid lines correspond to progressively stricter radial-velocity thresholds used to define the outflow, from $V_{\rm outflow} > 10\,$\kmps{} (blue), to $V_{\rm outflow} > 500\,$\kmps{} (red). It is important to note that to identify outflowing gas, the radial velocity of the gas in the AMR grid is used rather than the LOS velocities. As a result, the values we obtain are the theoretical upper limits of the mass, momentum, and energy in the gas identified as outflowing. We use different cut-offs of radial velocities, which allows us to explore how the presence of phases of gas at different velocities is reflected in emission line observables. Reading Figure~\ref{fig:fractions-traced-total} along the horizontal axis, ordered by increasing ionization potential, therefore reveals how the phase structure of the wind maps onto its energetics: no single line traces more than $\sim$85~per cent of any quantity under any definition, and most trace substantially less, which is itself the central cautionary result.\\
\indent
At the low-ionization end, the neutral-gas tracers [\ion{O}{I}]\,145\,\microm{} and [\ion{O}{I}]\,63\,\microm{} show the strongest sensitivity to the velocity threshold of any lines in the figure. For the most inclusive definition ($>10\,$\kmps{}), the luminous gas of these two transitions traces $\sim$60--70~per cent of the outflow mass, but this fraction falls monotonically to $\sim$35~per cent as the threshold rises to $500\,$\kmps{}, with the momentum and energy fractions falling in step. This ordering, with the blue curve highest and the red lowest, is the signature of a tracer whose emitting phase is predominantly slow. The dense neutral material these lines illuminate is concentrated in the gently expanding, mass-loaded component of the wind, and progressively excluded as the velocity cut isolates the faster, more highly ionized gas in the central region. The optical transitions of the same low-ionization species ([\ion{O}{I}]\,6300\,\r{A}, [\ion{S}{II}]\,6731\,\r{A}) track their FIR counterparts in shape but at systematically lower fractions ($\sim$25--45~per cent), reflecting the narrower temperature range near $\sim$$10^{4}$\,K from which the optical lines originate.\\
\indent [\ion{C}{II}]\,158\,\microm{} stands apart as the single most complete tracer of the slow outflow. Its luminous gas contains $\sim$85~per cent of the mass, $\sim$65~per cent of the momentum, and $\sim$45~per cent of the kinetic energy for the $>10\,$\kmps{} definition, the highest fractions attained by any line for any quantity. As singly ionized carbon coexists with the cold and warm neutral media, PDRs, and the diffuse ionized gas, its luminosity samples nearly the full mass budget of the swept-up material rather than any single phase. However, the same velocity threshold sensitivity seen in [\ion{O}{I}] applies here--at $>500\,$\kmps{} the traced fractions drop to $\sim$45~per cent--indicating that even [\ion{C}{II}], for all its completeness at low velocities, misses roughly half of the mass, momentum, and energy carried by the fastest wind component. The systematic ordering of the bands within each line, with mass fractions exceeding momentum exceeding kinetic energy for the low-ionization tracers, follows directly from the velocity weighting where each additional increment in velocity shifts the budget towards fast gas that cold and neutral tracers do not illuminate.\\
\indent Further along the sequence, the fractions reach their minimum at [\ion{O}{II}]\,3729\,\r{A}, whose luminous gas traces only $\sim$8--20~per cent of the outflow mass, momentum, and energy across all velocity thresholds. This is a striking and somewhat counterintuitive result given that [\ion{O}{II}] is a canonical star-formation and warm-ionized-medium tracer. The explanation lies in its phase-space, where its luminosity is dominated by a small number of very bright, dense, photoionized regions, gas that is luminous far out of proportion to its share of the wind's mass and energy budget. The outflow energetics inferred from [\ion{O}{II}] luminosities alone thus sample a small and unrepresentative fraction of the true multiphase wind, and the correction factor required to recover the full budget is both large and phase-dependent. \\
\indent At the high-ionization end of the sequence, the behaviour of the velocity-threshold curves inverts. For [\ion{O}{III}]\,88\,\microm{}, [\ion{O}{III}]\,5007\,\r{A}, [\ion{Ne}{III}]\,15\,\microm{}, and [\ion{Ne}{III}]\,3869\,\r{A}, the green ($>300\,$\kmps{}) and red ($>500\,$\kmps{}) curves lie at or above the blue ($>10\,$\kmps{}) curve, reaching $\sim$50--60 per cent of the mass, momentum, and energy of the fast outflow, which is the opposite ordering to the neutral gas tracers. These lines therefore become \emph{more} complete tracers as the outflow definition narrows to its high-velocity core, consistent with the doubly ionized species occupying the diffuse, high-temperature phase that feedback accelerates most efficiently. Notably, the mass, momentum, and energy fractions for these lines are nearly equal within each threshold, in contrast to the strong $M > P > E_{\rm kinetic}$ ordering at low ionization, low velocity thresholds, indicating that the luminous high-ionization gas spans the velocity distribution of the wind rather than clustering at its slower edge. Taken together with the low-ionization behaviour, the figure suggests that a minimal observational strategy for recovering the full outflow budget requires pairing one mass-complete low-velocity tracer, ideally [\ion{C}{II}]\,158\,\microm{}, with one high-ionization line such as [\ion{O}{III}]\,5007\,\r{A} to capture the energy-bearing fast component.

\subsection{Outflow rates and the impact of definition on inferred outflow properties}
\label{subsec:impact-of-definition-of-rates-in-theory}
\begin{figure}
    \centering
    \includegraphics[width = 0.9\linewidth,
    trim = {0.5cm 0.2cm 0.5cm 0cm}]{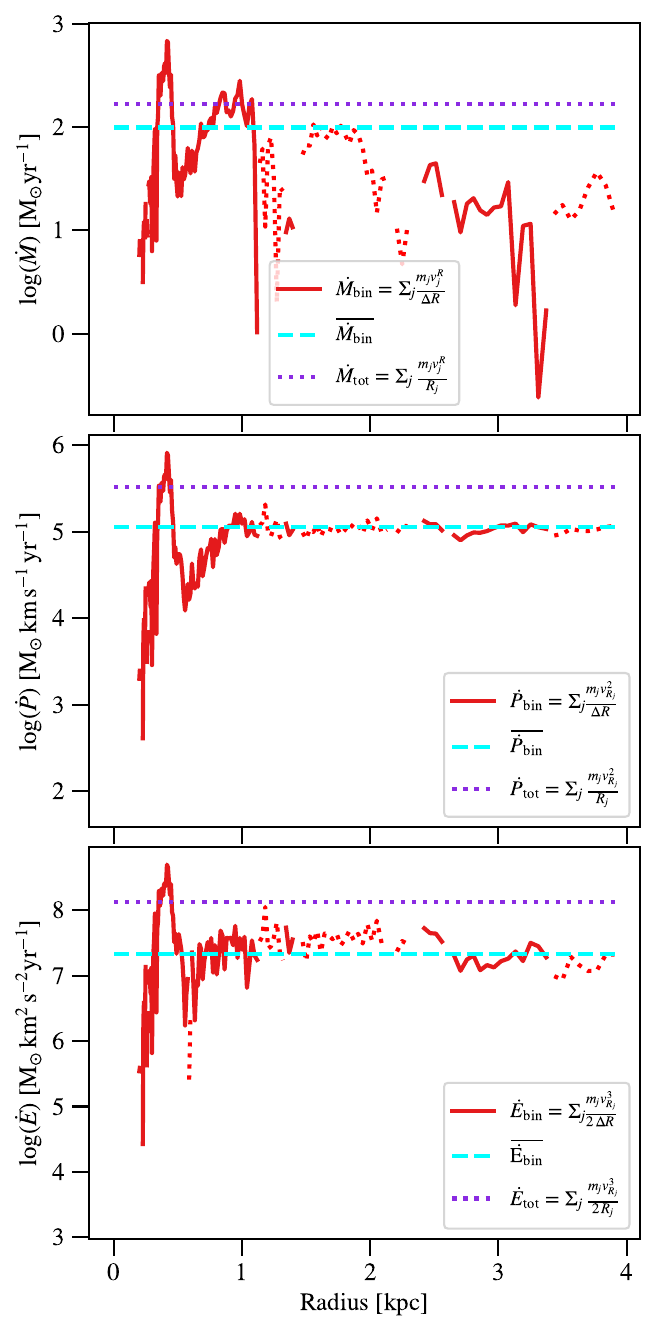}
    \caption{Mass (top panel), momentum (middle panel), and energy (bottom panel) outflow rates computed directly from the simulation data according to different definitions. Red lines show net outflow rates across different radial bins (dotted lines denote inflow-dominated regions) while cyan dashed lines are the corresponding radially-averaged quantities. Dotted purple lines correspond to the observationally-motivated definition of outflow rate used in Figure~\ref{fig:outflow-rates-traced-fractions-152}. The highest mass, momentum, and energy outflow rates across radial shells occur within the central $\sim$0.5 kpc of the galaxy. Different definitions can result in significantly different outflow rate measurements. }
    \label{fig:mass-outflow-rate-theoretical-152}
\end{figure}

Here, we investigate the outflow rates traced by different emission lines in order to test methods used by observers to estimate outflow properties. We take a similar approach to that described in Section \ref{subsec:fractions-of-mpe} to calculate the fractions of outflow rates of mass, momentum, and kinetic energy that are traced by the different emission lines presented in Figure~\ref{fig:outflow-rates-traced-fractions-152}. The outflow rates of mass ($\dot{M}$), momentum ($\dot{P}$), and energy ($\dot{E}$) are calculated as below: 

\begin{equation}
    \dot{M} = \frac{m_{\mathrm{cell}} v_{\mathrm{r, cell}}}{r_{\mathrm{cell}}},
    \label{eq:mass-outflow-rate}
\end{equation}
\begin{equation}
    \dot{P} = \frac{m_{\mathrm{cell}} v_{\mathrm{r, cell}}^2}{r_{\mathrm{cell}}},
    \label{eq:momentum-outflow-rate}
\end{equation}
\begin{equation}
    \dot{E}_{\mathrm{kinetic}} = \frac{1}{2}\frac{m_{\mathrm{cell}} v_{\mathrm{r, cell}}^3}{r_{\mathrm{cell}}},
    \label{eq:KE-outflow-rate}
\end{equation}

where $m_{\rm cell}, v_{\rm r,cell}, \mathrm{and}\, r_{\rm cell}$ are the mass, velocity, and radial distance (from the centre of the galaxy) of the respective cells.   Equations~\ref{eq:mass-outflow-rate}, \ref{eq:momentum-outflow-rate}, and \ref{eq:KE-outflow-rate} are constructed to mirror the thin-shell estimate $\dot{M}\simeq Mv/R$ that is applied to spatially unresolved observations of winds, rather than the flux through radial shells that is the usual measurement in simulations, and the two approaches are compared directly in Figure~\ref{fig:mass-outflow-rate-theoretical-152}.

Figure~\ref{fig:outflow-rates-traced-fractions-152} shows the fractions of mass outflow rate (white), momentum outflow rate (light-blue), and energy outflow rate (light-purple) traced by luminous gas in each emission line. The fraction of $\dot{M}$, $\dot{P}$, and $\dot{E}$ traced by a given line can differ substantially from that of the total mass, momentum, and energy of the outflow shown in Figure~\ref{fig:fractions-traced-total}, though some general trends are consistent. Contrary to what we see in Figure~\ref{fig:fractions-traced-total} for total outflow mass, momentum and energy {\it{fractions}}, for outflow {\it{rates}}, lines from species with lower ionization potential (e.g. \ion{O}{I}, \ion{S}{II}, \ion{C}{II}, \ion{N}{II}) are less sensitive to variations in outflow velocity threshold. On the other hand, the higher ionization lines (e.g. \ion{O}{iii}, \ion{Ne}{iii}) trace a larger fraction of $\dot{M}$, $\dot{P}$, and $\dot{E}$ as the threshold rises from 10 to 300\,\kmps{}, but a smaller fraction above 500\,\kmps{} than above 300\,\kmps{}. Because each threshold includes all faster gas, this turnover implies that the gas between 300 and 500\,\kmps{} is traced more completely than the fastest gas.
Among all the emission lines we explore, [\ion{C}{II}]\,158\,\microm{} again traces the largest share of the outflow rates among all fifteen lines, with its luminous gas containing $\sim$60--70~per cent of $\dot{M}$, $\dot{P}$, and $\dot{E}$ across all thresholds. At the opposite extreme, [\ion{O}{II}]\,3729\,\r{A} traces the lowest fractions of mass, momentum, and kinetic energy outflow rates ($\sim$10--18~per cent) at all velocity thresholds. Because $\dot{M}$ is routinely inferred from the luminosity of a single ionized line, this result implies that an estimate based on [\ion{O}{II}] alone samples a small and phase-biased subset of the true outflow rates, independent of the additional uncertainties in density, geometry, and extinction that affect the luminosity conversion itself. Another rest-frame optical SFR tracer, H$\upalpha$, by contrast, traces a larger share of $\dot{M}$, $\dot{P}$, and $\dot{E}$ than [\ion{O}{II}] at every velocity threshold. These results are generally
consistent with the analysis of idealized AGN-driven winds in \citet{rihchings2021MNRAS.503.1568R}, where they present a similar study of outflow rate fractions. They find the highest fraction of outflow rate being traced by [\ion{C}{ii}]\,158\,\microm{} among all the emission lines which we also see in Figure~\ref{fig:outflow-rates-traced-fractions-152}. However, contrary to our study, they see a drop in $\dot{M}$, $\dot{P}$, and $\dot{E}$ for emission lines originating from species of ionization potential higher than \ion{Ne}{ii}.\\
\indent Figures \ref{fig:fractions-traced-total} and \ref{fig:outflow-rates-traced-fractions-152} suggest that the inference of outflow properties from a given emission line can significantly depend not only on the specific emission line tracer but also on the definition of the outflow. In Figure~\ref{fig:mass-outflow-rate-theoretical-152}, we demonstrate this further by comparing different theoretical measurements of outflow rates (which are not subject to observational uncertainties) and showing that they, too, can be quite different. We compute the mass, momentum, and kinetic energy outflow rates directly from the simulation data using different definitions and present them in Figure~\ref{fig:mass-outflow-rate-theoretical-152}. Red solid lines show net outflow rates across different radial bins (red dotted lines denote inflow-dominated regions) while cyan dashed lines are the corresponding radially-averaged quantities. Violet dotted lines correspond to the particle-based observationally-motivated definition of outflow rates (Equations \ref{eq:mass-outflow-rate}, \ref{eq:momentum-outflow-rate}, \ref{eq:KE-outflow-rate}) used in Figure~\ref{fig:outflow-rates-traced-fractions-152}. \\
\indent The radial structure of the shell-based rates ($\dot{M}_{\rm bin}$, $\dot{P}_{\rm bin}$, $\dot{E}_{\rm bin}$; red) makes the localized nature of the outflow at this snapshot explicit. All three rates rise steeply to a pronounced peak at $r \approx 0.3$--0.5\,kpc--reaching $\dot{M} \sim 10^{3}\,\Msun$yr$^{-1}$, $\dot{P} \sim 10^{6}\,\rm M_{\odot}\,$\kmps{}$\,{\rm yr}^{-1}$, and $\dot{E} \sim 10^{8}\,\Msun{}\,{\rm km^{2}\,s^{-2}\,yr^{-1}}$, before declining by more than an order of magnitude in $\dot{M}$ towards $\sim$1\,kpc. The highest mass, momentum, and energy outflow rates occur within the central $\sim$0.5 kpc of the galaxy. This peak coincides with the launching region identified in Figure~\ref{fig:combined_rotation-vs-outflow-plots}, where the radial velocity exceeds $1000\,$\kmps{}, confirming that the instantaneous rate budget of the wind is set almost entirely within the central half-kiloparsec. Beyond $\sim$1.5\,kpc the shell-based curves fragment into alternating outflow- and inflow-dominated segments (red dotted): the wind has not yet propagated to these radii, which remain governed by the residual inflow that dominated the pre-outflow configuration.\\
\indent Comparing the three definitions quantifies how much the inferred energetics depend on the measurement construction. The particle-based, observationally motivated totals ($\dot{M}_{\rm tot}$, $\dot{P}_{\rm tot}$, $\dot{E}_{\rm tot}$; dotted purple) exceed the radially averaged shell-based rates (cyan dashed) by an amount that grows with each power of velocity. The two definitions agree to within a factor of $\sim$2 in $\dot{M}$, but differ by $\sim$0.5\,dex in $\dot{P}$ and $\sim$0.8\,dex in $\dot{E}$. The origin of this divergence is the weighting: the particle-based sum assigns each parcel a rate proportional to $v_{\rm r}/r$, so the fast gas concentrated at small radii--precisely the material at the $\sim$0.3\,kpc peak--contributes disproportionately, and increasingly so for the momentum and energy rates that carry higher powers of $v_{\rm r}$. The shell-averaged measure, by contrast, dilutes this central contribution over the full radial range, much of which the outflow has not yet reached. The two definitions answer different questions: the instantaneous rate at which the central engine is driving material versus the average transport through the surrounding volume; but an observer comparing a spatially unresolved, luminosity-derived rate against a simulation-averaged loading factor would implicitly be mixing the two, inheriting a systematic offset that is largest in the quantity $\dot{E}$.

\section{Discussion}
\label{sec:discussion}

We have presented a new pipeline that couples the CHIMES chemistry network to the RADMC-3D Monte Carlo radiative transfer code to produce synthetic IFU data cubes for galaxies in the FIRE cosmological zoom-in simulations. The broader problem that motivates this work is the physical interpretation of the spatially and kinematically resolved emission line data that ground-based integral field spectrographs and JWST now provide. Such an interpretation requires line observables that are predicted from resolved gas physics in galaxies whose structure, kinematics, and feedback develop in a full cosmological context. Recent work has begun to model emission lines in galaxy formation simulations \citep{Smith2015, keatings2020MNRAS.499..837K, lupi2020MNRAS.496.5160L, olsen2021ApJ...922...88O, katz2022MNRAS.510.5603K, kapoor2024A&A...692A..79K, liang2024MNRAS.528..499L, anirudh2025A&A...699A..19A, kapoor2026arXiv260709961K, Katz2026}, and we compare these approaches with ours below. The principal result of this paper is that synthetic IFU cubes combining ion-by-ion chemistry with three-dimensional line and dust radiative transfer can be produced for FIRE cosmological simulations, in which the multiphase structure of the ISM is followed explicitly down to the resolution of the simulation. The outflow analysis in Sections~\ref{sec:line emission tracing the multiphase ISM} and~\ref{sec: measuring outflows with emission lines} is a proof-of-concept application of the pipeline. \\
\indent We have applied the pipeline to a massive ($M_\star \approx 10^{10.5}\,\Msun{}$) galaxy at $z \approx 2.3$ at three epochs spanning ${\sim}100$\,Myr around a stellar feedback-driven outflow. Conversion from emission line luminosity to outflow energetics rests on assumptions about the density, temperature, ionization structure, geometry, and dust attenuation of the emitting gas that are difficult to test directly, because the full multiphase gas distribution behind the emission is not observable \citep{heckman2000ApJS..129..493H, Veilleux2005ARA&A..43..769V, rupke2018Galax...6..138R, veilleux2020A&ARv..28....2V}. The inferred outflow rates for the same objects differ by orders of magnitude between phases \citep{fluetsch2021MNRAS.505.5753F}, and the resulting mass, momentum, and energy loading factors differ between simulations and depend on resolution and feedback implementation, while observational estimates remain uncertain \citep{muratov2015MNRAS.454.2691M, angles-alcazar2017MNRAS.470.4698A, pandya2021MNRAS.508.2979P, thompson2024ARA&A..62..529T}. Our approach inverts the observational problem. Because the outflow in this simulation emerges self-consistently from resolved feedback physics, the full phase and velocity structure of the wind is known, and the mapping from line luminosity to energetics can be measured directly rather than assumed, within the limits of the equilibrium chemistry and dust models described in Section~\ref{sec:methods} and subject to the caveats discussed at the end of this section.\\
\indent Our clearest finding from this mapping is that no single emission line recovers the full outflow. Even [\ion{C}{II}]\,158\,\microm{}, the most complete tracer in our suite, contains at most $\sim$85~per cent of the outflow mass in its luminous gas under the most inclusive velocity definition, falling to $\sim$45~per cent for the fastest wind component, while the high-ionization lines that best trace that fast component recover only $\sim$50--60~per cent of its energetics. The phase stratification underlying this incompleteness, i.e., neutral and low-ionization lines tracing the slow mass-loaded wind while doubly ionized species trace the fast diffuse component, is a quantitative version of the multiphase decomposition seen observationally \citep{Veilleux2005ARA&A..43..769V, veilleux2020A&ARv..28....2V, fluetsch2021MNRAS.505.5753F}, but with the crucial addition that we can state what fraction of each budget every line misses for the specific simulated galaxy and outflow definition. This incompleteness indicates that multi-tracer campaigns pairing a FIR mass tracer with a rest-frame optical high-ionization line are not merely desirable but close to the minimum configuration for reconstructing the total mass, momentum, and energy budget of a stellar feedback-driven wind. At $z\approx2.3$, several of the infrared lines we explore, such as [\ion{Ne}{ii}]\,12\,\microm{}, [\ion{Ne}{iii}]\,15\,\microm{}, [\ion{S}{iii}]\,18\,\microm{}, and [\ion{O}{i}]\,63\,\microm{}, are observed at 42 to 209\,\microm{}, beyond the reach of JWST and shortward of the atmospheric windows available to ALMA. However, the upcoming observatory PRobe far-Infrared Mission for Astrophysics (PRIMA) would cover 24 to 235\,\microm{} with its FIRESS spectrometer \citep{PRIMAbook2023, Bradford2025} and thus could be instrumental in constraining such galaxy outflow properties. 

Our results carry a caution about outflow rates inferred from the star-formation tracer [\ion{O}{II}]\,3729\,\r{A}, which traces the smallest fractions ($\sim$10--18~per cent) of the mass, momentum, and energy outflow rates of any line in our suite, at every velocity threshold. H$\upalpha$, the line most widely used for SFR and ionized outflow measurements at cosmic noon with ground-based IFUs and now JWST \citep{genzel2014ApJ...796....7G, ForsterSchreiber2019ApJ...875...21F, Davies2019, Concas2022, vayner2025ApJ...989..230V}, traces a larger share of these rates (Figure~\ref{fig:outflow-rates-traced-fractions-152}). The [\ion{O}{II}]\,3729\,\r{A} luminosity is dominated by a small number of bright, dense, photoionized regions that carry little of the wind's budget, so the incompleteness is not a noise problem that deeper data will improve, but a phase bias intrinsic to this tracer. \citet{Concas2022} find that the ionized gas detected in stacked H$\upbeta$, [\ion{O}{III}], H$\upalpha$, and [\ion{N}{II}] profiles of main-sequence galaxies at $1.2<z<2.6$ accounts for only about 2~per cent of the outflowing mass predicted by the TNG50 simulation. Our results suggest that a substantial part of such discrepancies may originate from the small and phase-biased fraction, in addition to uncertainties in feedback prescriptions. Outflow rates built on these tracers alone should therefore sample only part of the multiphase outflow, with a correction factor that is large, phase-dependent, and unconstrained in the absence of simulations that can fully quantify this effect for a sufficiently broad sample of galaxies and physical conditions.\\
\indent A second concern arises regarding outflow definitions. Our outflow selection uses a radial velocity cutoff, whereas other studies count gas that crosses planes above and below the disc \citep{gabor2014MNRAS.441.1615G, Howatson2025} or select outflowing gas by its LOS velocity \citep{Howatson2025}, and Figures \ref{fig:fractions-traced-total} and \ref{fig:outflow-rates-traced-fractions-152} show that the traced fractions depend systematically on this choice, with low- and high-ionization lines responding in opposite directions. Even setting the emission lines aside entirely, Figure~\ref{fig:mass-outflow-rate-theoretical-152} demonstrates that purely theoretical outflow rates differ between the particle-based and radially averaged shell-based constructions by up to $\sim$0.2,\,$\sim$0.5,\, and $\sim$0.8\,dex in mass, momentum, and energy outflow rates, respectively, for the same snapshot of the same galaxy. This matters directly for the common practice of comparing observationally inferred loading factors against simulation predictions, which themselves adopt heterogeneous definitions, from instantaneous fluxes through spherical shells of different thickness and velocity criteria \citep{muratov2015MNRAS.454.2691M, Nelson2019, pandya2021MNRAS.508.2979P} to the tracking of gas particles as they are ejected from the galaxy \citep{angles-alcazar2017MNRAS.470.4698A}. An observer's spatially unresolved, luminosity-derived rate and a simulator's shell-averaged loading factor answer different questions, and treating them as the same quantity imports a systematic offset that is largest in exactly the energy budget used to discriminate between feedback models. We suggest that published loading factor comparisons should state their rate definition with the same care as their outflow velocity threshold.\\
\indent Placing our results alongside the AGN-driven outflow of \citet{rihchings2021MNRAS.503.1568R} and the idealized stellar feedback-driven outflows of \citet{Howatson2025} begins to separate which diagnostics are feedback driver-dependent and which are robust. The gross phase stratification (i.e., optical transitions confined near $10^{4}$\,K, FIR transitions extending to $\sim$100\,K, and [\ion{C}{II}] tracing a large share of the mass outflow rate) persists across the AGN-driven and stellar feedback-driven outflows in both idealized and cosmological simulations. This persistence suggests that these are properties of the atomic physics and the multiphase structure of the ISM and winds in general. The differences are correspondingly informative: the neutral-medium FIR lines in our outflow are luminous at higher densities ($\sim$10$^{3}$\,cm$^{-3}$) than in the AGN-driven outflow, and the outflow rate fraction traced by [\ion{O}{III}]\,5007\,\r{A} rises in our study where it drops in theirs, plausibly reflecting the harder ionizing conditions and different acceleration structure of an AGN-driven flow. We caution, however, that our results derive from a single galaxy at a single evolutionary stage and the traced fractions may depend on galaxy mass, redshift, and burst properties in ways not explored here.\\
\indent Our approach is among several recent efforts to forward-model emission lines from cosmological hydrodynamic simulations. Predicting synthetic line emission requires three ingredients: the ionizing radiation field, the abundances and level populations of the emitting species, and the transfer of line photons through gas and dust. Because no current method treats all three without approximation, existing studies broadly fall into three categories based on how they compute line luminosities.\\
\indent A first approach solves for the ionizing radiation field and gas ionization state directly on the simulation grid, either in post-processing or on the fly, and then computes cell-by-cell emissivities. In post-processing, COLT \citep{Smith2015, McClymont2025} and SKIRT \citep{kapoor2026arXiv260709961K} iterate Monte Carlo photon transport with each cell's ionization state (with SKIRT drawing gas temperatures and opacities from pre-computed CLOUDY tables), calculate line emissivities from the resulting ion abundances using recombination and collisional excitation rates, and trace the line photons to the observer. In radiation-hydrodynamic simulations, the ionization state is instead evolved on the fly alongside the gas. Among these simulations, MEGATRON \citep{Katz2026} computes cell emissivities directly from the non-equilibrium ion abundances, whereas SPHINX$^{20}$ \citep{katz2022MNRAS.510.5603K} runs CLOUDY models on a subset of cells given their local gas properties and radiation field and trains a machine-learning model to predict emissivities across the full simulation; \citet{lupi2020MNRAS.496.5160L} directly compare emissivities derived from on-the-fly abundances with those from CLOUDY models of the same gas.\\
\indent A second approach uses pre-computed or semi-analytic photoionization models instead of solving for the ionization state across the full simulation grid. Depending on the study, these models compute the line emission of an entire galaxy, of unresolved \ion{H}{ii} regions around young star particles, or of individual gas elements. At the galaxy scale, \citet{Hirschmann2017, Hirschmann2023} treat each galaxy as a single system. Using global galaxy properties such as metallicity, SFR, and mean gas density, they select one pre-computed model for each ionizing source (\ion{H}{ii} regions, AGN, post-AGB stars, and radiative shocks) and sum the respective line luminosities to obtain the galaxy total. At the star-particle scale, \citet{Yang2023} attach an \ion{H}{ii} region to each young star particle and solve its ionization and level populations with a fast semi-analytic model, while \citet{kapoor2024A&A...692A..79K} attach time-dependent CLOUDY models of star-forming clouds to young star particles and incorporate dust with SKIRT. At the gas-element scale, \citet{olsen2021ApJ...922...88O} and \citet{liang2024MNRAS.528..499L} use SKIRT to compute the dust-attenuated stellar radiation reaching each gas element, and then obtain its line luminosity from CLOUDY models representing either a spherical cloud or a sub-grid density distribution.\\
\indent Our pipeline belongs to a third approach, which solves a chemical network on the simulated gas and passes the resulting ion abundances for 3D Monte Carlo radiative transfer \citep{keatings2020MNRAS.499..837K, rihchings2021MNRAS.503.1568R, Richings2022MNRAS.517.1557R, Howatson2025}. Galactic outflows contain both neutral and ionized gas, yet few existing methods can cost-effectively predict spatially and kinematically resolved emission from both phases simultaneously, including LOS dust absorption and scattering, across large suites of cosmological simulations. Because CHIMES tracks 157 chemical species (electrons, atoms, ions, and molecules), a single network self-consistently describes both the cold gas (e.g., that emits [\ion{O}{i}]) and the photoionized gas (e.g., that emits [\ion{O}{iii}]). RADMC-3D then solves the transfer equation along each LOS, including Doppler shifts, gas absorption, and dust absorption and scattering, so optical and FIR lines are viewed through the same three-dimensional dust distribution. Knowing the emissivity of every cell also lets us quantify the fraction of outflow mass, momentum, and energy traced by each line. Our work extends earlier applications of this methodology to idealized AGN-driven winds \citep{rihchings2021MNRAS.503.1568R} and isolated disc galaxies \citep{Howatson2025} into the regime of cosmological zoom-in simulations.\\
\indent Beyond the energetics, the kinematic evolution of the spectra carries its own implications. The redward asymmetry of the hot ionized phases in the pre-outflow spectra is erased during the event and does not return, indicating that a single galaxy scale outflow permanently redistributes the phase structure of the ISM in velocity space; such a reallocation should also redistribute metals within the galaxy, consistent with predictions that starburst-driven outflows disrupt gas discs and flatten pre-existing metallicity gradients on short time-scales \citep{angles-alcazar2014ApJ...782...84A, Ma2017}, with consequences for resolved gas-phase abundance maps and the subsequent star formation history. More broadly, the evolutionary phase traced in Figure~\ref{fig:physical-properties} consisting of inflow, outflow reaching local escape velocity, and re-accretion onto a deepened potential, implies that snapshots of the same galaxy separated by tens of Myr would yield qualitatively different emission line kinematics, from disc-dominated double-horned profiles to broad blue-winged outflow signatures and back. Observational samples of cosmic-noon galaxies necessarily average over this duty cycle, and the diversity of line profiles in surveys such as SINS/zC-SINF and KMOS$^{3\rm D}$ \citep{forster_schreiber2009, wisnioski2015, forster_schreiber2018, ForsterSchreiber2019ApJ...875...21F} may partly reflect such evolutionary phases rather than intrinsic differences between galaxies.\\
\indent Finally, several limitations bound the scope of these conclusions and define the path forward. The synthetic IFUs analysed here have spatial ($\sim$25\,pc) and spectral (5\,\kmps{}) resolution unattainable at $z > 2$ by current facilities, and our luminosity threshold for defining luminous gas is a theoretical construction rather than an instrument-motivated sensitivity cut; both choices isolate the intrinsic physics at the cost of direct comparability. Convolving these data cubes with realistic instrument responses such as point spread functions, line spread functions, and surface brightness limits, along with replacing the luminosity threshold with per-instrument detection limits, will determine how much of the intrinsic phase information survives observation. The same data cubes permit line ratio diagnostics of electron density, temperature, ionization parameter, and gas-phase metallicity, including its radial gradient, to be tested against the ground truth from the simulation.

\section{Conclusions}
\label{sec:conclusions}

We have presented a new pipeline that produces synthetic IFU data cubes for galaxies in the FIRE cosmological zoom-in simulations. We couple the \CHIMES{} chemistry network to the \RADMC{} Monte Carlo radiative transfer code and generate spatially and kinematically resolved maps and spectra for fifteen emission lines from the rest-frame UV to the FIR. Producing such observables for a galaxy evolving in a full cosmological context is the principal result of this work, with the multiphase structure of the ISM resolved rather than imposed. As a proof of concept we applied the pipeline to the last major stellar feedback-driven outflow in a massive galaxy ($M_{\star} \approx 10^{10.5}\,\mathrm{M}_{\odot}$) at $z \approx 2.3$, following the system $\sim$20\,Myr before, during, and $\sim$70\,Myr after the outflow event. Because the wind emerges self-consistently from resolved feedback physics, the temperature, density, ionization, and velocity structure of the emitting gas is known, and the line emission can be compared directly against it. Our main findings are as follows.

\begin{itemize}

\item A single feedback event reshapes the galaxy on a $\lesssim$100\,Myr timescale (Figure~\ref{fig:physical-properties}). The wind evacuates the central $\sim$1\,kpc, fills it with $T > 10^{7}$\,K gas and piles the swept-up material into a dense, irregular ring, while the young stars that drove the event remain at the centre of the expanding shell of gas. By $\sim$70\,Myr after the outflow, the gas re-accretes into a compact nuclear starburst within the inner $\sim$500\,pc. The same galaxy therefore presents three distinct ISM configurations within a single evolutionary phase, and every emission line observable we measure depends on which of them is being viewed.

\item The gas phase that each line traces is set jointly by the ionization potential of the emitting species and the excitation energy of the transition. In the temperature--density plane, neutral and singly ionized species (\ion{O}{I}, \ion{S}{II}, \ion{C}{II}, \ion{N}{II}, \ion{Ne}{II}) occupy colder ($T \lesssim 10^{4}$\,K) and denser ($n_{\rm H} \gtrsim 1\,\mathrm{cm^{-3}}$) gas, whereas doubly ionized species (\ion{S}{III}, \ion{O}{III}, \ion{Ne}{III}) are largely absent from that regime and instead trace the warm ionized, diffuse, photo-heated, and shock-heated wind (Figures~\ref{fig:152-phase-abundace}, \ref{fig:152-phase-lum}). For ionized species observed in both regimes, the optical and FIR transitions both peak on the photoionized ridge near $10^{4}$\,K, and gas at $T>10^{4}$\,K contributes a larger fraction of the luminosity of the optical and UV lines (e.g.\ [\ion{O}{iii}]\,5007\,\r{A}, [\ion{Ne}{iii}]\,3869\,\r{A}) than of their FIR counterparts (e.g.\ [\ion{O}{iii}]\,88\,\microm{}) at low densities. We also find near-degeneracies, with [\ion{O}{I}]\,6300\,\r{A} and [\ion{S}{II}]\,6731\,\r{A} tracing almost identical gas despite arising from different elements and ionization states.

\item The range of densities traced by emission lines depends on the evolutionary phase. The high-density tail ($\log(n_{\rm H}/\mathrm{cm^{-3}}) \gtrsim 2$) that is prominent both before and after the event disappears during the outflow, when the dense central reservoir has been evacuated (Figures~\ref{fig:152-phase-lum}, \ref{fig:appendix-151-phase-lum}, \ref{fig:appendix-155-phase-lum}). The narrower density range traced by the lines at the peak of the wind is a transient feature of that epoch rather than a fixed property of the galaxy. Part of the diversity of line profiles reported in high-redshift surveys may reflect such evolutionary stages rather than intrinsic differences between galaxies. 

\item FIR and optical lines return different wind morphologies (Figure~\ref{fig:152-5lines-all-incl-images}). The FIR fine-structure lines ([\ion{O}{I}]\,63\,\microm{}, [\ion{C}{II}]\,158\,\microm{}, [\ion{N}{II}]\,122\,\microm{}) trace the co-planar component of the wind as a coherent ring of compressed gas surrounding the evacuated region. In contrast, optical lines (H$\upalpha$ and [\ion{O}{III}]\,5007\,\r{A}) are clumpy and show off-planar emission reaching several kiloparsecs above the midplane at high inclination. Dust attenuation and scattering suppress the optical transitions most strongly near the dense disc midplane, so the apparent extent and symmetry of the outflow depend jointly on the tracer and the viewing angle.

\item Line profiles depend on both inclination and evolutionary stage (Figures~\ref{fig:spectra-all-line-all-snaps} and \ref{fig:nonparametric-widths}). The FIR lines broaden systematically from face-on to edge-on as the rotational velocity field aligns with the LOS, whereas the widths of the optical and UV lines change little with inclination. The optical transitions (e.g. H$\upalpha$ and [\ion{O}{III}]\,5007\,\r{A}) share a redward-skewed profile before the outflow that is erased during the event, as the wind sweeps up the asymmetric hot ionized component that produced it. [\ion{O}{III}]\,5007\,\r{A} and other optical lines develop broad blue wings during the outflow from a face-on LOS, which are not prominent in other lines. Most emission lines are brightest after the event at all inclined sightlines, when disturbed gas re-accretes.

\item Rotation and outflow can be confused in spatially-integrated spectra (Figure~\ref{fig:spectra-all-line-all-snaps}). During the outflow, the mass-weighted radial velocity within the central $\sim$0.5\,kpc exceeds $\sim$1000\,$\mathrm{km\,s^{-1}}$, roughly twice the local circular velocity, but the azimuthal velocity retains a $\sim$200--400\,$\mathrm{km\,s^{-1}}$ amplitude at all radii (Figure~\ref{fig:combined_rotation-vs-outflow-plots}), so the wind is launched from within a still-rotating gas structure rather than replacing it. The two motions produce comparable broadening along inclined sightlines, and the galaxy moves from an inflow-dominated state through outflow and back to re-accretion onto a deeper potential within $\lesssim$100\,Myr. Snapshots of the same object separated by tens of Myr yield qualitatively different emission line kinematics, from disc-dominated double-horned profiles to broad blue-winged outflow signatures and back. However, even during the outflow, double-horned profiles are present in some lines due to surviving rotating gas during the outflow. Rotation and outflow signatures can thus be hard to distinguish in such galaxy spectra especially without high spectral resolution surveys. 

\item No single line traces the full outflow, and the phase and velocity biases go in opposite directions. Under the most inclusive definition (radial velocity $v_{\rm r} > 10\,\mathrm{km\,s^{-1}}$), the luminous gas of the most complete tracer, [\ion{C}{II}]\,158\,\microm{}, contains $\sim$85 per cent of the outflow mass, $\sim$65 per cent of the momentum and $\sim$45 per cent of the kinetic energy, and no line exceeds $\sim$85 per cent of any quantity under any outflow definition (Figures~\ref{fig:fractions-traced-total}, \ref{fig:outflow-rates-traced-fractions-152}). Neutral and low-ionization tracers illuminate the slow, mass-loaded component, and their traced fractions fall as the velocity threshold is raised, decreasing to $\sim$45 per cent of outflowing mass for [\ion{C}{II}]\,158\,\microm{} above $500\,\mathrm{km\,s^{-1}}$. High-ionization lines behave in the opposite sense, becoming more complete tracers as the outflow definition narrows to the fast component and reaching $\sim$50--60 per cent of outflowing mass, momentum and energy for [\ion{O}{III}]\,88\,\microm{}, [\ion{O}{III}]\,5007\,\r{A} and [\ion{Ne}{III}]\,3869\,\r{A} for $v_{\rm r}>300\,$\kmps{}. 

\item The star formation tracer [\ion{O}{II}]\,3729\,\r{A} illuminates the smallest fraction of the galactic wind (Figures~\ref{fig:fractions-traced-total}, \ref{fig:outflow-rates-traced-fractions-152}). Its luminous gas contains only $\sim$8--20 per cent of the total outflow mass, momentum and energy, and traces $\sim$10--18 per cent of outflow rates ($\dot{M}$, $\dot{P}$, and $\dot{E}_{\rm kinetic}$) across the velocity thresholds we consider, the lowest fractions of any line in our suite. The [\ion{O}{II}] luminosity is dominated by a small number of bright, dense, photoionized regions that carry little of the wind's budget, so the incompleteness is a phase bias intrinsic to the tracer rather than a noise problem that deeper data will improve. 

\item Recovering the full budget requires pairing tracers of different phases. Because the mass-bearing and energy-bearing components of the wind are best illuminated by different transitions, a minimal strategy for reconstructing the total mass, momentum and energy is to combine a FIR mass tracer such as [\ion{C}{II}]\,158\,\microm{} with a high-ionization rest-frame optical line such as [\ion{O}{III}]\,5007\,\r{A}. Multi-tracer campaigns are therefore not merely desirable but necessary. 

\item Inferred outflow rates depend substantially on the adopted definition, even with no observational uncertainty. Computing outflow rates ($\dot{M}$, $\dot{P}$ and $\dot{E}_{\rm kinetic}$) directly from the simulation for the same snapshot, the particle-based construction that mirrors observational practice exceeds the radially averaged shell-based measure by $\sim$0.2, $\sim$0.5 and $\sim$0.8\,dex respectively for mass, momentum, and energy outflow rates (Figure~\ref{fig:mass-outflow-rate-theoretical-152}). The offset grows with the power of velocity entering the estimator, because the particle-based sum weights the fast material concentrated at small radii most heavily. Loading factors inferred observationally and compared against simulation predictions inherit this systematic offset unless the rate definitions are matched.
\end{itemize}

Taken together, these results demonstrate the potential of spatially and kinematically resolved emission line modelling of high-resolution cosmological simulations, both for interpreting multiphase diagnostics of ISM physics and for quantifying how faithfully emission lines recover the energetics of galactic winds. The natural next step is to apply these techniques systematically across galaxy masses, morphologies and redshifts, and across winds driven by different mechanisms, using hyper-refined simulations that resolve the multiphase ISM more completely. Applying realistic instrumental responses to the same cubes would in addition establish how much of the intrinsic phase information survives observation with current and forthcoming facilities such as JWST, ALMA, and PRIMA.

\section*{Acknowledgements}
NCR acknowledges support from ACCESS allocation PHY260171.  DAA acknowledges support from NSF CAREER award AST-2442788, NASA grant ATP23-0156, STScI grants JWST-GO-01712.009-A, JWST-AR-04357.001-A, and JWST-AR-05366.005-A, an Alfred P. Sloan Research Fellowship, and Cottrell Scholar Award CS-CSA-2023-028 by the Research Corporation for Science Advancement. RKC is grateful for support from the Leverhulme Trust via the Leverhulme Early Career Fellowship. RJA was supported by FONDECYT grant number 1231718 and by the ANID BASAL project FB210003. RFA is supported by the European Research Council (ERC) under the European Union’s Horizon 2020 research and innovation programme (DistantDust, Grant agreement No. 101117541). The FIRE-2 public data repository is hosted at the Flatiron Institute, which is supported by the Simons Foundation. Generative AI (Claude Opus 5.5) was used to assist with text editing and some plotting. All scientific analyses, interpretations, references, and final manuscript content were reviewed and verified by the authors, who take full responsibility for the work.

%%%%%%%%%%%%%%%%%%%%%%%%%%%%%%%%%%%%%%%%%%%%%%%%%%
\section*{Data Availability}
The synthetic emission line data products presented in this work are available on request to the corresponding author, and the FIRE-2 simulation data are publicly available.


\bibliographystyle{mnras}
\bibliography{cite} % if your bibtex file is called example.bib

%\begin{thebibliography}{99}
%\end{thebibliography}

%%%%%%%%%%%%%%%%%%%%%%%%%%%%%%%%%%%%%%%%%%%%%%%%%%

%%%%%%%%%%%%%%%%% APPENDICES %%%%%%%%%%%%%%%%%%%%%

\appendix

\section{SUPPLEMENTARY EMISSION LINE MAPS, SPECTRA, AND PHASE DIAGRAMS}
\label{appendix:A}

\begin{figure}
    \centering
    \includegraphics[width = 0.9\linewidth]{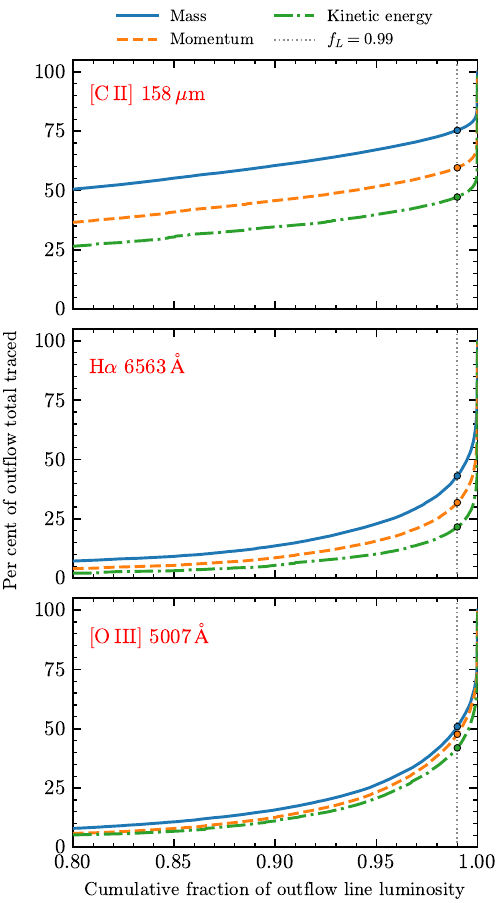}
    \caption{Fraction of the outflow mass (blue solid), momentum (orange dashed), and kinetic energy (green dot-dashed) contained in the gas responsible for a given cumulative fraction of each line's outflow luminosity (brightest cells first), for [\ion{C}{II}]\,158\,\microm{} (top), H$\upalpha$ (middle), and [\ion{O}{III}]\,5007\,\r{A} (bottom). The outflow is defined as gas with $V_{\rm R} > 100$\,\kmps. The vertical dotted line marks the 99 per cent luminosity threshold used in Section~\ref{subsec:fractions-of-mpe} to define the luminous gas of each line. At fixed luminosity fraction, the luminous gas of [\ion{C}{II}]\,158\,\microm{} contains a substantially larger share of the outflow mass budget than that of H$\upalpha$ or [\ion{O}{III}]\,5007\,\r{A}.}
    \label{fig:appendix-mpi-vs-L}
\end{figure}

\begin{figure*}
    \centering
    \includegraphics[width = 0.9\linewidth, trim = {4cm 0cm 4cm 1cm}]{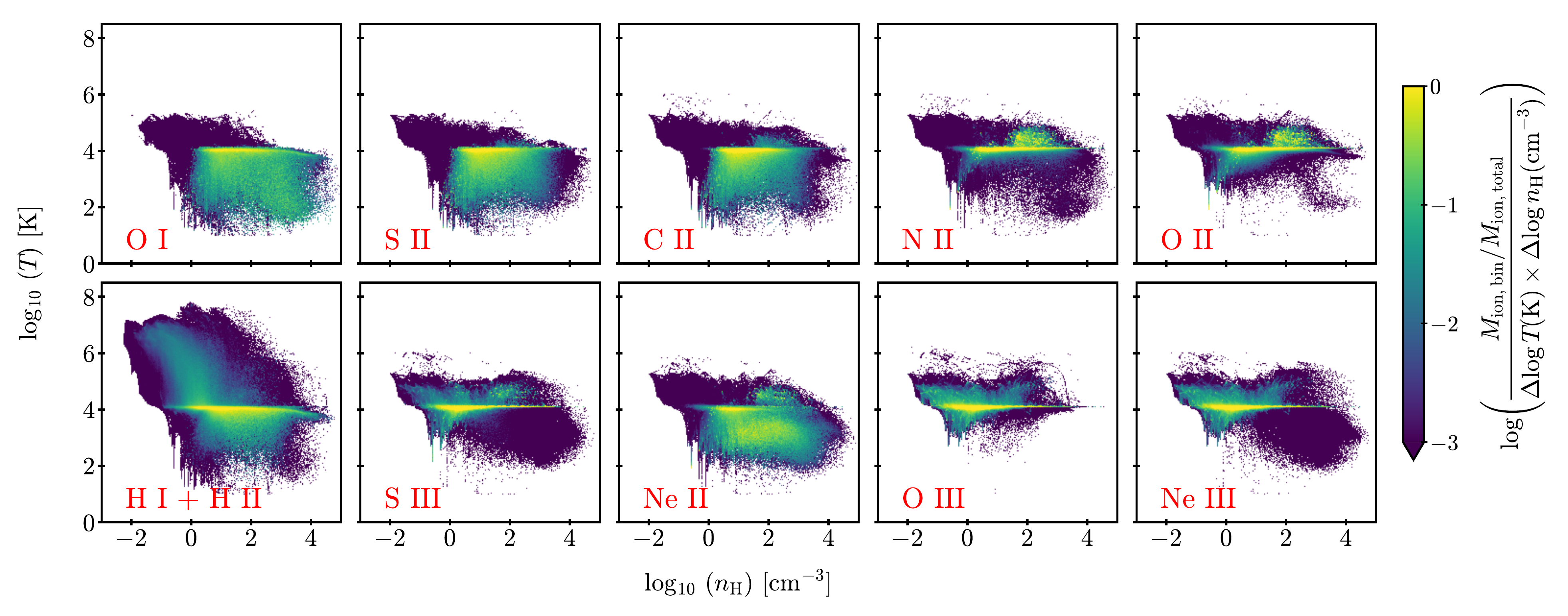}
    \caption{Same as Figure~\ref{fig:152-phase-abundace} (temperature--density phase diagrams showing where the mass of each ion resides), but $\sim$20\,Myr before the outflow. The gas extends to higher densities ($\log(n_{\rm H}/{\rm cm^{-3}}) \gtrsim 2$) than during the outflow, when the dense central region is disrupted.}
    \label{fig:appendix-151-phase-abundace}
\end{figure*}

\begin{figure*}
    \centering
    \includegraphics[width = 0.9\linewidth, trim = {4cm 0cm 4cm 1cm}]{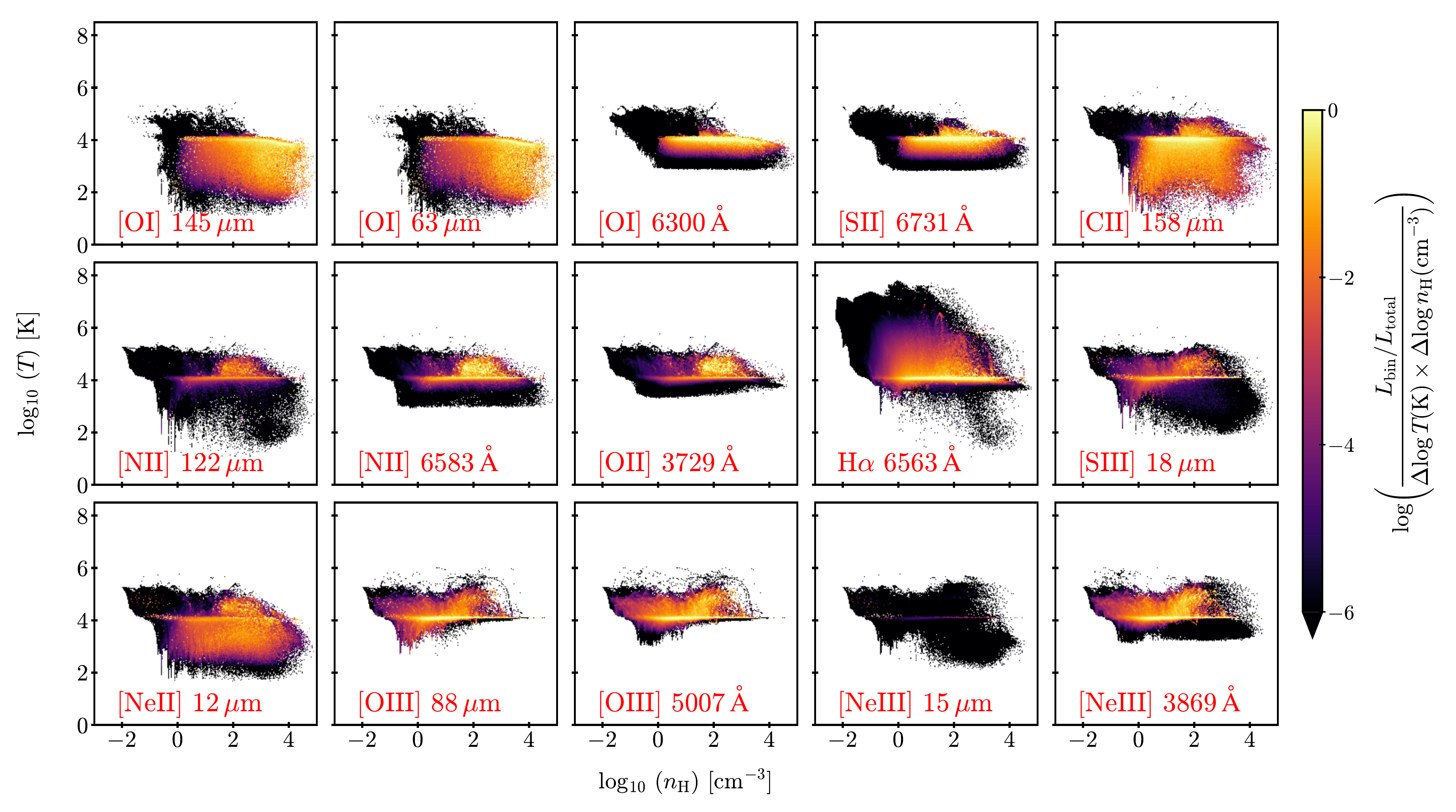}
    \caption{Same as Figure~\ref{fig:152-phase-lum} (temperature--density phase diagrams weighted by line luminosity), but $\sim$20\,Myr before the outflow. All lines are luminous over a wider range of gas densities than during the outflow.}
    \label{fig:appendix-151-phase-lum}
\end{figure*}

\begin{figure*}
    \centering
    \includegraphics[width = 0.9\linewidth, trim = {4cm 0cm 4cm 1cm}]{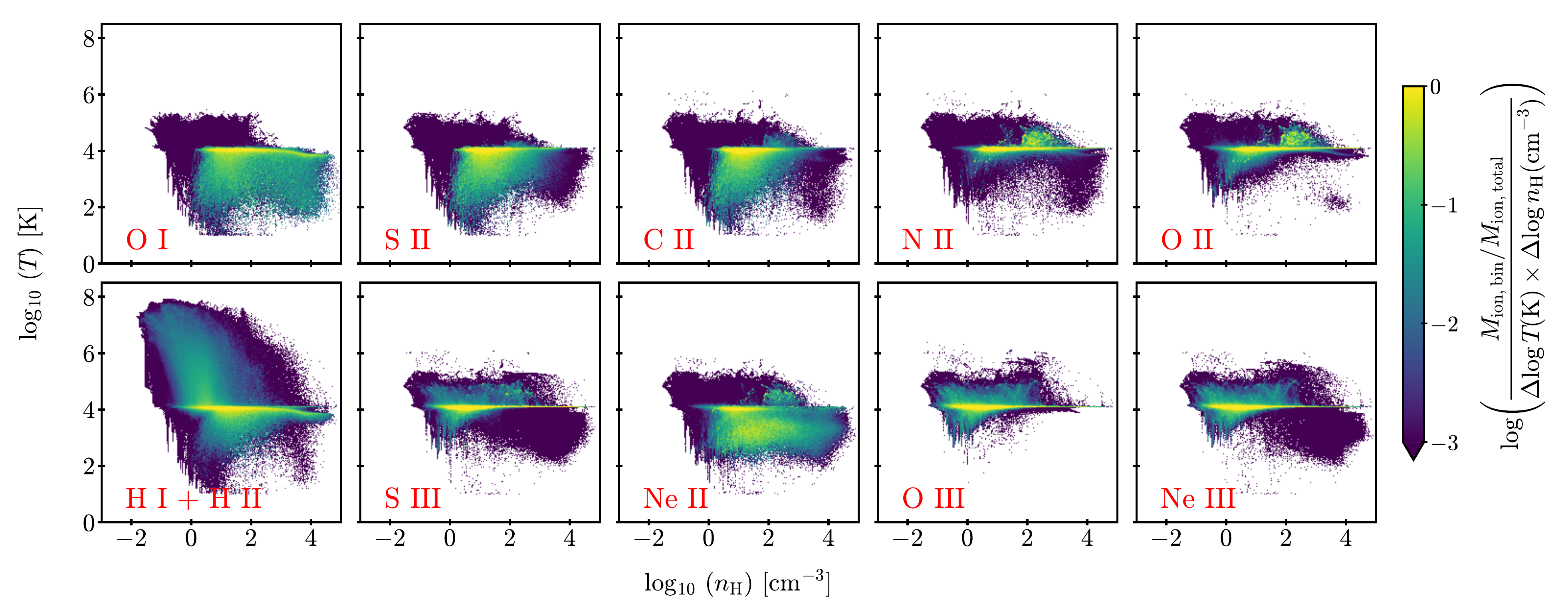}
    \caption{Same as Figure~\ref{fig:152-phase-abundace} (temperature--density phase diagrams showing where the mass of each ion resides), but $\sim$70\,Myr after the galactic outflow. As in the pre-outflow snapshot (Figure~\ref{fig:appendix-151-phase-abundace}), the species trace a wider range of gas densities than during the outflow.}
    \label{fig:appendix-155-phase-abundace}
\end{figure*}

\begin{figure*}
    \centering
    \includegraphics[width = 0.9\linewidth, trim = {4cm 0cm 4cm 1cm}]{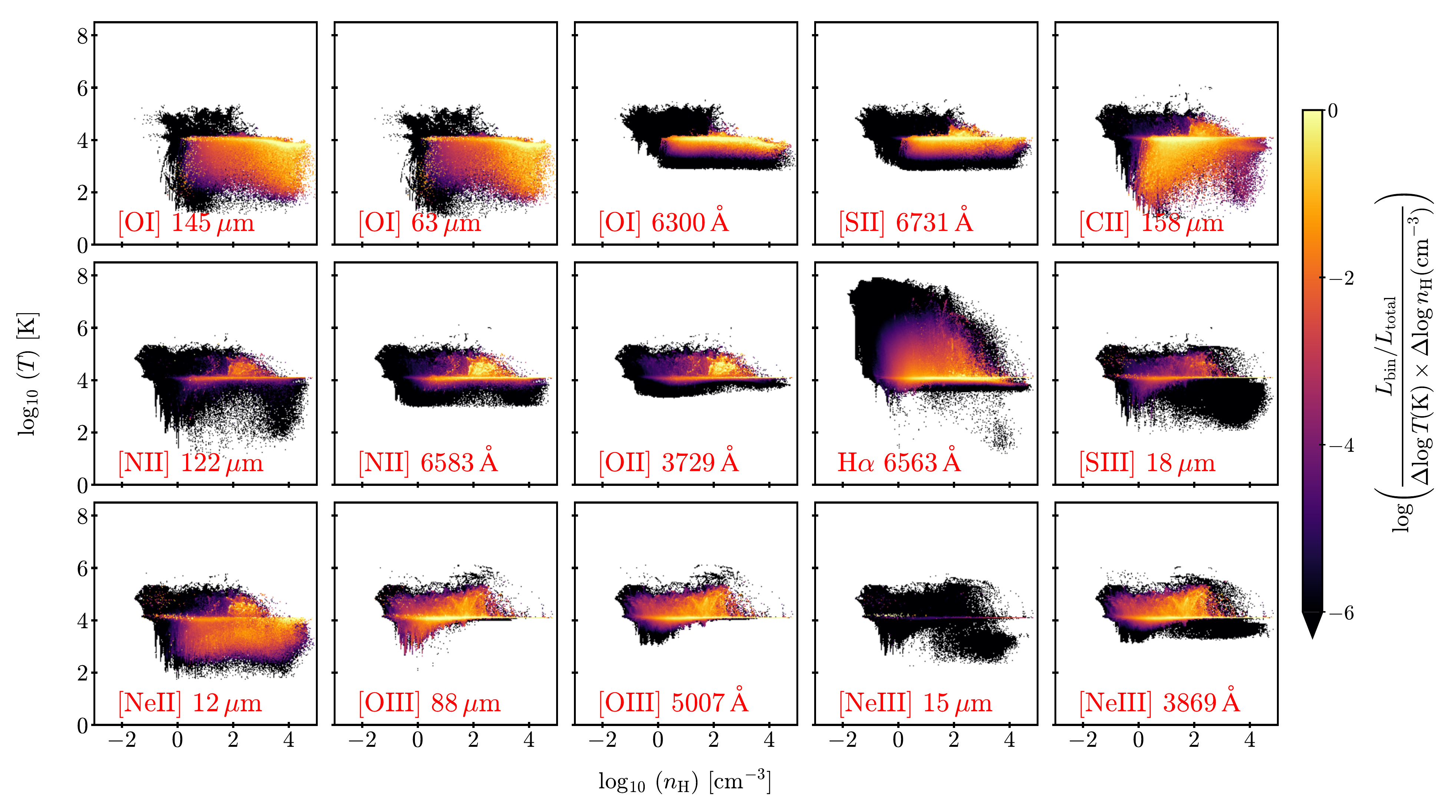}
    \caption{Same as Figure~\ref{fig:152-phase-lum}, but $\sim$70\,Myr after the galactic outflow. As in the pre-outflow snapshot (Figure~\ref{fig:appendix-151-phase-lum}), the lines are luminous at higher densities than during the outflow.}
    \label{fig:appendix-155-phase-lum}
\end{figure*}

In this Appendix, we present supplementary material supporting the analysis in the main text: the justification for the luminosity threshold used to define luminous gas (Figure~\ref{fig:appendix-mpi-vs-L}), velocity-integrated emission line maps and spatially-integrated spectra for the full suite of fifteen emission lines during the outflow (Figures~\ref{fig:appendix-152-alllines-all-incl-images} and \ref{fig:appendix-spectra-all-line-all-snaps-2}), and the emission line maps and mass- and luminosity-weighted phase diagrams for the two bracketing epochs, $\sim$20\,Myr before (Figures~\ref{fig:appendix-151-allline-all-incl-images}--\ref{fig:appendix-151-phase-lum}) and $\sim$70\,Myr after (Figures~\ref{fig:appendix-155-allline-all-incl-images}--\ref{fig:appendix-155-phase-lum}) the galactic outflow.

Figure~\ref{fig:appendix-mpi-vs-L} quantifies the sensitivity of our results to the luminosity threshold adopted in Section~\ref{subsec:fractions-of-mpe}, where the luminous gas of each line is defined as the brightest cells that together contribute 99 per cent of that line's outflow luminosity. For [\ion{C}{II}]\,158\,\microm{}, the traced fractions of outflow mass, momentum, and kinetic energy rise gradually with the luminosity fraction, indicating that the emission is distributed over a large share of the outflowing gas. For H$\upalpha$ and [\ion{O}{III}]\,5007\,\r{A}, by contrast, the curves remain low until the luminosity fraction approaches unity and then rise steeply: the bulk of their luminosity is produced by a relatively small number of bright regions containing little of the outflow budget, and the traced fractions climb only as the threshold admits progressively fainter gas. The fractions quoted in Section~\ref{sec: measuring outflows with emission lines} therefore depend only weakly on the exact threshold for [\ion{C}{II}], while for H$\upalpha$ and [\ion{O}{III}]\,5007\,\r{A} they lie on the steep part of the cumulative distribution and are correspondingly more sensitive to the adopted threshold.

Figure~\ref{fig:appendix-152-alllines-all-incl-images} presents the velocity-integrated surface brightness maps during the peak of the outflow for the full suite of fifteen emission lines, extending Figure~\ref{fig:152-5lines-all-incl-images}. The morphological dichotomy described in Section~\ref{subsec:velocity-integrated emission line maps} holds across the entire suite: all of the FIR fine-structure lines, including the intermediate-ionization transitions [\ion{S}{III}]\,18\,\microm{}, [\ion{Ne}{II}]\,12\,\microm{}, and [\ion{O}{III}]\,88\,\microm{}, trace the coherent ring of swept-up gas surrounding the evacuated central kiloparsec, whereas the rest-frame optical and UV transitions ([\ion{O}{I}]\,6300\,\r{A}, [\ion{S}{II}]\,6731\,\r{A}, [\ion{N}{II}]\,6583\,\r{A}, [\ion{O}{II}]\,3729\,\r{A}, [\ion{Ne}{III}]\,3869\,\r{A}) show clumpy, fragmented morphologies shaped by dust attenuation, with off-planar emission becoming prominent at high inclinations.

Figure~\ref{fig:appendix-spectra-all-line-all-snaps-2} shows the spatially-integrated spectra for all fifteen lines at the three evolutionary stages and four inclinations, extending Figure~\ref{fig:spectra-all-line-all-snaps}. The trends identified in Section~\ref{subsec:spatially-integrated spectra} persist across the full suite: the line profiles, especially in IR, broaden from face-on to edge-on views as the rotational velocity field acquires an increasing line-of-sight component; the optical transitions exhibit the redward-skewed profile before the outflow, which is erased during the outflow event. In most lines the galaxy is brighter during and after the outflow compared to before the outflow. The higher energy forbidden transitions ([\ion{O}{III}]\,5007\,\r{A}, [\ion{Ne}{III}]\,3869\,\r{A}) retain comparable peak brightness during and after the outflow at all inclinations, consistent with the high-ionization phase being maintained by the hard radiation field of the post-burst stellar population.

Figure~\ref{fig:appendix-151-allline-all-incl-images} shows the velocity-integrated emission line maps $\sim$20\,Myr before the outflow, when the galaxy retains a coherent disc morphology with a dense central gas reservoir. The FIR lines trace a compact central spiral, while the optical transitions trace a more extended region of the galaxy, out to $\sim$3\,kpc from the centre, reflecting the hotter and less dense gas in the outskirts. The impact of dust absorption and scattering on the optical lines is strongest at this stage: the face-on intensities are the most heavily attenuated owing to the dust morphology, so that several optical lines brighten towards edge-on inclinations. [\ion{Ne}{III}]\,3869\,\r{A} and [\ion{O}{III}]\,5007\,\r{A} exhibit bright off-centred clumps in the edge-on view that are absent at intermediate inclinations, likely due to absorption by dusty clumps outside the central kiloparsec along those sightlines. Viewed edge-on, the disc-like structure seen in the FIR lines has a scale height of almost 1\,kpc, reflecting the more turbulent state of this galaxy compared to thin discs at low redshift.

Figures~\ref{fig:appendix-151-phase-abundace} and \ref{fig:appendix-151-phase-lum} show the temperature--density phase diagrams $\sim$20\,Myr before the outflow, weighted by species mass and by line luminosity, respectively. Compared to the outflow epoch (Figures~\ref{fig:152-phase-abundace} and \ref{fig:152-phase-lum}), both the parent species and the line luminosities extend to substantially higher densities ($\log(n_{\rm H}/{\rm cm^{-3}}) \gtrsim 2$), reflecting the dense central reservoir that is subsequently disrupted by the outflow. This comparison underpins the statement in Section~\ref{subsec:phase diagram} that the range of densities traced by the emission lines narrows during the outflow.

Figure~\ref{fig:appendix-155-allline-all-incl-images} shows the velocity-integrated emission line maps $\sim$70\,Myr after the outflow, when the galaxy has re-formed a dense reservoir of gas at the centre. The FIR lines exhibit a turbulent structure with several filament-like features around the bright central spiral, possibly associated with the re-accretion of gas piled up during the outflow. [\ion{O}{I}]\,6300\,\r{A} shows a bright central region along with extended emission out to $\sim$3\,kpc, indicating an increased abundance of neutral oxygen in the centre that was negligible during the outflow. The impact of dust attenuation varies among the optical lines: [\ion{O}{II}]\,3729\,\r{A} is dimmest at the 48\degr{} inclination at which H$\upalpha$ is brightest. As before the outflow, the rest-frame optical lines trace a more extended region of emission than the FIR lines.

Figures~\ref{fig:appendix-155-phase-abundace} and \ref{fig:appendix-155-phase-lum} show the corresponding mass- and luminosity-weighted phase diagrams $\sim$70\,Myr after the outflow. As in the pre-outflow snapshot, the gas traced by the species and lines extends to higher densities than during the outflow, confirming that the narrow density range seen in Figures~\ref{fig:152-phase-abundace} and \ref{fig:152-phase-lum} is a transient feature of the outflow epoch rather than a persistent property of the galaxy.

\begin{figure*}
    \centering
    \includegraphics[width = \linewidth]{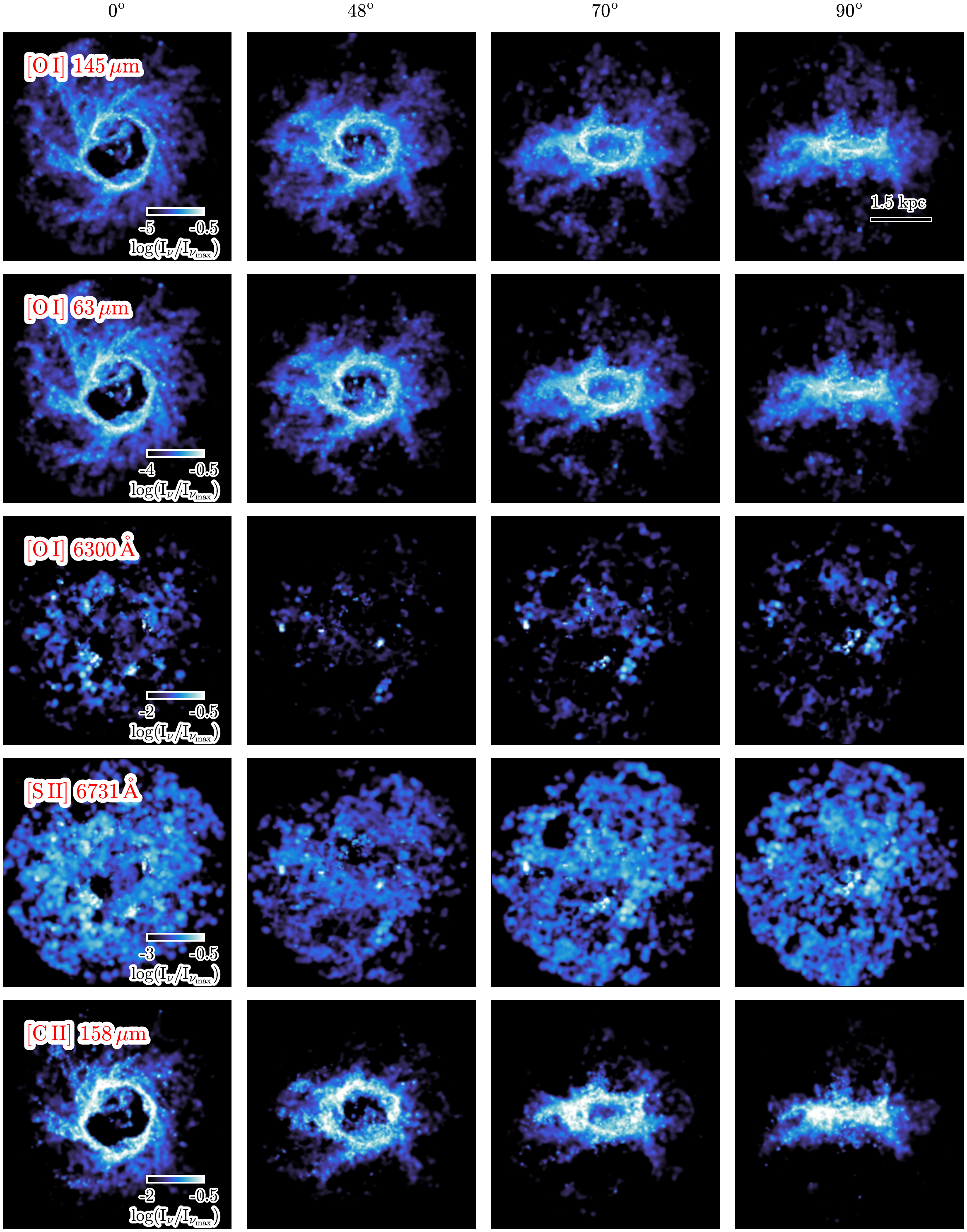}
    \caption{Velocity-integrated surface brightness maps of the simulated galaxy during the peak of the stellar feedback-driven outflow, for the full suite of fifteen emission lines at inclinations $i = 0\degr$, $48\degr$, $70\degr$, and $90\degr$ (left to right), ordered by increasing ionization potential as in Figures~\ref{fig:152-phase-abundace} and \ref{fig:152-phase-lum}; the five lines highlighted in Figure~\ref{fig:152-5lines-all-incl-images} are repeated here for completeness. Each map is normalized to the maximum intensity of the respective line, with the displayed dynamic range indicated by the colour bar in the first column; the scale bar marks 1.5\,kpc. The FIR lines trace the ring of swept-up gas in the disc plane, whereas the optical and UV lines show clumpier morphologies, off-planar emission, and strong dust attenuation at high inclination.}
    \label{fig:appendix-152-alllines-all-incl-images}
\end{figure*}

\begin{figure*}
    \centering
    \ContinuedFloat
    \includegraphics[width = \linewidth]{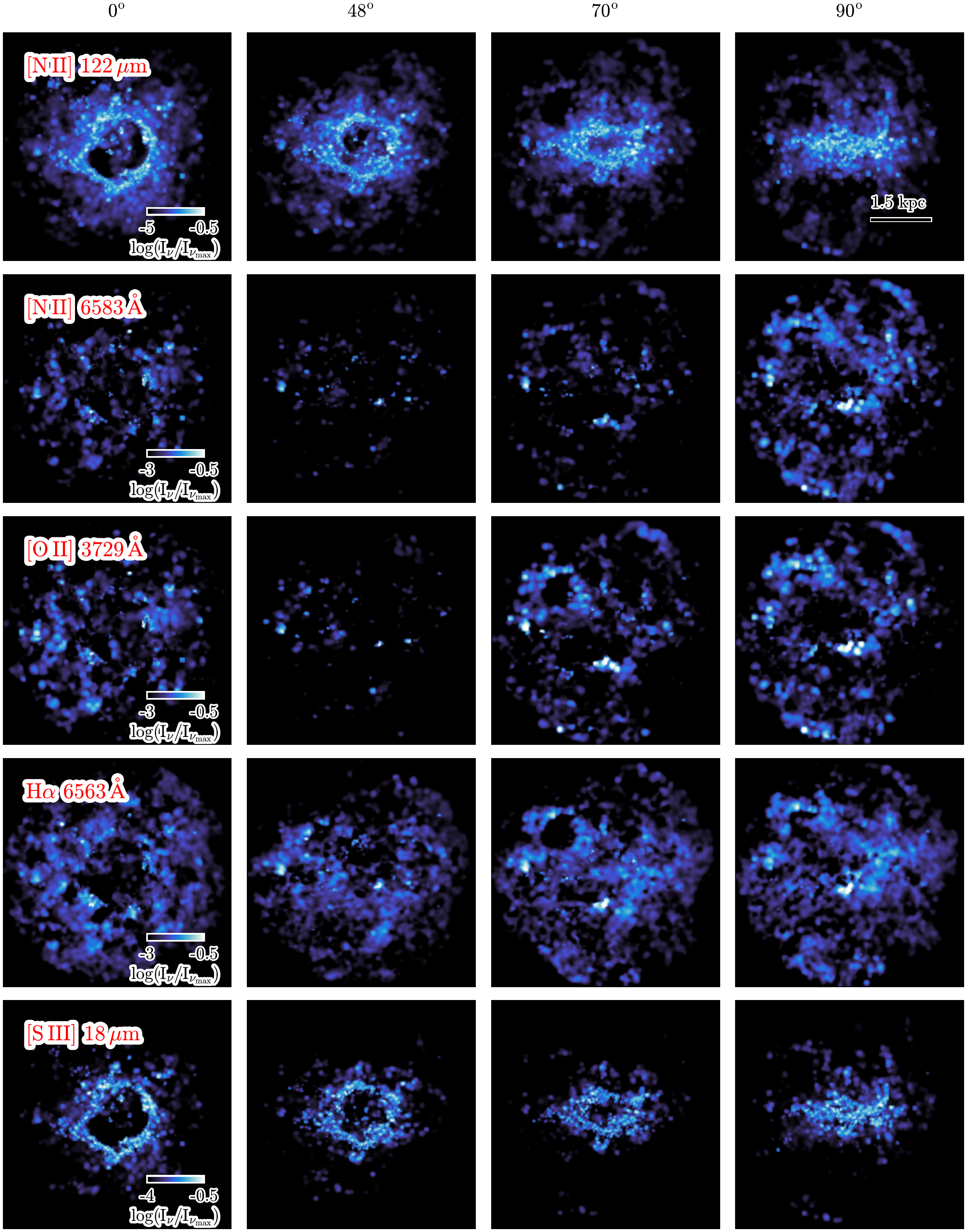}
    \contcaption{Velocity-integrated maps during the outflow for the remaining emission lines.}
\end{figure*}

\begin{figure*}
    \ContinuedFloat
    \centering
    \includegraphics[width = \linewidth]{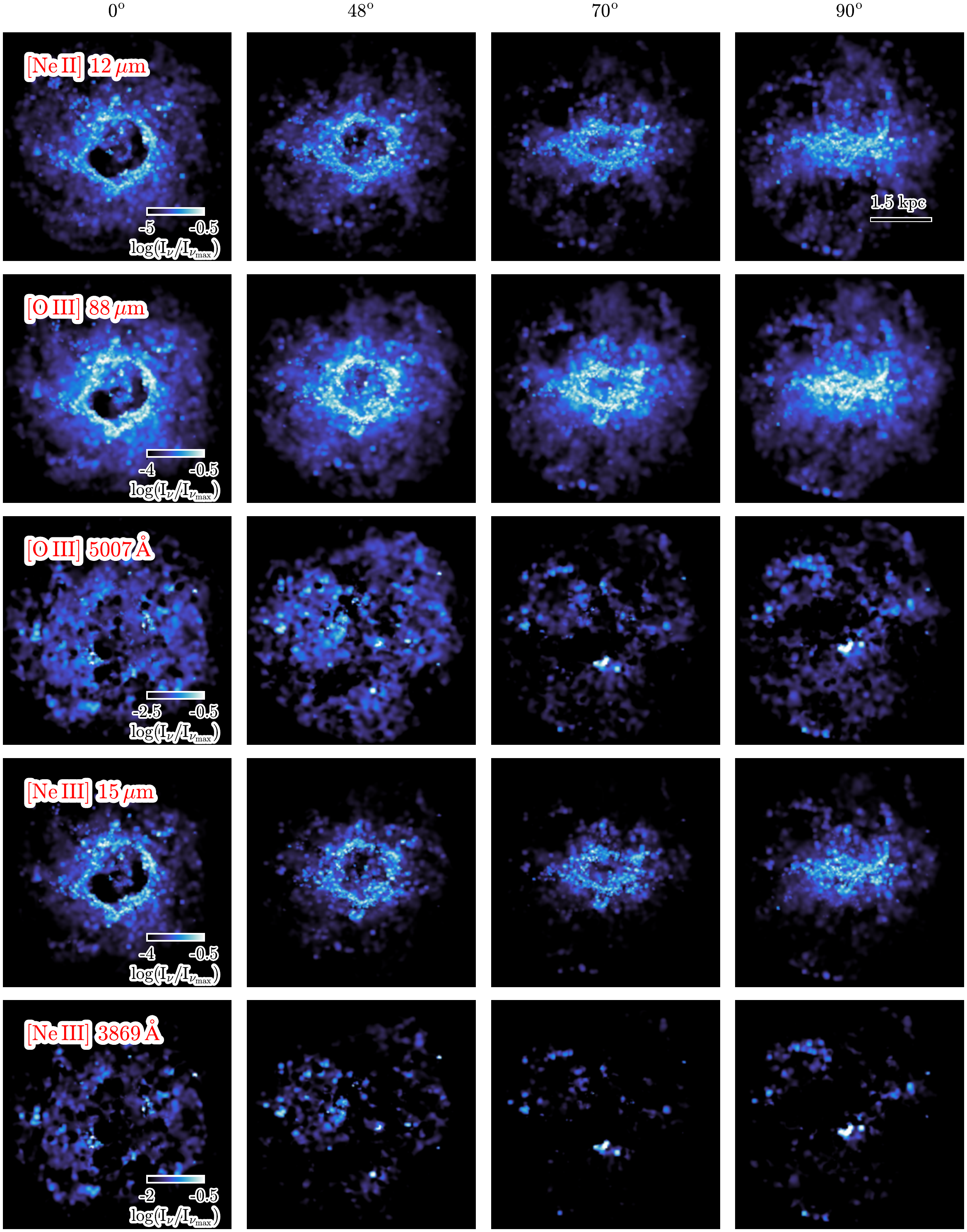}
    \contcaption{Velocity-integrated maps during the outflow for the remaining emission lines.}    
\end{figure*}

\begin{figure*}
    \centering
    \includegraphics[width = \linewidth]{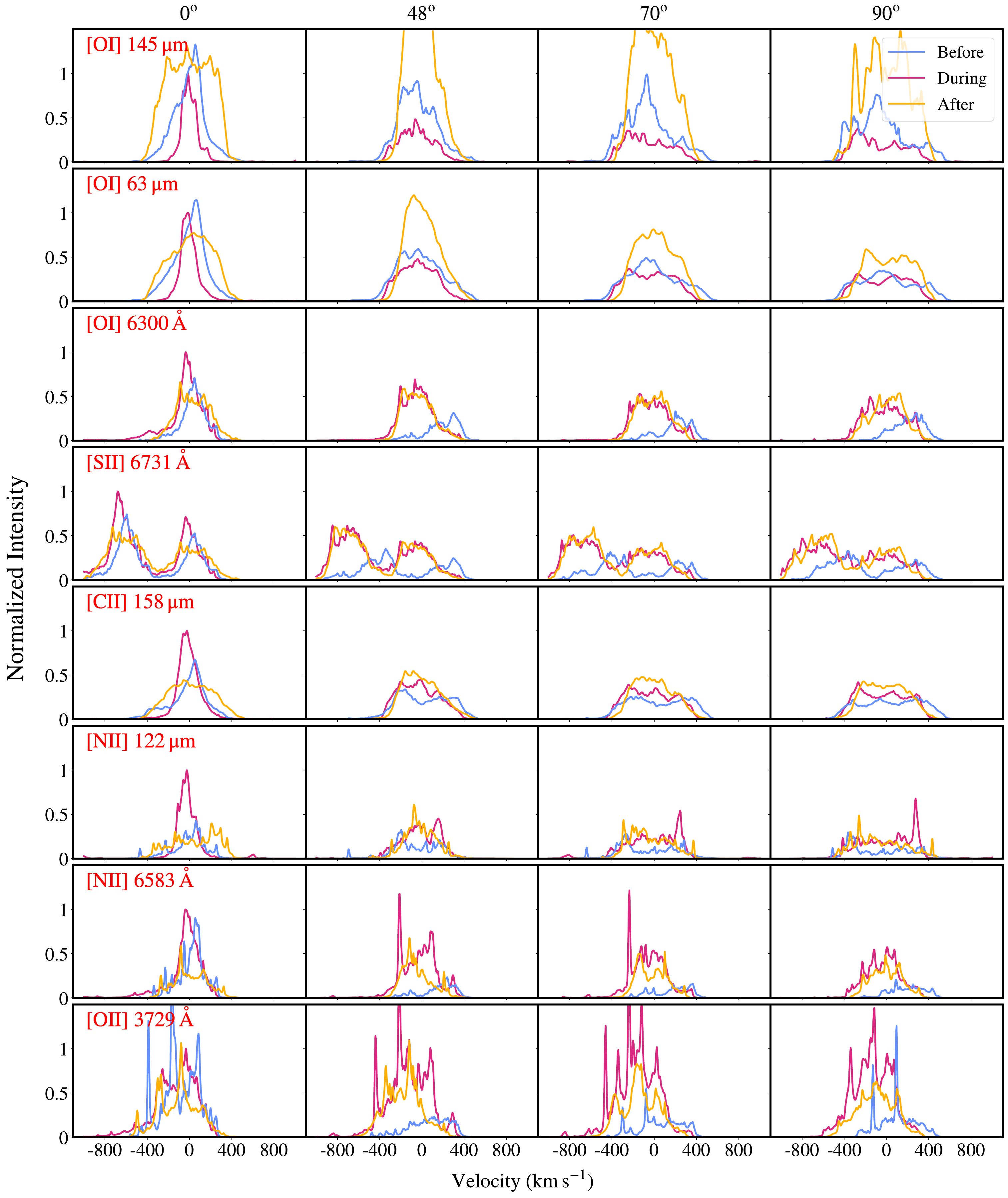}
    \caption{Spatially-integrated spectra of the full suite of fifteen emission lines before (blue), during (magenta), and after (yellow) the outflow, extending Figure~\ref{fig:spectra-all-line-all-snaps} to all lines in our sample. Columns show inclinations from face-on ($0\degr$) to edge-on ($90\degr$); rows are ordered by increasing ionization potential. For each line, all spectra are normalized to the peak intensity of the face-on spectrum during the outflow.}
    \label{fig:appendix-spectra-all-line-all-snaps-2}
\end{figure*}

\begin{figure*}
    \centering
    \ContinuedFloat
    \includegraphics[width = \linewidth]{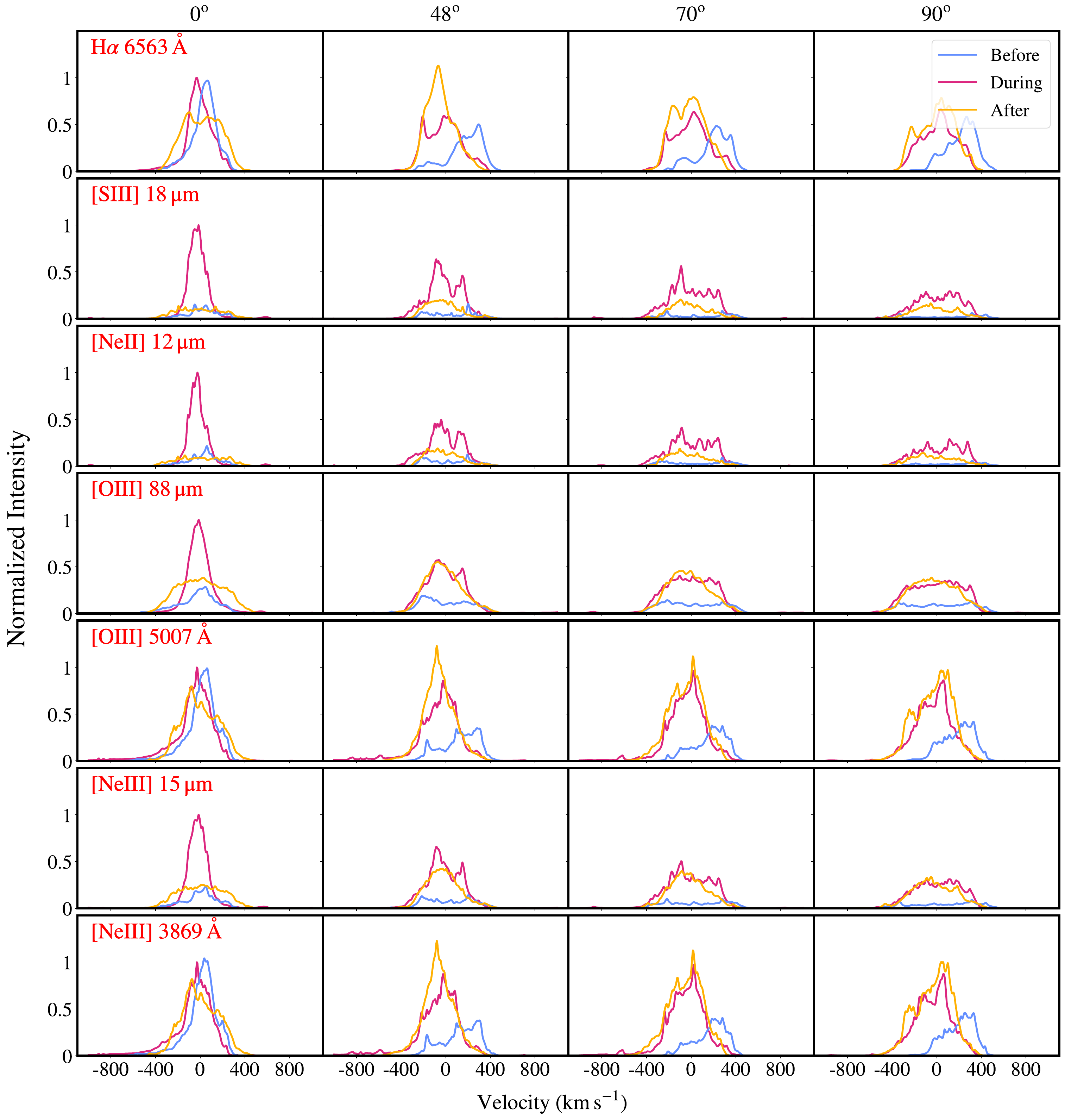}
    \contcaption{Spatially-integrated spectra for the remaining emission lines.}
\end{figure*}

\begin{figure*}
    \centering
    \includegraphics[width = \linewidth]{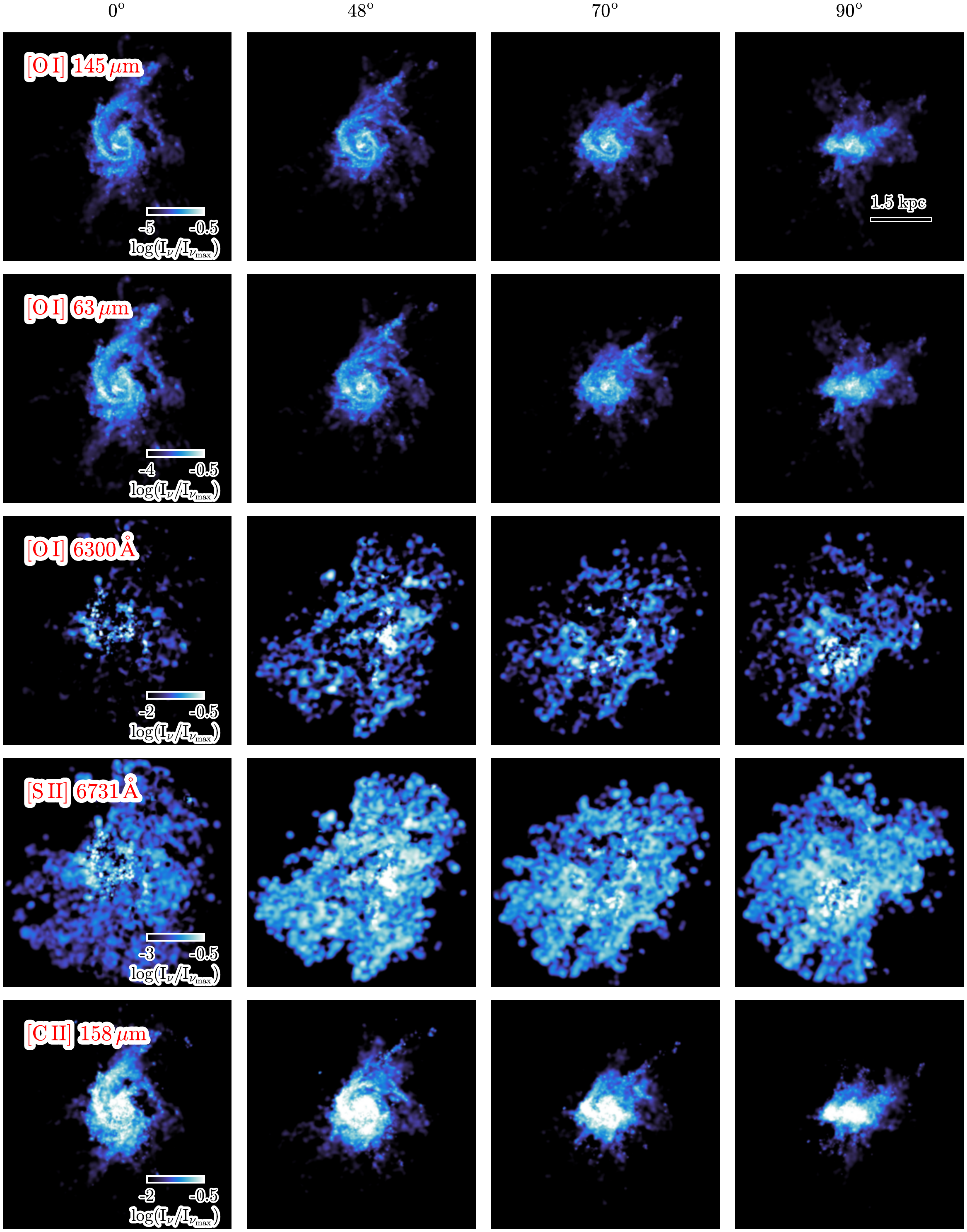}
    \caption{Same as Figure~\ref{fig:appendix-152-alllines-all-incl-images}, but $\sim$20\,Myr before the outflow, when the galaxy retains a coherent disc and a dense central gas reservoir. The optical transitions trace a more extended region (out to $\sim$3\,kpc) than the FIR lines, which are concentrated in the compact central disc.}
    \label{fig:appendix-151-allline-all-incl-images}
\end{figure*}

\begin{figure*}
    \centering
    \ContinuedFloat
    \includegraphics[width = \linewidth]{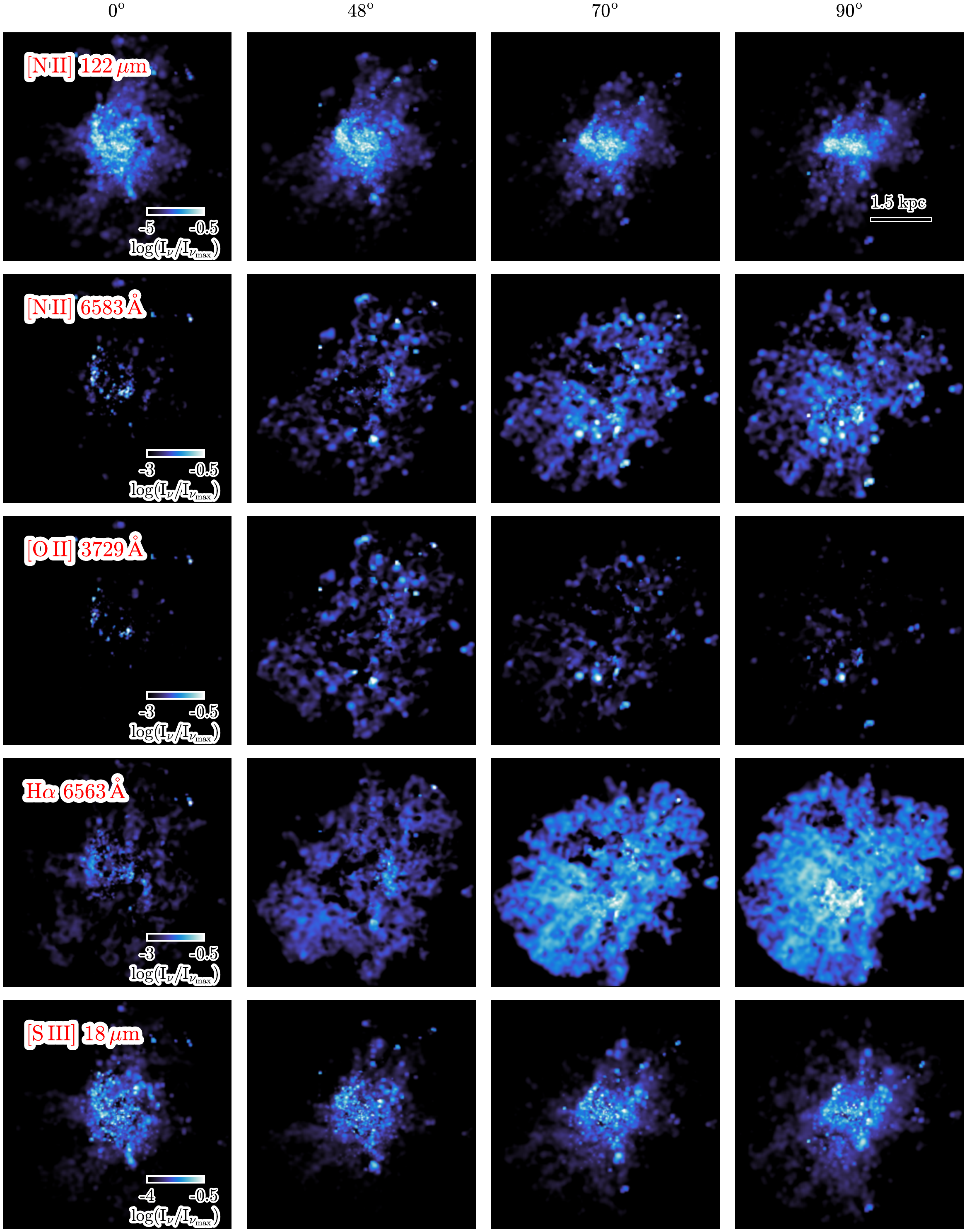}
    \contcaption{Velocity-integrated maps before the outflow for the remaining emission lines.}
    \label{fig:appendix-151-allline-all-incl-images-1}
\end{figure*}

\begin{figure*}
    \centering
    \ContinuedFloat
    \includegraphics[width = \linewidth]{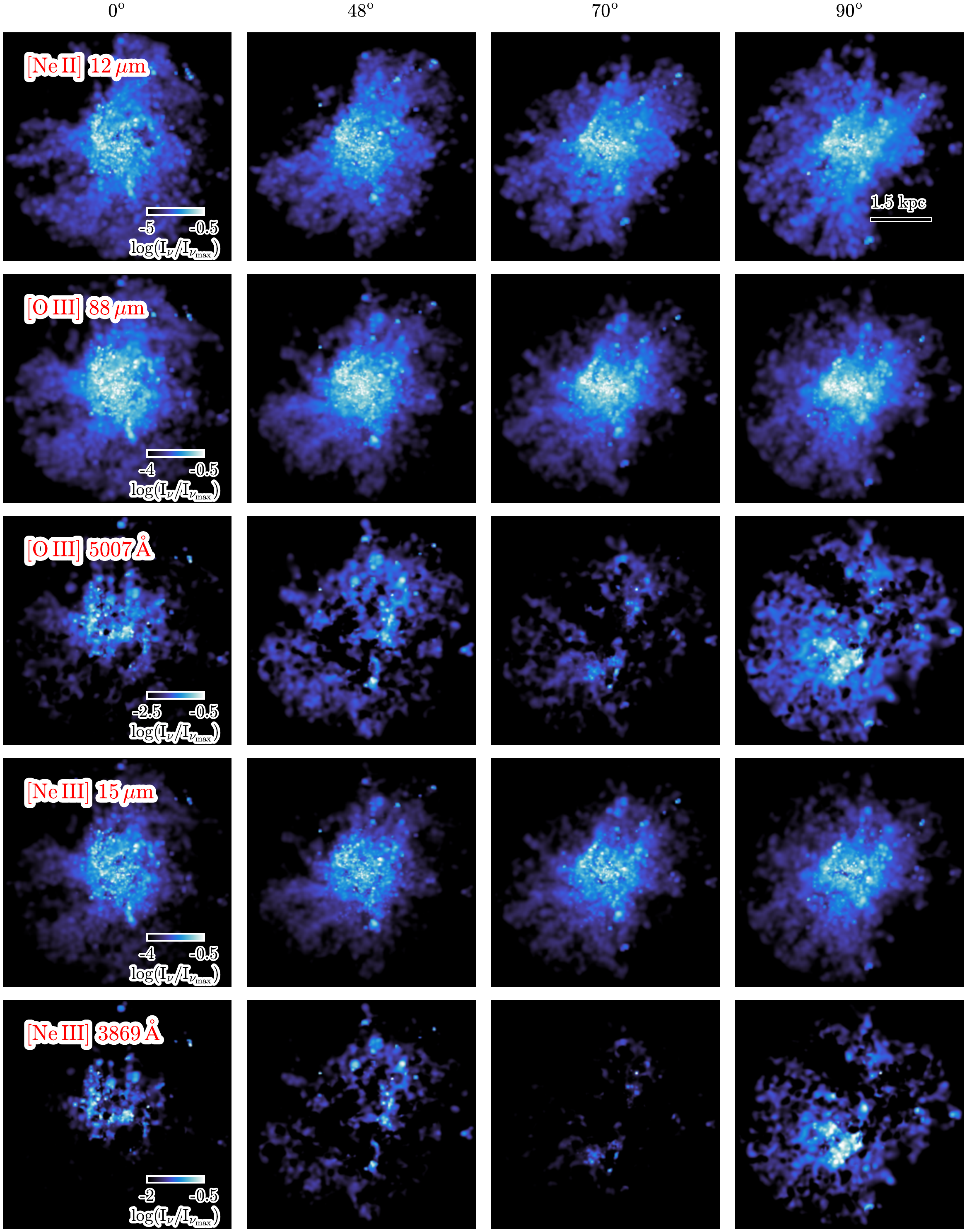}
    \contcaption{Velocity-integrated maps before the outflow for the remaining emission lines.}
    \label{fig:appendix-151-allline-all-incl-images-2}
\end{figure*}

\begin{figure*}
    \centering
    \includegraphics[width = \linewidth]{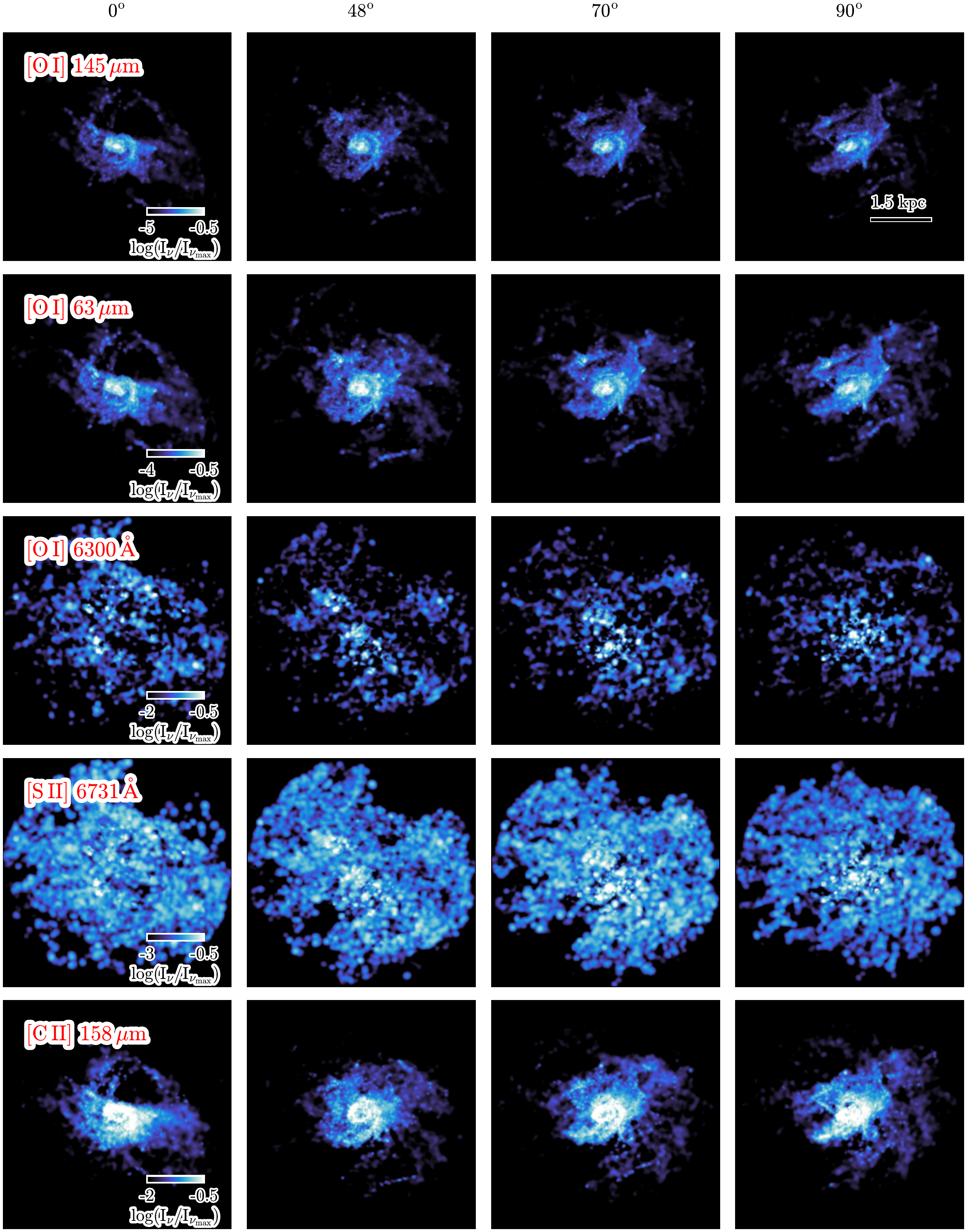}
    \caption{Same as Figure~\ref{fig:appendix-151-allline-all-incl-images}, but $\sim$70\,Myr after the outflow, when a dense central gas reservoir has re-formed. The FIR lines show filamentary structures around the bright central spiral, and the optical lines again trace more extended emission than the FIR lines.}
    \label{fig:appendix-155-allline-all-incl-images}
\end{figure*}

\begin{figure*}
    \centering
    \ContinuedFloat
    \includegraphics[width = \linewidth]{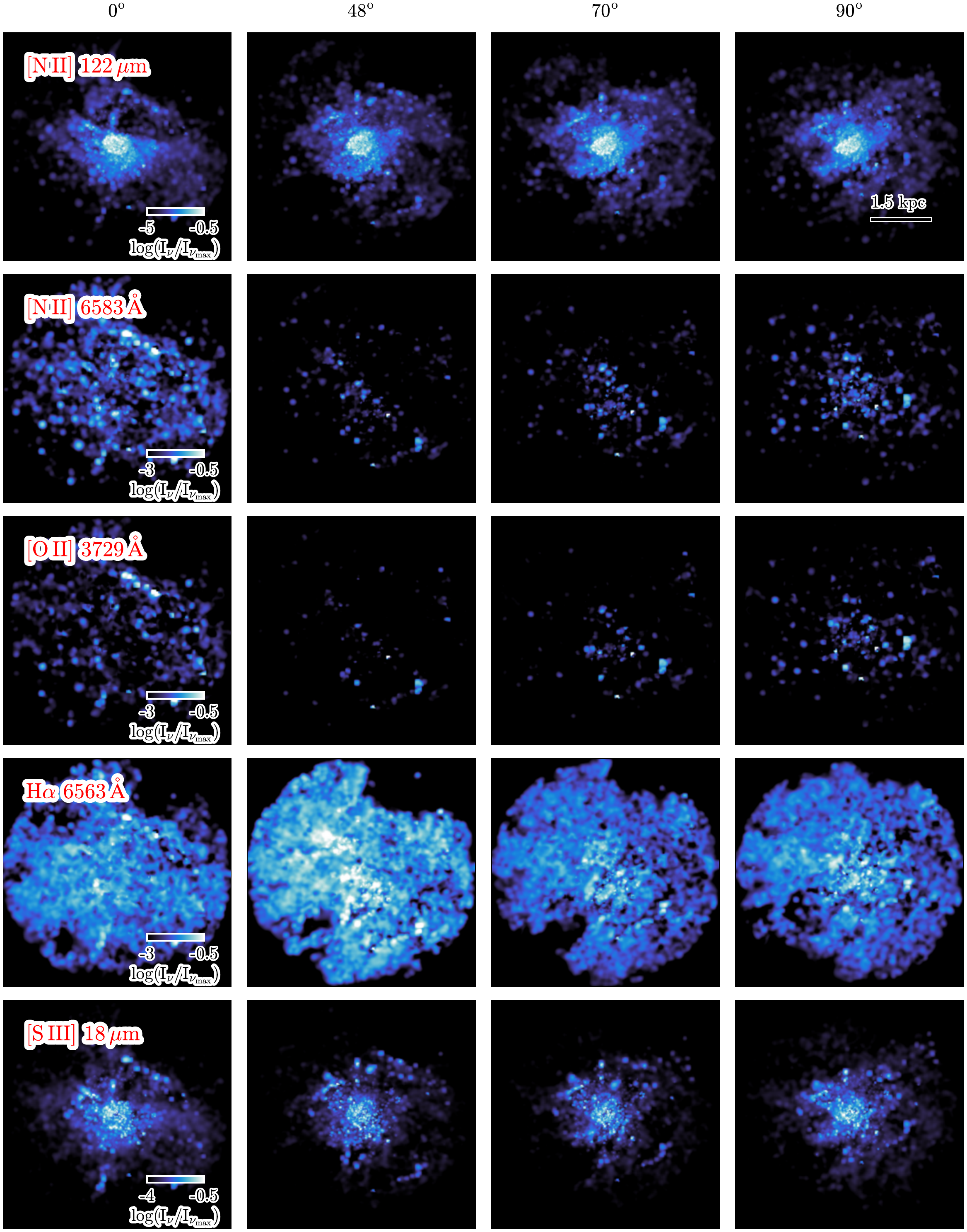}
    \contcaption{Velocity-integrated maps after the outflow for the remaining emission lines.}
    \label{fig:appendix155-allline-all-incl-images-1}
\end{figure*}

\begin{figure*}
    \centering
    \ContinuedFloat
    \includegraphics[width = \linewidth]{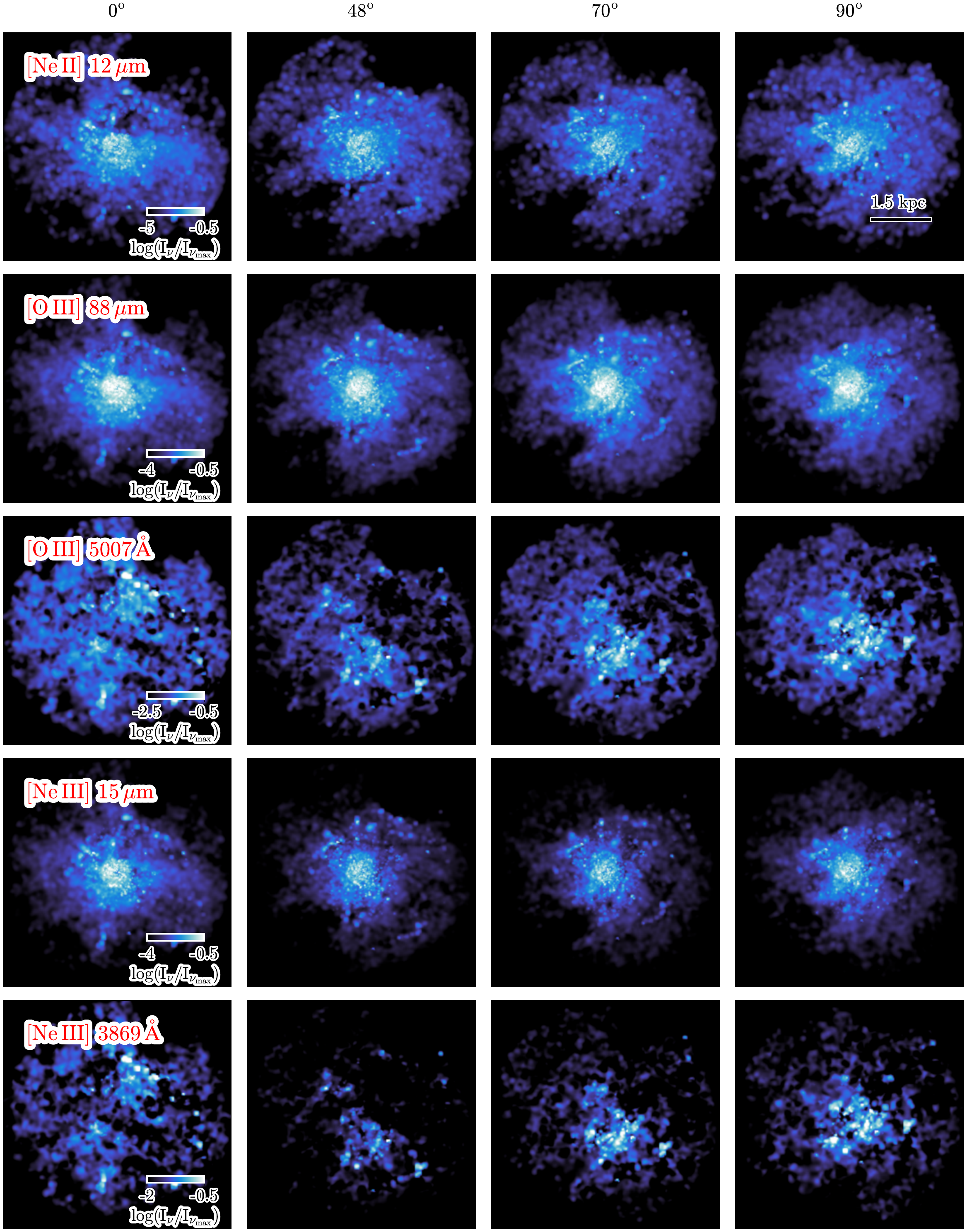}
    \contcaption{Velocity-integrated maps after the outflow for the remaining emission lines.}
    \label{fig:appendix-155-allline-all-incl-images-2}
\end{figure*}

%%%%%%%%%%%%%%%%%%%%%%%%%%%%%%%%%%%%%%%%%%%%%%%%%%

% do not change these lines
\bsp	% typesetting comment
\label{lastpage}
\end{document}